\documentclass[acmlarge]{acmart}
\acmConference[]{Journal}{}{}
\acmYear{2026}
\acmISBN{} % \acmISBN{978-x-xxxx-xxxx-x/YY/MM}
\acmDOI{} % \acmDOI{10.1145/nnnnnnn.nnnnnnn}
\startPage{1}

\setcopyright{none}
\usepackage{booktabs}   %% For formal tables:
\usepackage{subcaption} %% For complex figures with subfigures/subcaptions
\usepackage[utf8]{inputenc}
\usepackage{color, graphicx}
\usepackage[ruled,linesnumbered,longend]{algorithm2e}

\usepackage{array}
\usepackage{algpseudocode}

\usepackage{mathtools}
\usepackage{caption}
\usepackage{subcaption}
\usepackage{xcolor, soul}
\usepackage[]{geometry}
\usepackage[normalem]{ulem}
\usepackage{appendix}
\usepackage{tikz}
\usepackage{enumitem}
\usepackage{multirow}
\usepackage{multicol}
\usepackage{cleveref}
\usepackage{adjustbox}
\usepackage{url}

\usepackage{graphicx}
\usepackage{pgfplots}
\usepackage{float}
\usepackage{mathtools}
\usepackage{listings}
\usepackage{tabularx}
\usepackage{pifont}
\usepackage{fontawesome}
\usepackage[flushleft]{threeparttable}

\usepackage{xspace, hyperref}
\pgfplotsset{compat=1.14}
\usetikzlibrary{positioning}
\usetikzlibrary{decorations.pathreplacing}
\usetikzlibrary{calligraphy}
\usetikzlibrary{decorations.pathmorphing}
\usetikzlibrary{arrows.meta}
\usetikzlibrary{backgrounds}
\usetikzlibrary{matrix}
\usetikzlibrary{fit}
\usetikzlibrary{calc}
\usetikzlibrary{shapes.geometric}
\usetikzlibrary{automata, shadows}

\newcommand{\REM}[1]{}

\newcommand{\accelname}{Gannet}

\newcommand{\REMUK}[1]{}

\newcommand{\name}{\texttt{Gannet}\xspace}

\newcommand{\pd}[2]{\frac{\partial #1}{\partial #2}}

\definecolor{aliceblue}{rgb}{0.94, 0.97, 1.0}
\definecolor{bostonuniversityred}{rgb}{0.8, 0.0, 0.0}
\definecolor{burlywood}{HTML}{F3D7CA}
\definecolor{color-one}{HTML}{B0C5A4}
\definecolor{color-two}{HTML}{D37676}
\definecolor{color-three}{HTML}{EBC49F}
\definecolor{color-four}{HTML}{F1EF99}

\definecolor{color-A}{HTML}{ff9191}
\definecolor{color-B}{HTML}{f4f1de}
\definecolor{color-C}{HTML}{ffdac1}
\definecolor{color-D}{HTML}{e2f0cb}
\definecolor{color-E}{HTML}{b5ead7}
\definecolor{color-F}{HTML}{c7ceea}

\definecolor{mBackground}{RGB}{245,245,245}
\definecolor{mKeyword}{RGB}{0,0,255}
\definecolor{mComment}{RGB}{0,128,0}
\definecolor{mString}{RGB}{163,21,21}
\definecolor{mNumber}{RGB}{128,0,128}

\title{\textsc{\accelname}: Energy Efficient Full-Batch GCN Training on Multi-SLR FPGAs.}
\author{Kevin Jude Concessao}
\affiliation{%
\institution{Indian Institute of Technology Palakkad}
\country{India}
}
\author{Unnikrishnan Cheramangalath} 
\affiliation{%
\institution{Indian Institute of Technology Palakkad}
\country{India}
}

\begin{abstract}

Graph Neural Networks (GNNs) have been immensely successful in social network analytics, molecular
property prediction, etc. However, GNN processing inherits the sparse, irregular memory access patterns 
that have affected graph analytics while interleaving dense neural network operations.
\textit{Full-batch training} uses the entire graph in every epoch, but is confronted by a large working set, 
graph irregularity, and off-chip memory traffic. To avoid
the associated memory bandwidth wall, previous FPGA-based GNN training efforts resorted to \textit{sampling-based}
methods with carefully chosen hyperparameters for algorithm-architecture co-optimizations,
to obtain scalability at the cost of stochastic approximation. \name is an 
energy-efficient multi-SLR FPGA-based accelerator for full-batch training for Graph Convolutional 
Networks (GCN), a popular GNN model. To overcome the above mentioned challenges of full-batch GNN training, 
we developed efficient modular dataflow and memory subsystem techniques to (1) encourage on-chip data reuse of feature
vectors during memory-bound neighbourhood aggregations, (2) enable simultaneous computation of various GNN
message-passing steps, and (3) keep several requests in-flight in the memory subsystem.
These optimizations mitigate the memory bandwidth related latencies by overlapping them with GNN computation,
and are incorporated into  deep dataflow-based pipelined architecture of \name\REM{, which runs on the Alveo U250 FPGA}.
\name achieves up to $16.74\times$ lower energy consumption per epoch relative to our 32-thread CPU
baseline, and up to $2.8\times$ lower energy per epoch relative to the GPU baseline. Our GCN
training accelerator outperforms our CPU baseline up to $1.6\times$ in per-epoch running
time.

\end{abstract}

\begin{document}

\maketitle

\section{Introduction}

In GNN \textit{inference}, the trainable parameters are learned beforehand
and the predictions are produced by running a single forward pass on an input graph dataset. Intermediate results produced
in a layer during inference may not be used in subsequent layers. Thus, these results are not cached, and
their buffers can be reused. This results in a much lower memory footprint. GNN \textit{training}, on the other hand,
is a substantially heavy computation. Each epoch performs a forward pass computation; the loss is computed for
the predictions yielded against the ground-truth labels, and the gradients are propagated backwards through every layer.
These gradients are computed using the intermediate results (such as aggregations and activations) produced by the
forward pass computation within the epoch. Thus, these intermediate results produced during the forward pass must be retained
for backward pass gradient computations. Consequently, this results in higher memory traffic, storage overhead, and requires higher numerical
precision as compared to inference.

\textit{Full-batch GNN training} uses the entire graph in every training epoch. The full neighbourhood of every node
participates in the edge-aggregation phase of every message-passing layer. The loss and the gradient is evaluated over all
the nodes of the input graph. \textit{Sampling}-based training methods avoids this problem by propagating
messages/gradients on a subset of the graph instead of the full neighbourhood. Node-wise sampling~\cite{graphsage} randomly chooses a fixed number of neighbours per node for every layer.
Layer-wise sampling~\cite{fastgcn,ladies} chooses a fixed set of nodes for each layer to keep
the training cost growing linearly with depth. Subgraph sampling~\cite{graphsaint-iclr20}
samples a small subgraph and runs full batch training on the sampled subgraph.

GNN message-passing computations are characterized by (1) irregular data-dependent memory accesses
which depend on the graph adjacency, and non-uniform reuse of neighbour features, and (2) dense
node-transformations involving matrix operations. Since real-world graphs have different properties
in degree distribution, an over-emphasis on optimizing one characteristic over the other does not always translate to
better performance across a variety of graph datasets. Neighbourhood aggregation latency is dependent on the neighbourhood
size for each node. It is also characterized
by a large number of random accesses of shorter burst lengths. Some nodes may appear disproportionately more
frequently as a neighbour for several nodes. This results in their feature-vectors being read several times
within an epoch, with a strong potential for reuse.

On CPUs and GPUs, libraries such as PyTorch Geometric (PyG)~\cite{pyg:2019} and Deep Graph Library (DGL)~\cite{dgl:2019}
extend mature tensor-processing frameworks such as TensorFlow and PyTorch, with graph message-passing primitives
to support full-batch and mini-batch training. Since memory capacity often bottlenecks full-batch training for large-scale
graphs on a single machine, these library frameworks have been extended to support distributed execution with graphs
partitioned suitably across several machines. For instance, NeuGraph~\cite{neugraph} extends its
message-passing dataflow primitives to multi-GPU machines.
Other efforts~\cite{2020:ROC,pagraph,distdgl,p3,2021:FlexGraph,CAGNET} also scale full-batch GNN training across multiple
CPU/GPU machines.

\emph{Full-batch GNN training on FPGA remains unexplored.}
This paper makes the following contributions:
\begin{itemize}
  \item We present \name, \emph{the first full-batch energy-efficient GCN training accelerator}, that
        scales the forward pass, node-classification, and backpropagation steps across SLRs/dies.
  \item We propose energy-efficient deep modular dataflow architecture that decouples compute from irregular graph acceses,
        promote on-chip feature reuse during memory-bound neighbourhood aggregations, overlap edge
        aggregation with node transformation, and sustain several in-flight memory requests.
  \item We validate our architectural design choices through ablation studies on feature-vector caching, request pipelining, stage overlap, and multi-SLR scaling.
  \item Across five real world graphs, \name achieves up to $16.74\times$ lower energy consumption per epoch relative to our 32-thread CPU baseline, and up to $2.8\times$ lower energy per epoch relative to the GPU baseline,
        despite the GPU provisioning $12.12\times$ peak memory bandwidth and substantially higher compute throughput.
        Similarly, \name outperforms our CPU baseline up to $1.6\times$, in per-epoch time\footnote[1]{Comparison with GPU baseline reported in Section~\ref{gcn:results}}
        with both sharing comparing off-chip memory bandwidth.
\end{itemize}

\section{Motivation}

Full-batch training avoids the drawbacks of sampling-based approaches. Firstly, since the loss is evaluated on the whole
graph, back-propagation passes compute true unbiased gradients deterministically 
for the graph input, feature-vectors and initialization of trainable parameters. Secondly, full-batch training 
lacks a hyper-parameter space similar to sampling-based training. This avoids the need to tune such parameters, which is dependent 
on the model and dataset. 
Thirdly, full-batch training provides an accurate picture of the model for a graph dataset serving as a reference point against which
the efficacy of a sampling-based method must be validated.
\textit{The small number of prior works on FPGA-based GNN training accelerators, rely heavily on 
sampling to motivate the co-design of the architecture.}
The parameters are chosen carefully
the sampled subgraph and the associated feature vectors/backpropagation buffers within the on-chip memory to 
exploit its high bandwidth, and conveniently avoid off-chip accesses.  
The smaller working set on sampling-based approaches permits redundancy pruning~\cite{graphact,hp-gnn}.
on-chip graph-sized gradient transposes~\cite{graphact,wu2026messagepassing}, and vertex-based 
load-balancing~\cite{hp-gnn,wu2026messagepassing}.
\textit{These algorithm-architecture co-optimisations do not survive in full-batch training}, 
where memory requirements for graph storage, intermediate activations, and gradients far exceed on-chip memory capacity and expose the 
irregularity of real-world graphs.

GCN training interleaves memory-intensive edge-aggregation phase with arithmetic-
intensive apply-node phase. On CPUs and GPUs, this computation is adapted to
their fixed instruction-set architecture and memory hierarchy. On the other hand, the
reconfigurability of an FPGA architecture offers several benefits. It allows us to
build a custom datapath and on-chip memory hierarchy tailored specifically for both
phases. Each phase can be built as a deep dataflow pipeline with several stages running
as concurrent dataflow processes, exploiting the inherently parallel nature of the FPGA
hardware. This reconfigurability also offers precise control over how feature data is
stored and reused. Cache hierarchies with a custom geometry/replacement policy can
be implemented from on-chip buffers adapted specifically for non-uniform memory
access patterns for edge-aggregation traffic. Such cache hierarchies can conserve off-chip
memory traffic. CPUs/GPUs expend a major portion of their energy consumption
not only on GCN-related arithmetic operations, but on instruction decode, caching,
and on data movement of intermediate results between the memory hierarchies. An 
FPGA-based GCN training accelerator with its deep dataflow pipelines is spared
from such data movement by keeping data in-flight between stages, performing the GNN
message-passing operations at a fraction of the energy consumption.

As described in Section~\ref{subsec:full-batch}, full-batch FPGA training introduces 
different breed of challenges, including substantial logic/on-chip buffer resources
for replicating forward/backward pass processing elements and for absorbing memory latencies
for irregular graph accesses. Because 
the working set far exceeds on-chip capacity, data must be streamed off-chip, requiring 
aggressive on-chip reuse for different graph topologies and careful overlap of compute 
with high-latency off-chip accesses. \name addresses these challenges.

\section{Background}
\subsection{Graph Convolutional Network (GCN)}
\label{section:gcn}

A graph neural network (GNN) is a deep encoder which generates node embeddings by exploiting the graph structure
and the available feature information. For the ensuing discussion, a GNN model consists
of an input graph $G = (V, E)$, which could be a single large component.
(for example, a brain neural network) or consisting of several components
(for example, social networks, molecules). $V$ is the set of vertices,
$|V| =  n$; $E$ is the set of edges, $|E| = m$. The set of neighbours
for a node $v$ is represented by $N(v)$, and its degree is denoted by $d_v$.
Each vertex $v$ is associated  with an initial $d$-dimensional feature vector
$\mathbf{x}_v \in \mathbb{R}^d$. These feature vectors can be collected as rows
of feature matrix $\mathbf{X} \in \mathbb{R}^{n \times d}$.
The connectivity between the vertices in $G$ can be represented by an
adjacency matrix $\mathbf{A} \in \{0, 1\}^{(n \times n)}$, where $\mathbf{A}_{u,v} = 1$, if $(u,v) \in E$,
and $0$ otherwise. For each node $v$, a GNN encoder produces a sequence of
hidden representations (or embeddings) over $L$ layers (or message-passing steps).
The feature representation for vertex $v$ after $l$ layers is denoted by $h_v^{l}$.
The initial feature vector is denoted by $h_v^{0} = \mathbf{x}_v$. The final embedding
$h_v^{L}$ obtained after a sequence of $L$ layer computations is denoted by $h_v^{L}$, against
which predictions are made. These feature vectors can be collected
as an output feature matrix $\mathbf{Y}$ (or $\mathbf{X}^{(L)}$)
Intuitively, in each \textit{layer} (message-passing step), the embedding of every vertex is computed by
gathering information from its adjacent neighbours. Thus, by stacking several layers,
information propagates outward from every vertex into its neighbourhood, such that
after layer $l$, the embedding $h_v^{l}$ encodes information about the $l$-hop
neighbourhood for the node $v$.

The \textit{message passing} mechanism enables every layer of the GNN encoder to be aware of the graph structure.
Here, vector messages are transmitted between nodes
and updated them using neural network operations. Several layers of these message passing steps
are stacked together in sequence. Each intermediate layer consumes input feature vectors from the previous
layer, and transforms them using \textit{message passing}, and produces input feature vectors for the
subsequent layer. Each message-passing layer has three conceptual
stages:
\begin{itemize}
  \item \textit{Message Computation}: For each edge, a \textit{message} is computed using the feature representations
        of its end-vertices (and possibly its own feature vector). For a vertex $v$ receiving a message from vertex $u$,
        the message computation for layer $k$ is defined as $m^{(k)}_{u \rightarrow v} = \psi^{(k)}(h_u^{(k-1)}, h_v^{(k-1)}, e_{uv})$
  \item \textit{Aggregation}: At each node $v$, the messages arriving from is neighbours $u \in \mathcal{N}(v)$ are
        combined (or aggregated) by a permutation-invariant operator $\oplus$ (such as elementwise sum, max) into a single vector.
        Thus, $a_v^{(k)} = \underset{u \in \mathcal{N}(v)}\oplus m^{(k)}_{u \rightarrow v}$.
  \item \textit{Update}: A node $v$'s own previous intermediate embedding $h_v^{(k-1)}$ is combined with
        the aggregated message $a_v^{(k)}$ to produce a new embedding for layer $k$: $h_v^{(k)} = \phi^{(k)}(h_v^{(k-1)}, a_v^{(k)})$.
        This is usually followed by an elementwise non-linear differentiable function such as \textit{sigmoid} or a \textit{ReLU}.
\end{itemize}

Thus, a layer can be summarised as a transformation achieved by the application of a trifecta of
$\psi$, $\oplus$, $\phi$ functions in sequence, on the
feature vectors of the active vertices, that is, 
$\mathbf{h}_{i}^{(l+1)} = \phi ( {\mathbf{h}_i}^{(l)}, \underset{j \in N(i)}{\oplus} \psi ( {\mathbf{h}_i}^{(l)}, {\mathbf{h}_j}^{(l)}))$.
A commonly used concrete instance of a GNN layer is the \textit{Graph Convolutional Network (GCN)}.
In a GCN layer, each node gathers the feature
vectors of its neighbours (and itself) and scales them with symmetric normalization weights computed from the degrees of
end-points of the respective edges. These scaled feature vectors
are aggregated and passed through a linear transformation (using a layer-wise learnable
weight matrix $\textbf{W} ^{(k)}$). A differentiable activation $\sigma$ is applied on these vectors
to produce the final layer embedding.
$\mathbf{{h_i}^{(k)}} =  \sigma (\sum_{u \in \mathcal{N}(v) \cup v} \frac{1}{\sqrt{d_v \cdot d_u}} \textbf{W}^{(k)}  \mathbf{h}_v^{(k-1)}) $
The layer computation in the message-passsing model for the GCN model has the following stages:
(1) \textit{apply-edge}/\textit{message} stage, where the feature vectors for each neighbour $j$ of target node $i$
is scaled as $e_{ij}^{(l)} h_{j}^{(l)}$. (2) \textit{gather}/\textit{neighbour aggregation} stage, where all such scaled edge vectors
are aggregated for node $i$: $s_i^{(l)} =\sum_{j \in \mathcal{N}(i)} e_{ij}^{(l)} h_{j}^{(l)}$.
(3) \textit{apply-node}/\textit{update} stage, where the aggregated edge vectors are transformed by the layer weight matrix:
$t_i^{(l)} =  s_i^{(l)} \times W^{(l)^T}$ followed by a layer activation: $h^{(l+1)}_{i} = ReLU(t_i^{(l)})$.
(For convenience of our ensuing discussion on the derivation, we assume that feature-vectors are arranged in row-major order)

The following are the trainable parameter(s): $W^{(l)}$, $0 \leq l < L$, for $L$ layers.
The objective of the training pass is to
minimize the discrepancy between the required output classes and the prediction obtained for each node. This is quantified by a loss quantity $\mathcal{L}$.
The backward pass should derive the derivatives for: (1):
$\pd{\mathcal{L}}{W^{(l)}}$, and (2): $\pd{\mathcal{L}}{h_i^{(l)}}$. The ensuing discussion uses the identities from \cite{matrix-cookbook}. 
To compute $\pd{\mathcal{L}}{h_i^{(l)}}$,
we must compute: $\pd{h_j^{(l+1)}}{h_i^{(l)}}$, where, $\forall j \in \mathcal{N}^{+}_{i}$ ($\mathcal{N}^{+}_{i}$,
is the set of neigbours of node $i$, including the self-loop with $i$). Thus,
%$\pd{h_j^{(l+1)}}{h_i^{(l)}} = \pd{h_j^{(l+1)}}{t_j^{(l)}} \pd{t_j^{(l)}}{h_i^{(l)}} = \pd{h_j^{(l+1)}}{t_j^{(l)}} \left( W^{(l)^T} e_{ji} \right)$.
{\footnotesize\begin{align}
      \pd{h_j^{(l+1)}}{h_i^{(l)}} & = \pd{h_j^{(l+1)}}{t_j^{(l)}} \pd{t_j^{(l)}}{h_i^{(l)}} \nonumber = \pd{h_j^{(l+1)}}{t_j^{(l)}} \left( \pd{t_j^{(l)}}{s_j^{(l)}} \pd{s_j^{(l)}}{h_i^{(l)}} \right)
      = \pd{h_j^{(l+1)}}{t_j^{(l)}} \left( W^{(l)} \pd{\sum_{k \in \mathcal{N}(j)} e_{jk}^{(l)} h_{k}^{(l)}}{h_i^{(l)}} \right)  \nonumber \\
                                  & = \pd{h_j^{(l+1)}}{t_j^{(l)}} \left( W^{(l)} e_{ji} \mathcal{I} \right) = \pd{h_j^{(l+1)}}{t_j^{(l)}} \left(e_{ji} W^{(l)} \right)
      \label{eq:derivative-feat-feat}
    \end{align}}
The gradient of the loss with respect to a feature vector of a node $i$ for layer $l$
is given by
  {\footnotesize
    \begin{align}
      \pd{\mathcal{L}}{h_i^{(l)}} & = \sum_{j \in out(i)} \pd{\mathcal{L}}{h_j^{(l+1)}} \pd{h_j^{(l+1)}}{h_i^{(l)}}
      \label{eq:grad-loss-feat-1}
    \end{align}
  }
By substituting equation (\ref{eq:derivative-feat-feat}) into equation (\ref{eq:grad-loss-feat-1}), we obtain
  {\footnotesize
    \begin{align}
      \pd{\mathcal{L}}{h_i^{(l)}} & =  \left( \sum_{j \in out(i)} \pd{\mathcal{L}}{h_j^{(l+1)}} \pd{h_j^{(l+1)}}{t_j^{(l)}} \left(  e_{ji} \right) \right) \times W^{(l)}
      \label{eq:grad-loss-feat-2}
    \end{align}}
The gradient of the loss with respect to a feature vector of a node $i$ for layer $l$ in equation(\ref{eq:grad-loss-feat-2})
is analogous to the forward pass execution by treating $\pd{\mathcal{L}}{h_j^{(l+1)}} \pd{h_j^{(l+1)}}{t_j^{(l)}}$ as the feature vector, $e_{ij}$ as
the scaling factor for all neighbours $j$ for a given node $i$, and the transposed weight matrix applied after feature aggregation.
{\footnotesize\begin{align}
      \pd{\mathcal{L}}{W^{(l)}} & = \sum_{i}^{}\pd{\mathcal{L}}{h_i^{(l+1)}}\pd{h_i^{(l+1)}}{W^{(l)}} = \sum_{i}^{} \left(\pd{\mathcal{L}}{h_i^{(l+1)}} \pd{h_i^{(l+1)}}{t_i} \right) \pd{(s_i^{(l)} \times W^{(l)^T})}{W^{(l)}} \nonumber \\
& = \sum_{i}^{} \left(\pd{\mathcal{L}}{h_i^{(l+1)}} \pd{h_i^{(l+1)}}{t_i} \right)^{\!\top} s_i^{(l)}
\label{eq:grad-loss-weight}
\end{align}}

As shown in equation (\ref{eq:grad-loss-weight}), the gradient of the loss $\mathcal{L}$ with respect to the weight matrix $W^{(l)}$ is given as
the matrix sum of the outer products of $\left(\pd{\mathcal{L}}{h_i^{(l+1)}} \pd{h_i^{(l+1)}}{t_i^{(l)}} \right)$ and aggregation vectors$s_i^{(l)}$, 
for all nodes $i$. The product $\left(\pd{\mathcal{L}}{h_i^{(l+1)}} \pd{h_i^{(l+1)}}{t_i^{(l)}} \right)$ appears in both $\pd{\mathcal{L}}{h_i^{(l)}}$ (equation \ref{eq:grad-loss-feat-2})
and $\pd{\mathcal{L}}{W^{(l)}}$ (equation \ref{eq:grad-loss-weight}). Thus, the product is pre-computed before computing the derivatives  $\pd{\mathcal{L}}{W^{(l)}}$ and
$\pd{\mathcal{L}}{h_i^{(l)}}$. The vector $h_i^{(l+1)}$ is produced by applying the \textit{ReLU} (element-wise operation) on $t_i^{(l)}$. Thus, the derivative $\pd{h_i^{(l+1)}}{t_i^{(l)}}$ is a diagonal square matrix, whose diagonal is composed of $\{0, 1\}$.
Thus the product $\left(\pd{\mathcal{L}}{h_i^{(l+1)}} \pd{h_i^{(l+1)}}{t_i^{(l)}} \right)$ cleanly degenerates to an elementwise product of $\pd{\mathcal{L}}{h_i^{(l+1)}}$ and the diagonal elements of $\pd{h_i^{(l+1)}}{t_i^{(l)}}$.
\subsection{Full-batch GNN Training on FPGAs}
\label{subsec:full-batch}

Full-batch GNN training on \textit{datacenter} FPGAs incurs several challenges.
First, to extract sufficient dataflow parallelism, several instances of
neighbour aggregation and node transformation processing elements, along with their backward pass counterparts must be
instantiated. This demands substantially higher logic, DSPs, and on-chip memory buffers to improve the memory
bandwidth utilization, and to steer high-dimensional intermediate results without materializing. 
Since FPGAs operate at much lower clock frequencies,
processing elements must run concurrently to absorb latencies.
Second, the working set, namely, graph adjacencies, gradients and all intermediate results, exceed the on-chip BRAM/URAM capacity,
forcing intermediate results to be streamed off-chip. This is compounded by the fact that the intermediate resuts must be retained
for the backward pass gradient computation. Third, the irregularity of graphs causes neighbourhood aggregation traffic 
to dominate off-chip memory requests. This can be alleviated by converting them to on-chip traffic by exploiting reuse characteristics.
Fourth, the weight-gradient step, if specified in the matrix form, needs transposes of graph-sized matrices. 
The dataflow-style processing in \name implements edge/node based local computation and avoids transposes of such matrices. 
Fifth, A single buffer may be consumed by many concurrent dataflow processes; it
requires a fair deadlock-free arbitration of DDR memory ports among multiple concurrent dataflow 
processes to sustain the available memory bandwidth.

\subsection{Architecture of Alveo U250 FPGA}

The Alveo U250 FPGA is a datacenter-class FPGA that is designed to be hosted on a server interfaced over the PCIe interface.
Unlike common FPGAs used for edge usecases, it is not a monolithic die, but contains four distinct dies called \textit{Super Logic Regions(SLRs)}.
mounted on a common silicon interposer using \textit{Stacked Silicon Interconnect} technology. The four SLRs are denoted \texttt{SLR[0]} through \texttt{SLR[3]}.
They are arranged side by side across the interposer. Communication between SLRs is carried by dedicated \textit{Super-Long Lines (SLLs)},
which run through adjacent dies. These \textit{Super-Long Lines} are a finite resource, and paths that cross SLR boundaries incur additional penalty.
The U250 FPGA is also equipped with a 64 GB DDR device memory, with a 16 GB bank connected to each SLR.
A kernel running on one SLR can access the neighbouring SLR's memory banks through the \textit{Super-Long Lines}.
This has practical consequence for mapping algorithms on the super-logic regions. Timing critical paths must be limited to the same
SLR as much possible, and the buffers accessed by the SLR are placed on its corresponding bank to avoid the
penalty incurred by utilizing the \textit{Super-Long Lines} across SLRs. The dynamic reconfigurable regions of the SLRs are where the compiled 
kernels live. The compute logic is programmed look-up tables (LUTs) and flip-flops. The compute logic also makes use of on-chip BRAM/URAM buffers, 
DSP slices, and the AXI interfaces with which kernels interface with the device memory.
\section{Building Blocks - Dataflow Pipeline Stage}
\label{section:dataflow-pipeline}

\begin{figure}[h]
  \centering
  \definecolor{softblue}{RGB}{164,196,232}     % processing elements (blue)
  \definecolor{softblueln}{RGB}{92,132,180}
  \definecolor{softgreen}{RGB}{178,216,178}    % cache controllers (green)
  \definecolor{softgreenln}{RGB}{104,164,104}
  \definecolor{softred}{RGB}{240,180,180}      % arbitrators (red)
  \definecolor{softredln}{RGB}{198,110,110}
  \definecolor{softbluebuf}{RGB}{190,210,240}  % buffers (lighter blue)
  \definecolor{softbluebufln}{RGB}{110,145,190}
  \definecolor{connred}{RGB}{193,39,45}        % bolder red connections
  \definecolor{connblue}{RGB}{28,92,168}       % bolder blue connections
 
  \tikzstyle{processing-element}=[
  draw=black, fill=softblue, rounded corners, thick, minimum width = 3cm
  ]
 
  \tikzstyle{cache-controller}=[
  draw=black, fill=softgreen, minimum width = 1.2 cm, rounded corners, thick
  ]
 
  \tikzstyle{ddr-buffer}=[
  draw=black, fill=softbluebuf, thick
  ]
 
  \tikzstyle{arbitrator}=[
  draw=black, fill=softred, thick, rounded corners
  ]
 
  \resizebox{0.9\textwidth}{!}{
    \centering\begin{tikzpicture}
      \node[processing-element] (pe-0) {\shortstack{\footnotesize{\textbf{\textsf{Processing}}} \\ \footnotesize{\textbf{\textsf{Element}}} \\ \footnotesize{\textbf{\textsf{PE[0]}}}}};
      \node[processing-element, right = 3 of pe-0] (pe-1) {\shortstack{\footnotesize{\textbf{\textsf{Processing}}} \\ \footnotesize{\textbf{\textsf{Element}}} \\ \footnotesize{\textbf{\textsf{PE[1]}}}}};
 
      \draw[thick, dotted]
      ([xshift=-1.9cm, yshift=0.2cm] pe-0.north west)
      -- ([xshift=1.9cm, yshift=0.2cm] pe-1.north east)
      node[above left, font=\footnotesize\bfseries, pos=1.05] {\footnotesize\textbf{\textsf{Previous pipeline stage}}};
 
      \draw[thick, black, ->, >=stealth] ([yshift=0.7cm] pe-0.north) -- (pe-0.north) node[midway, left, font=\footnotesize\bfseries] {\footnotesize\textbf{\textsf{input}}};
      \draw[thick, black, ->, >=stealth] ([yshift=0.7cm] pe-1.north) -- (pe-1.north) node[midway, left, font=\footnotesize\bfseries] {\footnotesize\textbf{\textsf{input}}};
 
      \draw[thick, connred, ->, >=stealth] (pe-1.east) -- ++(1.6cm,0)
      node[midway, above, font=\footnotesize\bfseries] {\footnotesize\textbf{\textsf{output}}}
      node[right, font=\footnotesize\bfseries, align=left] {\footnotesize\textbf{\textsf{Next}}\\\footnotesize\textbf{\textsf{pipeline}}\\\footnotesize\textbf{\textsf{stage}}};
 
      \draw[thick, connred, ->, >=stealth] (pe-0.west) -- ++(-1.6cm,0)
      node[midway, above, font=\footnotesize\bfseries] {\footnotesize\textbf{\textsf{output}}}
      node[left, font=\footnotesize\bfseries, align=left] {\footnotesize\textbf{\textsf{Next}}\\\footnotesize\textbf{\textsf{pipeline}}\\\footnotesize\textbf{\textsf{stage}}};
 
      \node[cache-controller, below = 0.7 of pe-0, xshift = -1.75cm] (cache-controller-b0-0) {\shortstack{\footnotesize{\textbf{\textsf{Buffer}}} \\ \footnotesize{\textbf{\textsf{Proxy}}} \\ \footnotesize{\textbf{C$_{0}$[0]}}}};
      \node[cache-controller, below = 0.7 of pe-0, xshift = 0cm] (cache-controller-b1-0) {\shortstack{\footnotesize{\textbf{\textsf{Buffer}}} \\ \footnotesize{\textbf{\textsf{Proxy}}} \\ \footnotesize{\textbf{C$_{1}$[0]}}}};
      \node[cache-controller, below = 0.7 of pe-0, xshift = 1.75cm] (cache-controller-b2-0) {\shortstack{\footnotesize{\textbf{\textsf{Buffer}}} \\ \footnotesize{\textbf{\textsf{Proxy}}} \\ \footnotesize{\textbf{C$_{2}$[0]}}}};
 
      \node[cache-controller, below = 0.7 of pe-1, xshift = -1.75cm] (cache-controller-b0-1) {\shortstack{\footnotesize{\textbf{\textsf{Buffer}}} \\ \footnotesize{\textbf{\textsf{Proxy}}} \\ \footnotesize{\textbf{C$_{0}$[1]}}}};
      \node[cache-controller, below = 0.7 of pe-1, xshift = 0cm] (cache-controller-b1-1) {\shortstack{\footnotesize{\textbf{\textsf{Buffer}}} \\ \footnotesize{\textbf{\textsf{Proxy}}} \\ \footnotesize{\textbf{C$_{1}$[1]}}}};
      \node[cache-controller, below = 0.7 of pe-1, xshift = 1.75cm] (cache-controller-b2-1) {\shortstack{\footnotesize{\textbf{\textsf{Buffer}}} \\ \footnotesize{\textbf{\textsf{Proxy}}} \\ \footnotesize{\textbf{C$_{2}$[1]}}}};
 
      \node[arbitrator, below = 3 of pe-0] (arbitrator-0) {\shortstack{\footnotesize\textbf{{\textsf{Arbitrator}}} \\ \footnotesize\textbf{{\textsf{A[0]}}}}};
      \node[arbitrator, below = 3 of pe-0, xshift = 3cm] (arbitrator-1) {\shortstack{\footnotesize\textbf{{\textsf{Arbitrator}}} \\ \footnotesize\textbf{{\textsf{A[1]}}}}};
      \node[arbitrator, below = 3 of pe-1] (arbitrator-2) {\shortstack{\footnotesize\textbf{{\textsf{Arbitrator}}} \\ \footnotesize\textbf{{\textsf{A[2]}}}}};
 
      \node[ddr-buffer, below = 1.2 of arbitrator-0] (buffer-0) {\shortstack{\footnotesize{\textbf{\textsf{Buffer}}} \\ \footnotesize{\textbf{M$_0$}}}};
      \node[ddr-buffer, below = 1.2 of arbitrator-1] (buffer-1) {\shortstack{\footnotesize{\textbf{\textsf{Buffer}}} \\ \footnotesize{\textbf{M$_1$}}}};
      \node[ddr-buffer, below = 1.2 of arbitrator-2] (buffer-2) {\shortstack{\footnotesize{\textbf{\textsf{Buffer}}} \\ \footnotesize{\textbf{M$_2$}}}};
 
      \foreach \dx in {-0.15, -0.05, 0.05, 0.15} {
          \draw[thick, connblue, <->, >=stealth]
          ([xshift=\dx cm] arbitrator-0.south) -- ([xshift=\dx cm] buffer-0.north);
          \draw[thick, connblue, <->, >=stealth]
          ([xshift=\dx cm] arbitrator-1.south) -- ([xshift=\dx cm] buffer-1.north);
          \draw[thick, connblue, <->, >=stealth]
          ([xshift=\dx cm] arbitrator-2.south) -- ([xshift=\dx cm] buffer-2.north);
        }
 
      \node[right, font=\footnotesize] at ([xshift=0.25cm] $(arbitrator-0.south)!0.5!(buffer-0.north)$) {\texttt{m\_axi} \textbf{\textsf{channel}}};
      \node[right, font=\footnotesize] at ([xshift=0.25cm] $(arbitrator-1.south)!0.5!(buffer-1.north)$) {\texttt{m\_axi} \textbf{\textsf{channel}}};
      \node[right, font=\footnotesize] at ([xshift=0.25cm] $(arbitrator-2.south)!0.5!(buffer-2.north)$) {\texttt{m\_axi} \textbf{\textsf{channel}}};
 
      \draw[thick, dashed]
      ([xshift=-1.5cm, yshift=0.25cm] buffer-0.north west)
      -- ([xshift=1.5cm, yshift=0.25cm] buffer-2.north east)
      node[below left, font=\footnotesize\bfseries, pos=1] {\tiny{\textbf{\textsf{DDR Memory}}}};
 
      \draw[thick, connblue, ->, >=stealth] ([xshift=-0.2 cm] pe-0.south) -- ([xshift=-0.2 cm] cache-controller-b0-0.north);
      \draw[thick, connblue, ->, >=stealth] ([xshift=-0.2 cm] pe-0.south) -- ([xshift=-0.2 cm] cache-controller-b1-0.north);
      \draw[thick, connblue, ->, >=stealth] ([xshift=-0.2 cm] pe-0.south) -- ([xshift=-0.2 cm] cache-controller-b2-0.north);
      \draw[thick, connblue, ->, >=stealth] ([xshift=-0.2 cm] pe-1.south) -- ([xshift=-0.2 cm] cache-controller-b0-1.north);
      \draw[thick, connblue, ->, >=stealth] ([xshift=-0.2 cm] pe-1.south) -- ([xshift=-0.2 cm] cache-controller-b1-1.north);
      \draw[thick, connblue, ->, >=stealth] ([xshift=-0.2 cm] pe-1.south) -- ([xshift=-0.2 cm] cache-controller-b2-1.north);
 
      \draw[thick, connred] ([xshift=0.2 cm] pe-0.south) -- ([xshift=0.2 cm] cache-controller-b0-0.north);
      \draw[thick, connred] ([xshift=0.2 cm] pe-0.south) -- ([xshift=0.2 cm] cache-controller-b1-0.north);
      \draw[thick, connred] ([xshift=0.2 cm] pe-0.south) -- ([xshift=0.2 cm] cache-controller-b2-0.north);
      \draw[thick, connred] ([xshift=0.2 cm] pe-1.south) -- ([xshift=0.2 cm] cache-controller-b0-1.north);
      \draw[thick, connred] ([xshift=0.2 cm] pe-1.south) -- ([xshift=0.2 cm] cache-controller-b1-1.north);
      \draw[thick, connred] ([xshift=0.2 cm] pe-1.south) -- ([xshift=0.2 cm] cache-controller-b2-1.north);

      \draw[thick, connblue, ->, >=stealth] ([xshift=-0.2 cm] cache-controller-b0-0.south) -- ([xshift=-0.2 cm] arbitrator-0.north);
      \draw[thick, connblue, ->, >=stealth] ([xshift=-0.2 cm] cache-controller-b0-1.south) -- ([xshift=-0.2 cm] arbitrator-0.north);
      \draw[thick, connblue, ->, >=stealth] ([xshift=-0.2 cm] cache-controller-b1-0.south) -- ([xshift=-0.2 cm] arbitrator-1.north);
      \draw[thick, connblue, ->, >=stealth] ([xshift=-0.2 cm] cache-controller-b1-1.south) -- ([xshift=-0.2 cm] arbitrator-1.north);
      \draw[thick, connblue, ->, >=stealth] ([xshift=-0.2 cm] cache-controller-b2-0.south) -- ([xshift=-0.2 cm] arbitrator-2.north);
      \draw[thick, connblue, ->, >=stealth] ([xshift=-0.2 cm] cache-controller-b2-1.south) -- ([xshift=-0.2 cm] arbitrator-2.north);
 
      \draw[thick, connred] ([xshift=0.2 cm] cache-controller-b0-0.south) -- ([xshift=0.2 cm] arbitrator-0.north);
      \draw[thick, connred] ([xshift=0.2 cm] cache-controller-b0-1.south) -- ([xshift=0.2 cm] arbitrator-0.north);
      \draw[thick, connred] ([xshift=0.2 cm] cache-controller-b1-0.south) -- ([xshift=0.2 cm] arbitrator-1.north);
      \draw[thick, connred] ([xshift=0.2 cm] cache-controller-b1-1.south) -- ([xshift=0.2 cm] arbitrator-1.north);
      \draw[thick, connred] ([xshift=0.2 cm] cache-controller-b2-0.south) -- ([xshift=0.2 cm] arbitrator-2.north);
      \draw[thick, connred] ([xshift=0.2 cm] cache-controller-b2-1.south) -- ([xshift=0.2 cm] arbitrator-2.north);
 
      \node[draw=black, fill=white,
        anchor=north west, align=left, inner sep=3pt,
        font=\footnotesize] (legend) at ([xshift=0.5cm] cache-controller-b2-1.north east) {
        \begin{tikzpicture}[baseline]
          \draw[thick, connblue, ->, >=stealth] (0,0.35) -- (0.7,0.35);
          \node[right, font=\footnotesize] at (0.75,0.35) {\textbf{\textsf{Request stream}}};
          \draw[thick, connred] (0,0) -- (0.7,0);
          \node[right, font=\footnotesize] at (0.75,0) {\textbf{\textsf{Data stream}}};
        \end{tikzpicture}
      };
 
    \end{tikzpicture}}
  \caption{Building Block of the GCN Training Accelerator}
  \label{fig:building-block}
\end{figure}
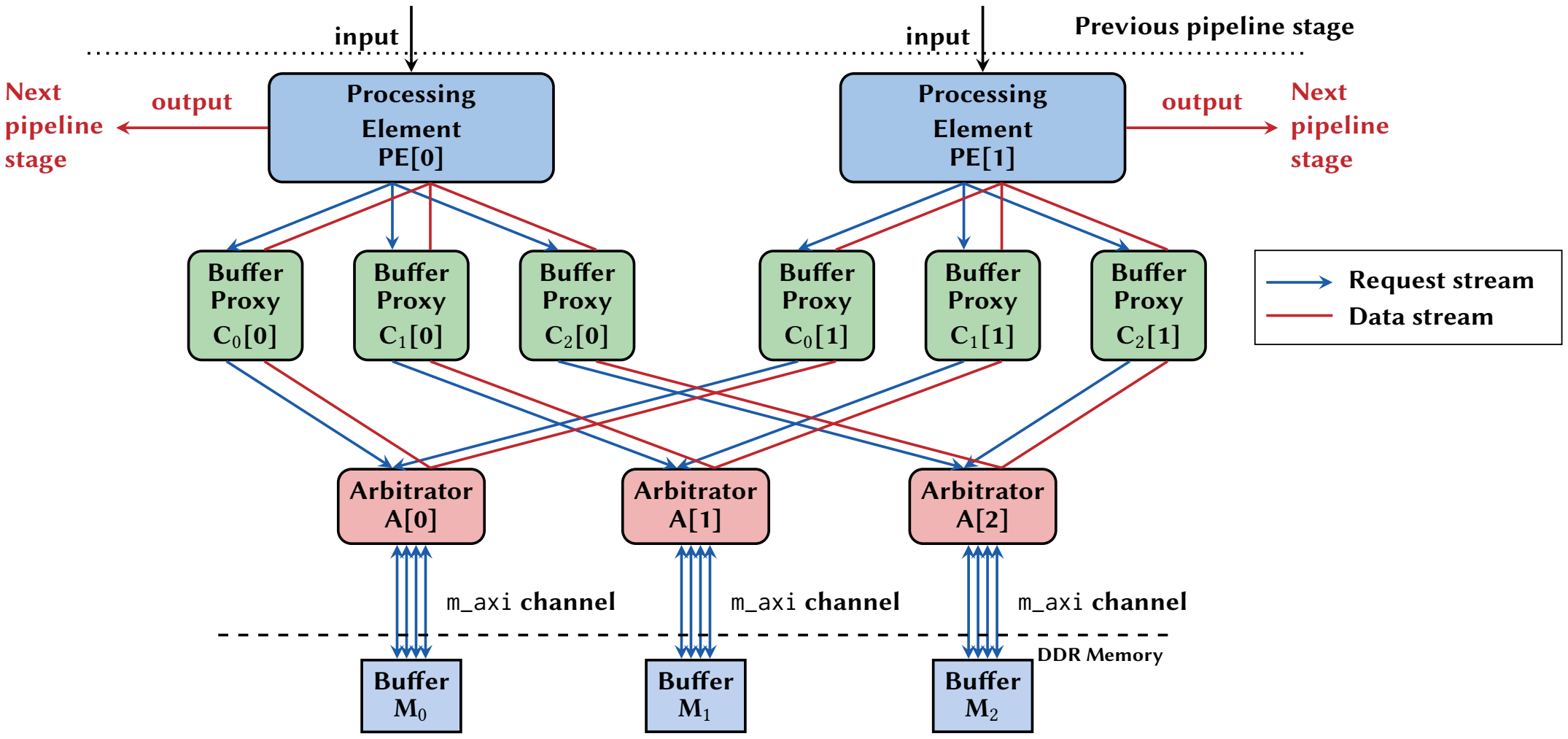

The GCN training accelerator is built upon an efficient dataflow-based pipeline architecture.
Each dataflow pipeline stage (as shown in Figure~\ref{fig:building-block}) is specialized for
a specific operation, such as edge aggregation or node transformation. A sequence of these dataflow
stages is connected with the help of FIFO streams. Each stage consumes data from a predecessor stage/memory,
applies a stage-specific transformation, and produces results for the successor stage/memory.
Hence, the pipelining strategy keeps several intermediate results in flight so that different phases of
edge or node transformation are processed concurrently. Each pipeline stage instantiates
$P$ processing elements that concurrently perform a specific task on disjoint contiguous
ranges of nodes or edges. This helps the stage to extract sufficient parallelism from the
dataflow pipeline. Each processing element requires access to $B$ distinct off-chip memory buffers.
Figure~\ref{fig:building-block} illustrates a dataflow pipeline stage with $P=2$ processing elements
(namely, \texttt{PE[0]} and \texttt{PE[1]}) and $B=3$ buffers ($\mathtt{M_0}$, $\mathtt{M_1}$,
and $\mathtt{M_2}$). Vitis HLS prohibits the same global memory buffers from being accessed
by multiple concurrent dataflow processes. Instead, we introduce additional arbitrator and buffer proxy processes.
For full-batch GCN training, the entire graph, along with the intermediate
aggregation buffers, the node-feature vectors, gradients and the trainable weight matrices cannot
fit simultaneously within the limited on-chip BRAM/URAM buffers. Thus, they are resident on the
substantially larger off-chip DDR memory, and their access by the processing elements is mediated by
the arbitrator and buffer proxy processes.

The \emph{buffer proxy} processes handle access to the memory on behalf of the processing elements.
For $B$ distinct off-chip memory buffers accessed by $P$ PEs, each processing element is
assigned $B$ buffer proxy processes. In Figure~\ref{fig:building-block}, each buffer proxy labelled $\mathtt{C_j[i]}$
manages all access to the $\mathtt{j}^{th}$ off-chip buffer on behalf of the $\mathtt{i}^{th}$
processing element. As discussed later, these buffer proxies can be specialized to support
reuse/streaming access patterns for the off-chip buffer. The processing elements and their
respective buffer proxies interact over a request-response protocol facilitated over HLS FIFO streams.
Every processing element \texttt{PE[i]} seeking to access the $\mathtt{j}^{th}$ off-chip buffer
forward its request to its buffer proxy $\mathtt{C_j[i]}$ (over a
$\textcolor{blue}{\rightarrow}$ request stream). Upon resolving this request, the
buffer proxy $\mathtt{C_j[i]}$ responds with the data requested from the buffer $\mathtt{M_j}$
to the processsing element \texttt{PE[i]} (over 128-bit/256-bit wide $\mathbf{\textcolor{red}{--}}$
data bus), that transfers data in a packed manner.

Each \emph{memory arbitrator} process \texttt{A[i]} \textit{owns} an off-chip buffer $\mathtt{M_i}$
in the dataflow pipeline stage. It functions as the interface between the
buffer's \texttt{m\_axi} DDR port and the buffer proxy processes $\mathtt{C_i[j]} |_{j = 0}^{P-1}$.
Each such arbitrator process receives $P$ address request lanes
and $P$ data lanes from each of those $P$ buffer proxies (acting on behalf of their respective
processing elements). It serves data from the single DDR interface it owns corresponding to the
requests from its associated buffer proxies, by multiplexing among them in a round-robin fashion.

As we shall see further, this arrangement of decoupling memory-buffer accesses into separate processes
overlaps the compute tasks (in the processing elements) with data movement to/from the global memory,
and reduces the possibility of stalling the dataflow stages. Thus, a dataflow pipeline stage comprises
processing elements on the compute plane, and memory controller and arbitrator processes on the data plane,
for interfacing with the global memory buffers. As an example of serving feature vectors that exhibit
reuse characteristics from a memory buffer, let us assume processing element \texttt{PE[0]} requires a
feature vector to be fetched from buffer $\mathtt{M_1}$. The processing element \texttt{PE[0]} sends a
request to its buffer proxy  $\mathtt{C_1[0]}$, acting as a proxy for the off-chip buffer $\mathtt{M_1}$.
To enable reuse characteristics, the buffer proxy $\mathtt{C_1[0]}$ is specialized as a feature-vector
reuse cache. If the requested data is available on $\mathtt{C_1[0]}$'s on-chip buffer, it serves the
requested feature vector promptly to the processing element \texttt{PE[0]}. Otherwise, $\mathtt{C_1[0]}$
forwards the request to the buffer's arbitrator \texttt{A[1]}. The arbitrator process \texttt{A[1]}
fetches the data from the DDR memory in a burst and forwards it back to the requesting buffer proxy
$\mathtt{C_1[0]}$. Subsequently, this buffer proxy process serves the fetched data to its requesting
processing element \texttt{PE[0]}. The HLS code fragments corresponding to these building block processes
are discussed in Section~\ref{appendix-building-block}

The performance of the training accelerator is governed by the memory traffic with the off-chip
DDR memory. Two classes of memory accesses are exhibited by GCN training. A specialized variant of
a buffer proxy is used to cater to each type of memory access.
Of the first kind, the feature-vector of a node appearing as a common neighbour to several other target nodes,
is fetched multiple times within an epoch for neighbourhood aggregation. Memory traffic to the off-chip
DDR memory can be reduced substantially if such accesses can be served from the on-chip BRAM/URAM buffers instead.
As discussed in Section~\ref{sec:set-assoc-cache}, we use a \textit{reference-counted set-associative cache}, with a
replacement policy that approximates the future reuse of such feature vectors.
Of the second kind, streaming contiguous blocks of feature vector or graph data that is used exactly once
into the processing elements, does not exhibit reuse characteristics within an epoch.
As discussed in Section~\ref{sec:streaming}, we can use a streaming buffer implementation that
exploits memory bursting. The buffer proxy implementation associated with a buffer is chosen according
to the nature of reuse in the processing element's memory access patterns.

\subsection{Reference count set-associative cache for reuse-based accesses}
\label{sec:set-assoc-cache}

Logically, the cache's on-chip buffer is an array of lines, each wide enough to hold the largest feature vector.
Each line is tagged with a node's identifier. These lines are divided equally into sets, and each set holds a fixed $w$
number of lines, or \textit{ways}.  Physically, the buffer is partitioned cyclically so that consecutive words
can be read in parallel to feed the 128-bit/256-bit-wide internal buses (shown in purple lines, in Figure~\ref{fig:building-block}).

Every installed line is associated with a \textit{reference count}. It serves as an approximate indicator
of the number of times the requested node's feature vector is anticipated to be requested in the future
within the epoch. This reference count is decremented on each hit to account for the remaining uses.
As we shall see subsequently, the reference count serves as a crucial deciding parameter in our
cache's replacement policy: when an incoming request conflicts with the lines in its candidate set,
its value determines whether a \textit{victim line} (line with the least reference count in the set)
can be preserved or evicted.
We initialize this count with the requesting node's degree.

The tags and reference-count arrays are partitioned cyclically by the number of ways so that
the tags and the reference counts for the required set can be inspected within a single clock cycle.
On a memory request, the set for a node $n$ is determined by $\left\lfloor n\ mod\ s \right\rfloor$ (where, $s$
is the number of sets). Hit/miss detection is performed in parallel. Hit detection forms a
one-hot vector, and the matching way is served to the requesting processing element.
The victim way is identified using a balanced comparator tree of depth $\mathcal{O}(log_2(w))$.

\newcommand{\violet}[1]{\textcolor{violet}{#1}}
\newcommand{\purple}[1]{\textcolor{purple}{#1}}
\newcommand{\black}[1]{\textcolor{black}{#1}}
\newcommand{\blue}[1]{\textcolor{blue}{#1}}
\newcommand{\teal}[1]{\textcolor{teal}{#1}}
\newcommand{\white}[1]{\textcolor{white}{#1}}

\begin{figure}
  \tikzset{
    every node/.append style={font=\linespread{0.8}\sffamily}
  }
  \centering
  \begin{minipage}[c]{0.51\textwidth}
    \centering
    \resizebox{\linewidth}{!}{\begin{tikzpicture}[
        moore state/.style={
            state,
            circle,
            minimum size=1cm,
            align=center,
            draw=black,
            line width=1.1pt,
            font=\sffamily,
            inner sep=1pt
          },
        -{Latex},
        line width=1.1pt,
        draw=violet!35!black,
        every edge/.style={draw=violet!35!black, line width=1.1pt, font=\sffamily\small}
        ]

        \node[moore state, initial, initial text=\sffamily\small Start] (start) {
          \textbf{{\scriptsize WAIT\_REQ}}
        };

        \node[moore state, right = 1cm of start] (lookup) {
          \textbf{{\scriptsize LOOKUP}}
        };

        \node[moore state, accepting, below left =1.0cm and 0.5cm of start] (done) {
          \scriptsize \textbf{DONE}
        };

        \node[moore state,  right=3cm of lookup] (hit) {
          \textbf{\scriptsize {HIT}}
        };

        \node[moore state,  below right=0.6cm and 1.2cm of lookup] (miss) {
          \textbf{\scriptsize {MISS}}
        };

        \node[moore state,  below left=0.45cm and 1.5cm of miss] (forward) {
          \textbf{\scriptsize {FORWARD}}
        };

        \node[moore state,  below right=0.45cm and 0.5cm of miss] (install) {
          \textbf{\scriptsize {INSTALL}}
        };

        \path
        (start) edge node[above, pos=0.5] {\footnotesize \violet{req}} (lookup)
        (start) edge node[left, pos=0.25] {\footnotesize \violet{end}} (done)
        (lookup) edge node[above, pos=0.5] {\footnotesize \violet{Hit? = yes}} (hit)
        (lookup) edge node[above right, pos=0.5, xshift=-1.8mm] {\footnotesize \violet{Hit? = no}} (miss)

        (miss) edge node[left, pos=0.1] {\footnotesize $\violet{\mathrm{live_{in} \le live_{victim}}}$} (forward)
        (miss) edge node[above right, pos=0.5] {\footnotesize $\violet{\mathrm{live_{in} > live_{victim}}}$} (install)

        (hit.135) edge[bend right=15] node[above] {\footnotesize \violet{done}} (start.55)
        (forward) edge[bend left=0] node[right] {\footnotesize \violet{done}} (start);
        \draw[-{Latex}] (install.south) -- ++(0, -0.5cm) -| node[pos=0.45, above] {\footnotesize \violet{done}} (start.south);
      \end{tikzpicture}}
  \end{minipage}%
  \hfill
  \begin{minipage}[c]{0.47\textwidth}
    \centering
    \sffamily\scriptsize
    \renewcommand{\arraystretch}{1}
    \begin{tabularx}{\linewidth}{@{}l >{\raggedright\arraybackslash}X@{}}
      \toprule
      \textbf{State}   & \textbf{Actions}                                                                                                                                \\
      \midrule
      \textbf{LOOKUP}  & Compare tags.                                                                                                                                   \\
      \textbf{HIT}     & \purple{Serve the line}; \purple{decrement live count:} \blue{\texttt{live-=1}}.                                                                \\
      \textbf{MISS}    & \purple{Issue burst-read} for feature vector via memory arbitrator; \purple{compare live-counts} of victim and response lines.                  \\
      \textbf{FORWARD} & \purple{Serve fetched line} to PE; \purple{decay:} \blue{\texttt{live-=1}} for every resident line in set.                                      \\
      \textbf{INSTALL} & \purple{Evict victim} line; \purple{install incoming line} with \blue{\texttt{live = live\textsubscript{in}}}; \purple{forward} installed line. \\
      \bottomrule
    \end{tabularx}
  \end{minipage}
  \caption{Replacement Policy of Reference count set-associative cache.}
  \label{fig:replacement-policy}
\end{figure}

Figure~\ref{fig:replacement-policy} shows the replacement policy adopted by our cache.
On a miss, a burst read request is issued to the memory arbitrator to fetch the
node's feature vector. Once the newly fetched line arrives, its initial reference counts
(carried by its request) is compared with the current reference count of the victim line.
If the reference count of the incoming line is greater than that of the victim line,
the victim is evicted, and the incoming line is installed in its place.
Otherwise, the victim line is preserved, the fetched line is forwarded directly to the processing
element without caching, and the reference count of all resident ways in the set
is decremented by one.
This policy improves the hit-rate for the feature vectors in several ways:
\begin{itemize}
  \item Reference counting ranks the ways within a set by their remaining future reuses. Thus,
        displacing the set's victim line if its reference count is lower than the incoming request,
        or forwarding the fetched line whenever its reference count is lower than those of the
        resident ways, preserves hub nodes' feature vectors from premature eviction.
  \item By decrementing the reference count on every hit, we avoid the possibility of an installed line
        with a high reference count from being resident immortally.
  \item While a line initially installed with a high reference count ages with reuse accesses
        and is eventually displaced by our replacement policy, it may be reinstalled again in
        the same set with a future cache miss. Since there are fewer further hits to decrement the
        reference count, it remains high and stale, holding the line captive. To avoid this poisoning,
        the reference counts within a candidate set age in proportion to how long one of its lines has
        been served as a hit for a sequence of future forwarding misses. Thus, a line with a stale high
        reference count ages with non-reuse accesses to the set, and is eventually displaced.
\end{itemize}

The performance of the reference-counted set-associative cache for feature vectors depends
on how well the latency of the miss-path is absorbed. A naive implementation can handle
cache bookkeeping (tags and reference counting), manage on-chip cache buffers, and handle
requests/responses to/from the memory arbitrator inside a loop within a single dataflow process, thereby serving
responses in the same order as the requests. However, this state machine suffers from an inherent
limitation of serving one request (from the hit/miss path) completely before advancing to the
subsequent request. Since multiple requests are not allowed to be in-flight within the cache controller,
a miss exposes the full request-response memory latency. This exposed latency, coupled with the limited capacity
in the cache controller's request channel, propagates stalls temporarily through the
upstream dataflow producers, which persist until the single in-flight outstanding request is resolved.

\newcommand{\Violet}[1]{\textcolor{violet}{#1}}
\newcommand{\Purple}[1]{\textcolor{purple}{#1}}
\newcommand{\Black}[1]{\textcolor{black}{#1}}
\newcommand{\Blue}[1]{\textcolor{blue}{#1}}
\newcommand{\Teal}[1]{\textcolor{teal}{#1}}

\newcommand{\ColorBox}[2][yellow!50]{%
  \colorbox{#1}{\parbox{\dimexpr\linewidth-2\fboxsep}{\strut #2\strut}}%
}

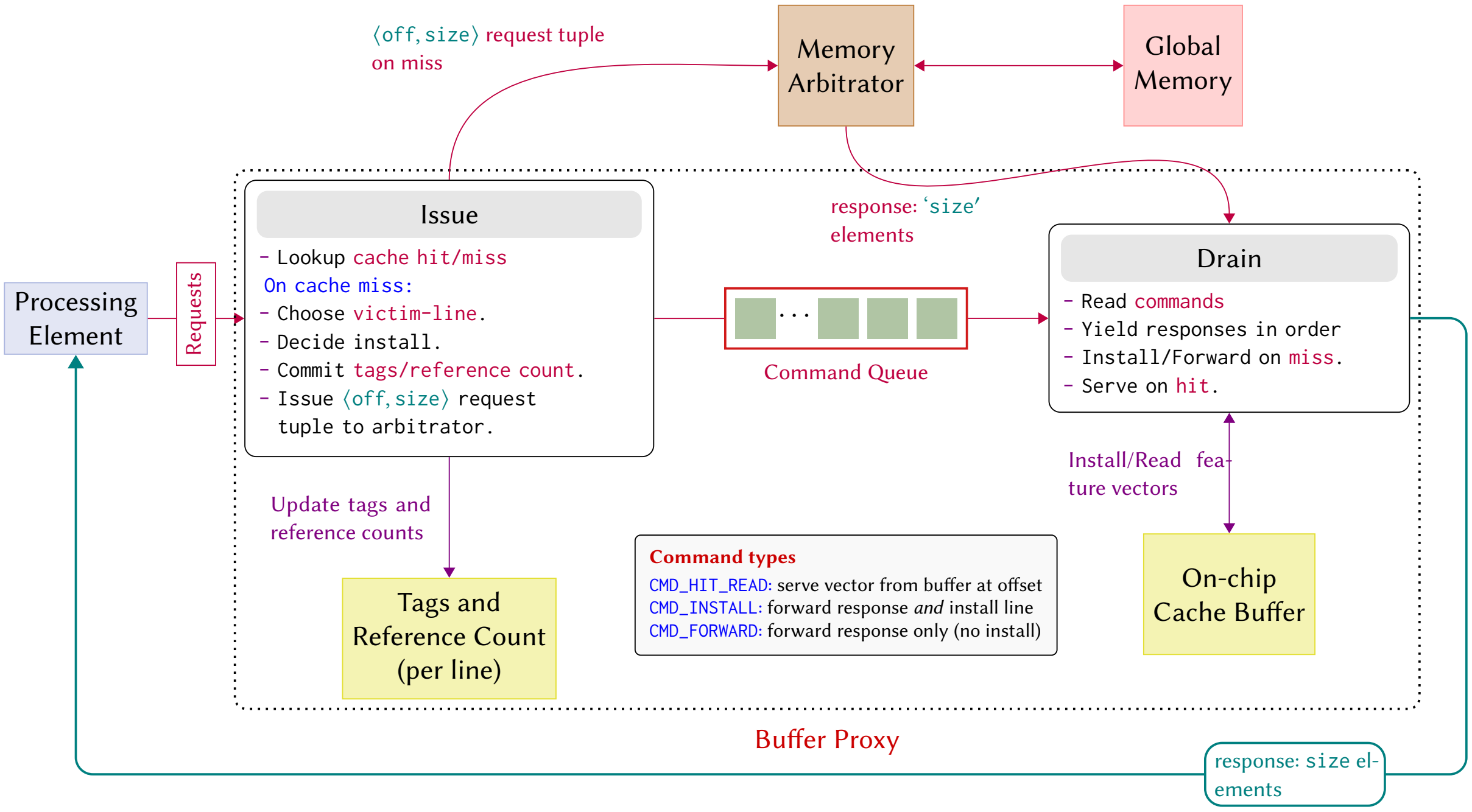
\begin{figure}[h]
  \centering
  \resizebox{\textwidth}{!}{\begin{tikzpicture}[font=\linespread{1}\sffamily]
      \tikzstyle{header}=[draw, rectangle, rounded corners, minimum height=0.6 cm, minimum width=4.8 cm, draw=white, fill=black!10]
      \tikzstyle{content}=[minimum width=4.8 cm, text width=4.6cm, draw=white, font=\linespread{1}\ttfamily\footnotesize]
      \tikzstyle{header2}=[draw, rectangle, rounded corners, minimum height=0.6 cm, minimum width=4.2 cm, draw=white, fill=black!10]
      \tikzstyle{content2}=[minimum width=4.2 cm, text width=4cm, draw=white, font=\linespread{1}\ttfamily\footnotesize]
      \tikzstyle{address}=[draw, rectangle, minimum height=0.6 cm, minimum width=1 cm, text width=0.9cm, draw=white, fill=white]
      \tikzstyle{queue-box}=[rectangle, minimum width=0.5 cm, minimum height=0.5 cm, fill=color-one]
      \tikzstyle{pe}=[rectangle, align=center, fill=color-F!50, draw=color-F!150]
      \tikzstyle{cache}=[rectangle, align=center, fill=color-four!75, draw=color-four!200, minimum height=1.5cm]
      \tikzstyle{arbitrator}=[rectangle, align=center, fill=brown!40, draw=brown, minimum height=1.5cm]
      \tikzstyle{memory}=[rectangle, align=center, fill=color-A!40, draw=color-A, minimum height=1.5cm]

      \matrix[] (m1){
        \node [header] (issue-head) {Issue};                                   \\
        \node [content, above=1mm of issue-head] (issue-content) {
          \violet{-}	Lookup \Purple{cache hit/miss}  \newline
          \Blue{On cache miss:} \newline
          \violet{-}	Choose \Purple{victim-line}. \newline
          \violet{-}	Decide install. \newline
          \violet{-}	Commit \Purple{tags/reference count}. \newline
          \violet{-}	Issue $\Teal{\mathtt{\langle off, size \rangle}}$ request \newline
          \textcolor{white}{-}  tuple to arbitrator.
        }; \\
      };
      \node[draw=black, rounded corners, fit=(issue-head) (issue-content)](issue) {};

      \node[queue-box, right = 1cm of issue] (queue-1) {};
      \node[minimum width=0.5 cm, minimum height=0.5 cm, right = 0cm of queue-1, inner sep=0] (queue-dots) {$\cdots$};
      \node[queue-box, right = 0cm of queue-dots] (queue-2) {};
      \node[queue-box, right = 0.1cm of queue-2] (queue-3) {};
      \node[queue-box, right = 0.1cm of queue-3] (queue-4) {};
      \node[draw=bostonuniversityred!90, thick, fit=(queue-1)(queue-4)](queue) {};
      \node[below = 0.05 of queue, align = center] (command-queue-bar) {\footnotesize\Purple{Command Queue}};

      \matrix[right = 1cm of queue, yshift=-0.2cm] (m1){
        \node [header2] (drain-head) {Drain};                                       \\
        \node [content2, above=1mm of drain-head] (drain-content) {
          \violet{-}	Read \Purple{commands}  \newline
          \violet{-}	Yield responses in order  \newline
          \violet{-}	Install/Forward on \Purple{miss}. \newline
          \violet{-}  Serve on \Purple{hit}.
        }; \\
      };
      \node[draw=black, rounded corners, fit=(drain-head) (drain-content)](drain) {};

      \node[cache, below = 1.5 of issue] (tags-reference-count) {Tags and \\ Reference Count \\ (per line)};
      \node[cache, below = 1.5 of drain] (the-cache) {On-chip \\ Cache Buffer};
      \node[pe, left = 1.2 of issue] (processing-elements) {Processing \\ Element};
      \node[arbitrator, above = 2.0 of queue] (memory-arbitrator) {Memory \\ Arbitrator};
      \node[memory, right = 2.6 of memory-arbitrator] (ddr-mem) {Global \\ Memory};

      \draw[{Triangle}-{Triangle}, color=purple] (memory-arbitrator) to[] (ddr-mem);
      \draw[-, color=purple] (issue) to[] (queue);
      \draw[-{Triangle}, color=purple] (queue) to[] (drain);

      \draw[-{Triangle}, violet] (issue) to[]
      node[left, align=left, fill=white, pos=0.5, xshift=-1mm]
        {\footnotesize\parbox{2cm}{Update tags and reference counts}}
      (tags-reference-count);

      \draw[-{Triangle}, purple] (processing-elements) to[]
      node[left, align=left, yshift=7mm, xshift=0mm, rotate=90, draw, fill=white]
        {\footnotesize{Requests}}
      (issue);

      \draw[{Triangle}-{Triangle}, violet] (drain) to[]
      node[left, align=left, pos=0.5, xshift=1.2mm]
        {\footnotesize\parbox{2cm}{Install/Read feature vectors}}
      (the-cache);

      \node[draw=black, rounded corners, dotted, thick, fit=(issue)(drain)(the-cache)(tags-reference-count)] (buffer-proxy-dots) {};
      \node[below = 0.1 of buffer-proxy-dots] () {{\textcolor{bostonuniversityred}{Buffer Proxy}}};

      \draw[-{Triangle}, purple] (issue.north) to[out=90, in=180]
      node[left, align=left, yshift=3mm, xshift=6.5mm]
        {\parbox{2.9cm}{\footnotesize{$\mathtt{\textcolor{teal}{\langle off, size \rangle}}$} request tuple on miss}}
      (memory-arbitrator.west);

      \draw[-{Triangle}, purple] (memory-arbitrator.south) to[out=270, in=90]
      node[left, align=left, yshift=-5.5mm, xshift=0.5mm]
        {\parbox{2.5cm}{\footnotesize{response: $\mathtt{\textcolor{teal}{`size'}}$} \\ \footnotesize{elements}}}
      (drain.north);

      \node[align=left, font=\linespread{1}\scriptsize\sffamily, below=23mm of queue, draw, rounded corners=2pt,
        fill=gray!5, inner sep=5pt] (leg) {
        \textcolor{bostonuniversityred}{\textbf{Command types}}\\[2pt]
        \Blue{\texttt{CMD\_HIT\_READ}:} serve vector from buffer at offset\\
        \Blue{\texttt{CMD\_INSTALL}:} forward response \emph{and} install line\\
        \Blue{\texttt{CMD\_FORWARD}:} forward response only (no install)};

      \coordinate (lowpt) at ([yshift=-0.8cm]buffer-proxy-dots.south);
      \draw[-{Triangle}, teal, thick, rounded corners=6pt]
      (drain.east) --  ([xshift=0.7cm]drain.east)
      |- node[left, align=left, fill=white, xshift=-1cm, draw]
        {\parbox{2cm}{\footnotesize{response: $\mathtt{\textcolor{teal}{size}}$ elements}}} (processing-elements.south |- lowpt)
      -- (processing-elements.south);
    \end{tikzpicture}}

  \caption{Feature-vector Cache}
  \label{fig:on-chip-cache-buffer}
\end{figure}

As illustrated in Figure~\ref{fig:on-chip-cache-buffer}, we decouple request-\textit{issue}
from response-\textit{drain} into two communicating dataflow processes connected via a \textit{command queue},
to allow multiple in-flight requests to be accommodated by the cache controller.
Since the two processes run concurrently, the memory latency can be overlapped across misses
rather than being exposed per miss. The \textit{issue} stage receives a stream of
requests from the processing elements. It maintains tags and reference counts for each line, to
identify a cache hit/miss, and to compute the install decision (victim way, offset, or whether to cache)
in the event of a cache miss. For either cache miss or hit, the \textit{issue} process enqueues a
command over a command queue, and then moves immediately to the next request without waiting.
Each such command indicates the request status (cache hit, cache miss), the installation decision
in the event of a cache miss, and the offset within the cache buffer, to install
(for a cache miss, if necessary) or to serve from (for a cache hit).
For each cache miss, the \textit{issue} stage also sends a ($\langle\mathtt{off, size}\rangle$)
pair to the arbitrator to fetch the required feature vector of `\texttt{size}' blocks at an offset
`\texttt{off}' from the global memory buffer. Thus, the memory arbitrator can potentially be exposed to a
pipeline of outstanding requests rather than one request at a time. The responses from the memory arbitrator
are consumed by the \textit{drain} process, in the same order as the requests. Before enqueueing a command,
the \textit{issue} process updates the tags/reference counts. Furthermore, in the event of a cache miss,
the decision to install a line is committed before the request is sent by the \texttt{issue} process
to the memory arbitrator. Thus subsequent in-flight requests to the same line could be treated as hits
rather than being treated as redundant misses.

The \textit{drain} process yields feature vectors to the processing elements in the same order as
their corresponding requests. It dequeues commands in sequence; each command instructs the
\textit{drain} process on managing the on-chip cache buffer and responses from the memory arbitrator.
The command bearing \texttt{CMD\_HIT\_READ} instructs the \textit{drain} stage to read the
feature vector from the on-chip cache buffer from the offset specified by the command.
The \texttt{CMD\_FORWARD} and \texttt{CMD\_INSTALL} commands are issued if the \textit{issue}
process has determined the request to be a cache miss. For the \texttt{CMD\_INSTALL} command,
the \textit{drain} stage receives a sequence of `\texttt{size}' blocks from the arbitrator.
It forwards them directly to the processing element while installing them in the on-chip cache
buffer at the set/way specified in the command. The \texttt{CMD\_FORWARD} command is identical
to \texttt{CMD\_INSTALL} except that the response from the memory arbitrator is forwarded
directly to the processing element without installing the line.

\subsection{Streaming Buffers}
\label{sec:streaming}

Similar to the reference-counted cache, the streaming buffer mechanism also comprises
two concurrent processes: (1) an issue process and (2) a drain process.

The \textit{issue} process receives a sequence of requests from the processing elements.
Each request of length $K$ is segmented into ($\lfloor K/C \rfloor + 1$) smaller block requests
of burst size $C$ to be issued to the memory arbitrator. 
As discussed in Section~\ref{sec:memory-arbitrator}, the memory arbitrator multiplexes requests among the streaming
buffers in a round-robin fashion. A single large request from one streaming buffer exposes its
latency to other requesting streaming buffers. Thus, the segmentation of a larger request
into a sequence of smaller burst requests (1) cooperates with the fairness of the memory arbitrator;
(2) prevents the memory arbitrator from being dominated by large requests, which can starve
requests from other processing elements from being served; (3) eagerly improves the parallelism
among the processing elements as they concurrently work on smaller slices of their full response.

The \textit{drain} process consumes response blocks from the arbitrator and forwards them to the
processing element's FIFO response data stream at an initiation interval of one. The FIFO depth
between the drain process and the memory arbitrator is maintained at $2 \times C$, twice the capacity
for two responses. This double-buffering mechanism provides capacity for one response line
drain to the processing element while another is fetched and refilled from the memory subsystem.
This also allows the memory arbitrator to drain fetched data and conveniently frees it to
serve requests from other memory controllers.

Thus, combining the decoupled \textit{issue} and \textit{drain} processes with double buffering
yields a `refill-while-serving' paradigm. This also lets the memory latency of fetching subsequent
segments be subsumed by serving previously fetched segments to the processing elements. Streaming buffers
also have equivalent counterparts for burst memory-write operations, where the drain process conveys
data produced by the processing element to the DDR memory buffer through the memory arbitrator.

\subsection{Memory Arbitrator}
\label{sec:memory-arbitrator}

\newcommand{\vaddr}[1]{\textcolor{violet}{#1}}
\newcommand{\off}[1]{\textcolor{purple}{#1}}
\newcommand{\ins}[1]{\textcolor{black}{#1}}
\newcommand{\reg}[1]{\textcolor{blue}{#1}}
\newcommand{\qual}[1]{\textcolor{teal}{#1}}

\newcommand{\cbox}[2][yellow!50]{%
  \colorbox{#1}{\parbox{\dimexpr\linewidth-2\fboxsep}{\strut #2\strut}}%
}

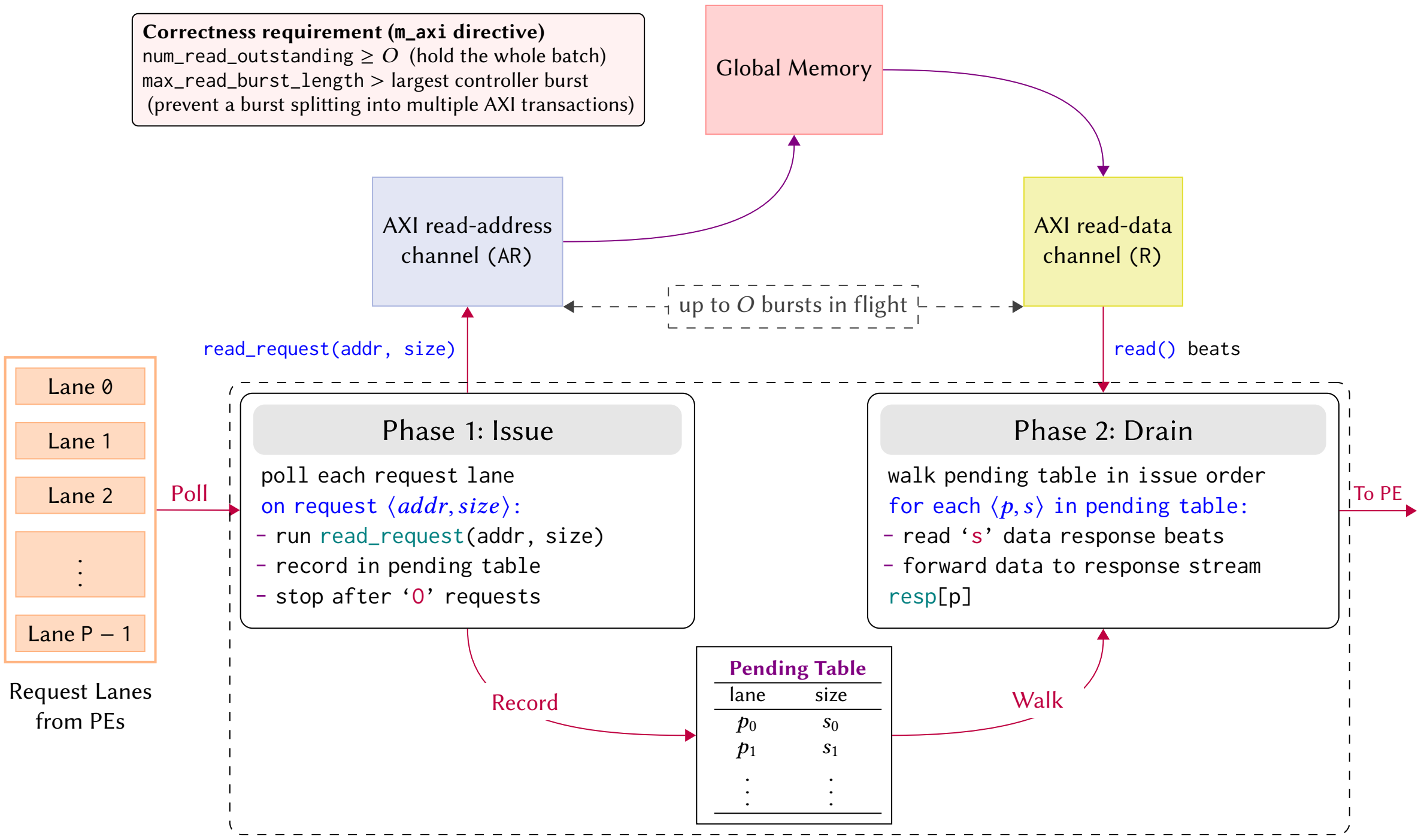
\begin{figure}[h]
  \resizebox{\textwidth}{!}{\begin{tikzpicture}[font=\linespread{1}\sffamily]
      \tikzstyle{header}=[draw, rectangle, rounded corners, minimum height=0.6 cm, minimum width=5 cm, draw=white, fill=black!10]
      \tikzstyle{instruction}=[minimum width=5 cm, text width=4.8cm, draw=white, font=\linespread{1}\ttfamily\footnotesize]
      \tikzstyle{address}=[draw, rectangle, minimum height=0.6 cm, minimum width=1 cm, text width=0.9cm, draw=white, fill=white]

      \tikzstyle{header2}=[draw, rectangle, rounded corners, minimum height=0.6 cm, minimum width=5.2 cm, draw=white, fill=black!10]
      \tikzstyle{instruction2}=[minimum width=5.2 cm, text width=5cm, draw=white, font=\linespread{1}\ttfamily\footnotesize]
      \tikzstyle{address2}=[draw, rectangle, minimum height=0.6 cm, minimum width=1 cm, text width=0.9cm, draw=white, fill=white]

      \tikzstyle{axi-address}=[rectangle, align=center, fill=color-F!50, draw=color-F!150,  minimum height=1.5cm, font=\linespread{1}\sffamily\footnotesize]
      \tikzstyle{axi-data}=[rectangle, align=center, fill=color-four!75, draw=color-four!200, minimum height=1.5cm, font=\linespread{1}\sffamily\footnotesize]
      \tikzstyle{memory}=[rectangle, align=center, fill=color-A!40, draw=color-A, minimum height=1.5cm, font=\linespread{1}\sffamily\footnotesize]
      \tikzstyle{lane}=[rectangle, fill=color-C, draw=color-C!200, align=center, minimum width=1.5cm, font=\linespread{1}\sffamily\footnotesize]
      \matrix[] (m1){
        \node [header] (bbhead1) {Phase 1: Issue};                         \\
        \node [instruction, above=1mm of bbhead1] (bb1) {
          poll each request lane \newline
          \reg{on request $\langle addr, size \rangle$:} \newline
          \vaddr{-}	run \qual{read\_request}(addr, size) \newline
          \vaddr{-}	record in pending table \newline
          \vaddr{-}	stop after `\off{O}' requests
        }; \\
      };
      \node[draw=black, rounded corners, fit=(bbhead1) (bb1)](issue) {};

      \matrix[right = 2 of m1] (m2){
        \node [header2] (bbhead2) {Phase 2: Drain};                                        \\
        \node [instruction2, above=1mm of bbhead2] (bb2) {
          walk pending table in issue order \newline
          \reg{for each $\langle p, s \rangle$ in pending table:} \newline
          \ \vaddr{-}	read `\off{s}' data response beats \newline
          \ \vaddr{-}	forward data to response stream \qual{resp}[p]
        }; \\
      };
      \node[draw=black, rounded corners, fit=(bbhead2) (bb2)](drain) {};

      \node[axi-address, above = 1 of issue] (axi-read-request) {AXI read-address \\ channel \texttt{(AR)}};
      \node[memory, above = 1 of issue, xshift=3.8cm, yshift=2cm] (global-memory) {Global Memory};
      \node[axi-data, above = 1 of drain] (axi-read-data) {AXI read-data \\ channel \texttt{(R)}};

      \node[lane, left = 1.1 of issue, yshift=1.45cm] (lane-0) {Lane \texttt{0}};
      \node[lane, below = 0.2 of lane-0] (lane-1) {Lane \texttt{1}};
      \node[lane, below = 0.2 of lane-1] (lane-2) {Lane \texttt{2}};
      \node[lane, below = 0.2 of lane-2] (lane-dots) {\vdots};
      \node[lane, below = 0.2 of lane-dots] (lane-p-1) {Lane $\mathtt{P-1}$};
      \node[draw=color-C!200, thick, fit=(lane-0)(lane-p-1)]  (lanes) {};
      \node[below = 0.1 of lanes, align=center, font=\sffamily\footnotesize] (lanes-label) {\textsf{Request Lanes} \\ \textsf{from PEs}};

      \node[draw, align=center, below=5.95 of global-memory, font=\linespread{1}\sffamily] (pt) {%
        \renewcommand{\arraystretch}{0.7}
        \begin{tabular}{c c}
          \multicolumn{2}{c}{\vaddr{\scriptsize\textbf{Pending Table}}} \\
          \hline
          \scriptsize lane     & \scriptsize size                       \\
          \hline
          \scriptsize $p_0$    & \scriptsize $s_0$                      \\
          \scriptsize $p_1$    & \scriptsize $s_1$                      \\
          \scriptsize $\vdots$ & \scriptsize $\vdots$                   \\
          \hline
        \end{tabular}};

      \node[draw, rounded corners=2pt, fill=red!5, align=left, font=\linespread{1}\scriptsize\sffamily,
        left=13mm of global-memory, xshift=6mm] (req){%
        \textbf{Correctness requirement (\texttt{m\_axi} directive)}\\
        \texttt{num\_read\_outstanding} $\ge O$ \ (hold the whole batch)\\
        \texttt{max\_read\_burst\_length} $>$ largest controller burst\\
        \ (prevent a burst splitting into multiple AXI transactions)};

      \draw[-{Triangle}, purple] (lanes) to[]
      node[left, align=left, pos=0.5, yshift=2mm, xshift=5mm]
        {\footnotesize\parbox{0.7cm}{Poll}}
      (issue);

      \draw[-{Triangle}, purple] (issue.south) to[out=270, in=180]
      node[left, align=left, pos=0.5, yshift=2mm, xshift=2mm, fill=white]
        {\footnotesize\parbox{0.7cm}{Record}}
      (pt.west);

      \draw[-{Triangle}, purple] (pt.east) to[out=0, in=270]
      node[left, align=left, pos=0.5, yshift=2mm, xshift=6mm, fill=white]
        {\footnotesize\parbox{0.7cm}{Walk}}
      (drain.south);

      \draw[-{Triangle}, violet] (axi-read-request.east) to[out=0, in=270]
      node[] {} (global-memory.south);
      \draw[-{Triangle}, violet] (global-memory.east) to[out=0, in=90]
      node[] {} (axi-read-data.north);
      \draw[{Triangle}-{Triangle}, dashed, black!75] (axi-read-request.south east) to[]
      node[font=\sffamily\footnotesize, draw, fill=white] {up to $O$ bursts in flight} (axi-read-data.south west);

      \draw[-{Triangle}, purple] (issue.north) to[]
      node[left, align=left, pos=0.5]
        {\scriptsize\texttt{\reg{read\_request(addr, size)}}}
      (axi-read-request.south);

      \draw[-{Triangle}, purple] (axi-read-data.south) to[]
      node[right, align=left, pos=0.5]
        {\scriptsize\texttt{\reg{read()} \textcolor{black}{beats}}}
      (drain.north);

      \node[right = 0.9 of drain] (to-pe) {\footnotesize\textcolor{teal}{ }};
      \draw[-{Triangle}, purple] (drain.east) to[]
      node[above, align=left, pos=0.5]
        {\scriptsize{To PE}}
      (to-pe.west);

      \node[draw=black, rounded corners, dashed, fit=(issue)(drain)(pt)](arbitrator) {};

    \end{tikzpicture}}
  \caption{Memory Arbitrator}
  \label{fig:memory-arbitrator}
\end{figure}

A memory arbitrator receives $P$ address/data lanes, one from each of the $P$ buffer proxies,
acting on behalf of the $P$ processing elements, to serve their data requests from a single DDR interface.
The memory arbitrator processes requests from the buffer proxies in round-robin fashion,
polling each lane in a non-blocking manner. The round-robin policy preserves fairness as
the memory bandwidth is fairly multiplexed among all the requesting lanes. On the
availability of a request (a \texttt{$\langle\mathtt{addr},\mathtt{size}\rangle$} tuple)
for `\texttt{size}' blocks of data at offset `\texttt{addr}' at a buffer proxy's address lane,
it issues a burst access for these `$\texttt{size}$' blocks over the \texttt{m\_axi} DDR port. Subsequently, when the
response data arrives from the DDR memory, the arbitrator forwards it to the requesting buffer proxy
over its response data lane. The buffer pointers are type-cast to 128-bit/256-bit wide vectors
to exploit the memory bus width.

A 'naive' implementation of the memory arbitrator polls for a memory burst request on
each address lane in a non-blocking, round-robin fashion. This
relies on \textit{burst inference} of the Vitis HLS compiler during synthesis
(through the \texttt{m\_axi} pointer). After initiating a burst request to the
DDR memory corresponding to a \texttt{$\langle\mathtt{addr},\mathtt{size}\rangle$} tuple
available on the requesting buffer proxy's lane, it blocks until the fetched data is served,
before advancing to the next buffer proxy. Consequently, this makes a processing element
wait for the memory round-trip latency of the burst requests ahead of it
(from other processing elements) and the full data-transfer time of its request.
In this strategy, the memory subsystem is unable to support multiple outstanding transactions,
as each burst's response is served completely before issuing the next request, thereby
using the available memory bandwidth ineffectively.

\begin{algorithm}[!h]
  \SetAlgoLined
  \DontPrintSemicolon
  \SetCommentSty{mycommfont}
  \SetKwInOut{Require}{Require}
  \SetKwFunction{ReadRequest}{mem.read\_request}
  \SetKwFunction{Read}{mem.read}
  \SetKwFunction{AnyOf}{any\_active}
  \SetKwFunction{TryRead}{read\_nb}
  \SetKwData{Pending}{pending}
  \SetKwData{Pair}{pair}
  \SetKwData{P}{p}
  \SetKwData{Resp}{resp}
  \SetKwData{Req}{req}
  \SetKwData{Request}{r}
  \SetKwData{counter}{k}
  \SetKwData{Beat}{beat}
  \SetCommentSty{texttt}

  \caption{Two Phased Pipelined Memory Arbitrator (using \texttt{hls::burst\_maxi})}
  \label{algorithm:pipelined-arbitrator}

  \Require{$P$ request lanes \Req$[0 \dots P{-}1]$;  $P$ response lanes \Resp$[0 \dots P{-}1]$;AXI port \texttt{mem} with
    \texttt{num\_read\_outstanding} $\ge O$}
  \Pair$\langle\textit{lane},\textit{size}\rangle$ pending[O] \label{arbitrator:init-pending} \tcc*[r]{pending table initialized with sentinel entries}
  \While{any request lane is active}{ \label{arbitrator:while-loop-begin}
    \tcp{Phase 1: Address Issue. Read-address channel only.}
    \For{$i \leftarrow 0$ \KwTo $(O-1)$}{ \label{arbitrator:phase-one-for-begin}
      \P $\leftarrow$ $i\mathsf{\ \%\ P}$ \label{arbitrator:init-pe} \;
      $\Pending[i] \leftarrow \langle \mathtt{INVALID\_PE},\,\mathtt{INT\_MAX}\rangle$ \label{arbitrator:init-pending-elem} \tcc*[r]{initialize with sentinels}
      \lIf{$lane[p]$ is inactive}{\textbf{continue}} \label{arbitrator:skip-inactive-lane}
      \Request $\leftarrow$ \TryRead{$\Req[\P]$} \label{arbitrator:read-req} \tcc*[r]{non-blocking stream read; returns INVALID if empty}
      \If{\Request is a sentinel}{ \label{arbitrator:check-sentinel}
        mark lane $p$ inactive\; \label{arbitrator:mark-inactive}
      }\Else{
        \ReadRequest{$r.addr,\,r.size$} \label{arbitrator:read-request-ddr} \tcc*[r]{assert ARVALID/ARADDR; no data read}
        $\Pending[i] \leftarrow \langle p,\,r.size\rangle$\; \label{arbitrator:mark-pending}
      }
    } \label{arbitrator:phase-one-for-end}
    \tcp{Phase 2: Drain. Read-data channel, in issue order.}
    \For{$i \leftarrow 0$ \KwTo $(O-1)$}{ \label{arbitrator:drain-loop-beg}
      $\langle pe,\,count\rangle \leftarrow \Pending[i]$\; \label{arbitrator:read-pending}
      \If{$pe \ne \mathtt{INVALID\_PE}$}{ \label{arbitrator:check-invalid}
        \For{$i \leftarrow 0$ \KwTo $count-1$}{ \label{arbitrator:beat-loop-beg}
          \Beat $\leftarrow$ $\Read{}$ \label{arbitrator:read-beat} \tcc*[r]{consume one R-channel beat}
          write \Beat to stream $\Resp[pe]$ \label{arbitrator:read-beat-stream}
        } \label{arbitrator:beat-loop-end}
      }
    } \label{arbitrator:drain-loop-end}
  } \label{arbitrator:while-loop-end}
\end{algorithm}

Instead, we use a `pipelined' arbitrator (illustrated in Figure~\ref{fig:memory-arbitrator}) that decouples
issuing of requests from response consumption to reclaim the idle bandwidth left by the naive round-robin
implementation. The decoupled `pipelined' arbitrator allows for multiple outstanding memory bursts to be serviced
on the AXI channel concurrently. This is achieved with the help of \textit{manual bursting}
(using the \texttt{hls::burst\_maxi} interface). As described in Algorithm~\ref{algorithm:pipelined-arbitrator}, \
the `pipelined' arbitrator operates in two phases in sequence. In the first phase, \texttt{ARVALID/ARADDR} transactions
are \textit{issued} (lines~\ref{arbitrator:phase-one-for-begin}-\ref{arbitrator:phase-one-for-end}) on the AXI
read-address channel (\texttt{AR}), while the corresponding data beats are consumed from the AXI
data channel (\texttt{R}) in the second phase (lines~\ref{arbitrator:drain-loop-beg}-\ref{arbitrator:drain-loop-end}).
In the first phase, it polls each request lane for a request in a non-blocking manner (line~\ref{arbitrator:read-req}).
For every lane holding a request, it queues a read request on the address channel of the AXI adaptor
(line~\ref{arbitrator:read-request-ddr}). No data is read from the global memory in this phase.
A small pending table records the originating lane and the burst size in the order
in which memory requests were issued  (line~\ref{arbitrator:mark-pending}).
In the second phase, the arbitrator walks over the pending table in the same order the memory
requests were issued (line~\ref{arbitrator:read-pending}). The \texttt{m\_axi} protocol returns
read data in the same request order the address transactions were issued. For each entry in the pending table,
this phase consumes response beats from the AXI adaptor, and forwards them to the originating
buffer proxy's response lane (lines~\ref{arbitrator:beat-loop-beg}-\ref{arbitrator:beat-loop-end}).
This two-phase decoupling enables multiple memory requests to be issued in-flight
before their response data is received and consumed. The overlapping of round-trip latency of
several bursts improves memory bandwidth.

The pending table (of size $O$, defined at line~\ref{arbitrator:init-pending}) determines
the maximum number of bursts to be issued to the DDR subsystem,
and records at most $O/P$ burst requests for $P$ buffer proxies. Correspondingly,
as a correctness requirement, the \texttt{m\_axi} interface must be sized correctly to hold all the unacknowledged requests.
This can be achieved using the \texttt{\#pragma HLS interface m\_axi} HLS directive.
This pragma directive must set \texttt{num\_read\_outstanding} to atleast $O$
to accommodate the entire batch of unacknowledged read requests. This also resizes the AXI
interface to hold at least $O$ bursts of returned data, ensuring that the first issuing phase
does not block before the second data draining phase runs. Furthermore,
to prevent requests from splitting into multiple AXI transactions,
the directive must also set \texttt{max\_read\_burst\_length} greater than the largest burst length specified
by the cache controller.

\subsection{Optimizing URAM Utilization}

A single URAM block on our UltraScale+ accelerator is a $4096\times72$-bit memory unit,
and a single word can efficiently store two \textit{float32} words with 8 bits to spare.
We pack two \textit{float32} words as a 64-bit word with bit-level compaction (by using the
\textit{aggregate} HLS pragma). The effective utilization is 88\%.
When the URAM is utilised as the
underlying resource for storing feature vectors, packing two words reduces the
array partitioning by half, thereby reducing the LUT utilisation for synthesising
multiplexers for address computation. We apply this packing technique both to the on-chip
weight matrices and to the on-chip buffers of the feature-vector caches. This has a direct
consequence for vector-matrix multiplication operations: for a given loop unrolling factor,
the packed pair approach doubles the number of weight matrix elements read per cycle. This allows for
doubling the DSP utilization and halving the iterations over the weight matrix column-wise,
thereby halving the total latency. This would have been achieved otherwise by doubling the
loop unrolling factor. Doubling the loop unrolling factor would necessitate doubling the array partitioning
factor for the weight matrix and the input vector to sustain the initiation interval, resulting in increased
LUT utilization and congestion in local routing to deal with higher local buffer access width.

\section{High-level Overview of the Training Algorithm:}

\definecolor{color-one}{HTML}{ccd5ae}
\definecolor{color-two}{HTML}{e9edc9}
\definecolor{color-three}{HTML}{fefae0}
\definecolor{color-four}{HTML}{faedcd}
\definecolor{color-five}{HTML}{d4a373}
\pgfdeclarelayer{foreground}
\pgfsetlayers{background,main,foreground}

\tikzstyle{ddr-bank}=[
draw, rounded corners, inner sep=0.05, fill=color-two
]
\tikzstyle{dynamic-region}=[
draw, rounded corners, align = center, minimum height = 9mm, minimum width = 29mm, thick, fill = color-four
]
\tikzstyle{dynamic-region-1}=[
draw, rounded corners, align = center, minimum height = 9mm, minimum width = 18mm, thick, fill = color-four
]
\tikzstyle{static-region}=[
draw, rounded corners, align = center, minimum height = 9mm, , minimum width = 9.7mm, thick, fill=color-five!70
]
\tikzstyle{slr-enclosure}=[
draw, rounded corners, align = center, minimum height = 9mm, , minimum width = 10mm, thick
]
\begin{figure}[h]
  \begin{tikzpicture}
      \begin{pgfonlayer}{foreground}
        \node[] (ddr-bank-0) {\footnotesize{\textsf{\textbf{DDR[0]}}}};
        \node[below = 0.6 of ddr-bank-0] (ddr-bank-1) {\footnotesize{\textsf{\textbf{DDR[1]}}}};
        \node[below = 0.6 of ddr-bank-1] (ddr-bank-2) {\footnotesize{\textsf{\textbf{DDR[2]}}}};
        \node[below = 0.6 of ddr-bank-2] (ddr-bank-3) {\footnotesize{\textsf{\textbf{DDR[3]}}}};

        \node[yshift = -3.2mm] (ddr-bank-mem-0) {\tiny{\textbf{\textsf{(16 GB)}}}};
        \node[below = 0.6 of ddr-bank-0, yshift = -3.75mm] (ddr-bank-mem-1) {\tiny{\textbf{\textsf{(16 GB)}}}};
        \node[below = 0.6 of ddr-bank-1, yshift = -3.75mm] (ddr-bank-mem-2) {\tiny{\textbf{\textsf{(16 GB)}}}};
        \node[below = 0.6 of ddr-bank-2, yshift = -3.75mm] (ddr-bank-mem-3) {\tiny{\textbf{\textsf{(16 GB)}}}};
      \end{pgfonlayer}
      \node[ddr-bank, fit=(ddr-bank-0)(ddr-bank-mem-0)] (ddr-bank-enclosure-0) {};
      \node[ddr-bank, fit=(ddr-bank-1)(ddr-bank-mem-1)] (ddr-bank-enclosure-1) {};
      \node[ddr-bank, fit=(ddr-bank-2)(ddr-bank-mem-2)] (ddr-bank-enclosure-2) {};
      \node[ddr-bank, fit=(ddr-bank-3)(ddr-bank-mem-3)] (ddr-bank-enclosure-3) {};
      \node[dynamic-region, right = 0.5 of ddr-bank-enclosure-0] (dynamic-region-0) {};
      \node[dynamic-region-1, right = 0.5 of ddr-bank-enclosure-1] (dynamic-region-1) {};
      \node[dynamic-region, right = 0.5 of ddr-bank-enclosure-2] (dynamic-region-2) {};
      \node[dynamic-region, right = 0.5 of ddr-bank-enclosure-3] (dynamic-region-3) {};
      \node[static-region, right = 0.1 of dynamic-region-1] (static-region-1) {\tiny{\shortstack{\textbf{\textsf{Shell}}\\\textbf{\textsf{Region}}}}};

      \node[draw,fill=black,circle, inner sep=0.25, right = 1 of ddr-bank-enclosure-0] (slr-0-1) {\footnotesize\textcolor{white}{1}};
      \node[draw,fill=black,circle, inner sep=0.25, right = 1.5 of ddr-bank-enclosure-0] (slr-0-2) {\footnotesize\textcolor{white}{2}};
      \node[draw,fill=black,circle, inner sep=0.25, right = 2 of ddr-bank-enclosure-0] (slr-0-3) {\footnotesize\textcolor{white}{3}};
      \node[draw,fill=black,circle, inner sep=0.25, right = 2.5 of ddr-bank-enclosure-0] (slr-0-4) {\footnotesize\textcolor{white}{4}};

      \node[draw,fill=black,circle, inner sep=0.2, right = 1 of ddr-bank-enclosure-1] (slr-1-1) {\footnotesize\textcolor{white}{1}};
      \node[draw,fill=black,circle, inner sep=0.2, right = 1.4 of ddr-bank-enclosure-1] (slr-1-2) {\footnotesize\textcolor{white}{2}};
      \node[draw,fill=black,circle, inner sep=0.2, right = 1.8 of ddr-bank-enclosure-1] (slr-1-3) {\footnotesize\textcolor{white}{3}};

      \node[draw,fill=black,circle, inner sep=0.2, right = 1 of ddr-bank-enclosure-2] (slr-2-1) {\footnotesize\textcolor{white}{1}};
      \node[draw,fill=black,circle, inner sep=0.2, right = 1.5 of ddr-bank-enclosure-2] (slr-2-2) {\footnotesize\textcolor{white}{2}};
      \node[draw,fill=black,circle, inner sep=0.2, right = 2 of ddr-bank-enclosure-2] (slr-2-3) {\footnotesize\textcolor{white}{3}};
      \node[draw,fill=black,circle, inner sep=0.2, right = 2.5 of ddr-bank-enclosure-2] (slr-2-4) {\footnotesize\textcolor{white}{4}};

      \node[draw,fill=black,circle, inner sep=0.2, right = 1 of ddr-bank-enclosure-3] (slr-3-1) {\footnotesize\textcolor{white}{1}};
      \node[draw,fill=black,circle, inner sep=0.2, right = 1.5 of ddr-bank-enclosure-3] (slr-3-2) {\footnotesize\textcolor{white}{2}};
      \node[draw,fill=black,circle, inner sep=0.2, right = 2 of ddr-bank-enclosure-3] (slr-3-3) {\footnotesize\textcolor{white}{3}};
      \node[draw,fill=black,circle, inner sep=0.2, right = 2.5 of ddr-bank-enclosure-3] (slr-3-4) {\footnotesize\textcolor{white}{4}};

      \node[right = 0.05 of dynamic-region-0] (slr-0)  {\rotatebox{90}{\tiny{\textsf{\textbf{SLR[0]}}}}};
      \node[right = 0.05 of static-region-1] (slr-1)   {\rotatebox{90}{\tiny{\textsf{\textbf{SLR[1]}}}}};
      \node[right = 0.05 of dynamic-region-2] (slr-2)  {\rotatebox{90}{\tiny{\textsf{\textbf{SLR[2]}}}}};
      \node[right = 0.05 of dynamic-region-3] (slr-3)  {\rotatebox{90}{\tiny{\textsf{\textbf{SLR[3]}}}}};

      \draw[-, thick] (ddr-bank-enclosure-0.east)  --  (dynamic-region-0.west);
      \draw[-, thick] (ddr-bank-enclosure-1.east)  --  (dynamic-region-1.west);
      \draw[-, thick] (ddr-bank-enclosure-2.east)  --  (dynamic-region-2.west);
      \draw[-, thick] (ddr-bank-enclosure-3.east)  --  (dynamic-region-3.west);

      \draw[-, thick] (ddr-bank-enclosure-0.east)  --  (dynamic-region-1.west);
      \draw[-, thick] (ddr-bank-enclosure-1.east)  --  (dynamic-region-0.west);
      \draw[-, thick] (ddr-bank-enclosure-2.east)  --  (dynamic-region-3.west);
      \draw[-, thick] (ddr-bank-enclosure-3.east)  --  (dynamic-region-2.west);

      \begin{scope}[on background layer]
        \node[fill=color-three, draw, thick, fit=(dynamic-region-0)(slr-0)] (slr-enclosure-0) {};
        \node[fill=color-three, draw, thick, fit=(dynamic-region-1)(slr-1)] (slr-enclosure-1) {};
        \node[fill=color-three, draw, thick, fit=(dynamic-region-2)(slr-2)] (slr-enclosure-2) {};
        \node[fill=color-three, draw, thick, fit=(dynamic-region-3)(slr-3)] (slr-enclosure-3) {};
      \end{scope}
      \begin{scope}[on background layer]
        \node[draw, fill=color-one,
          fit=(ddr-bank-enclosure-0)(ddr-bank-enclosure-1)(ddr-bank-enclosure-2)(ddr-bank-enclosure-3)]
        (ddr-banks) {};
        \draw [decorate,decoration={brace,amplitude=7pt,raise=4pt, mirror},xshift=20, yshift=1pt]
        (ddr-banks.north west) -- (ddr-banks.south west) node [black,midway,xshift=-42.5, align=left] {{\shortstack{\footnotesize{\textbf{\textsf{DDR Memory}}}\\\tiny{\textbf{\textsf{(64 GB)}}}}}};
      \end{scope}

      \node[right=0.9 of slr-enclosure-0] (legend)
      {\textbf{\textcolor{bostonuniversityred}{\textsf{Algorithm Legend:}}}};
      \node[draw,fill=black,circle, below=0.1 of legend,inner sep=0.2, xshift=-1.3cm] (one)
      {\footnotesize\textcolor{white}{1}};
      \node[right=0.1 of one] (one-desc)
      {\textsf{Forward Pass Layer Computation}};

      \node[draw,fill=black,circle, below=0.4 of one,inner sep=0.2] (two)
      {\footnotesize\textcolor{white}{2}};
      \node[right=0.1 of two] (two-desc)
      {{\shortstack[l]{\textsf{GCN Backward Pass - Loss to Feature}\\\textsf{Vector Gradient}}}};

      \node[draw,fill=black,circle, below=0.8 of two,inner sep=0.2] (three)
      {\footnotesize\textcolor{white}{3}};
      \node[right=0.1 of three] (three-desc)
      {{\shortstack[l]{\textsf{GCN Backward Pass - Weight Gradient}\\\textsf{Computation}}}};

      \node[draw,fill=black,circle, below=0.4 of three,inner sep=0.2] (four)
      {\footnotesize\textcolor{white}{4}};
      \node[right=0.1 of four] (four-desc)
      {\textsf{Softmax Classifier - Forward and Backward}};
    \end{tikzpicture}
    \caption{GCN Algorithm Mapping on the Alveo U250 FPGA}
    \label{fig:gcn-algorithm-mapping}
\end{figure}
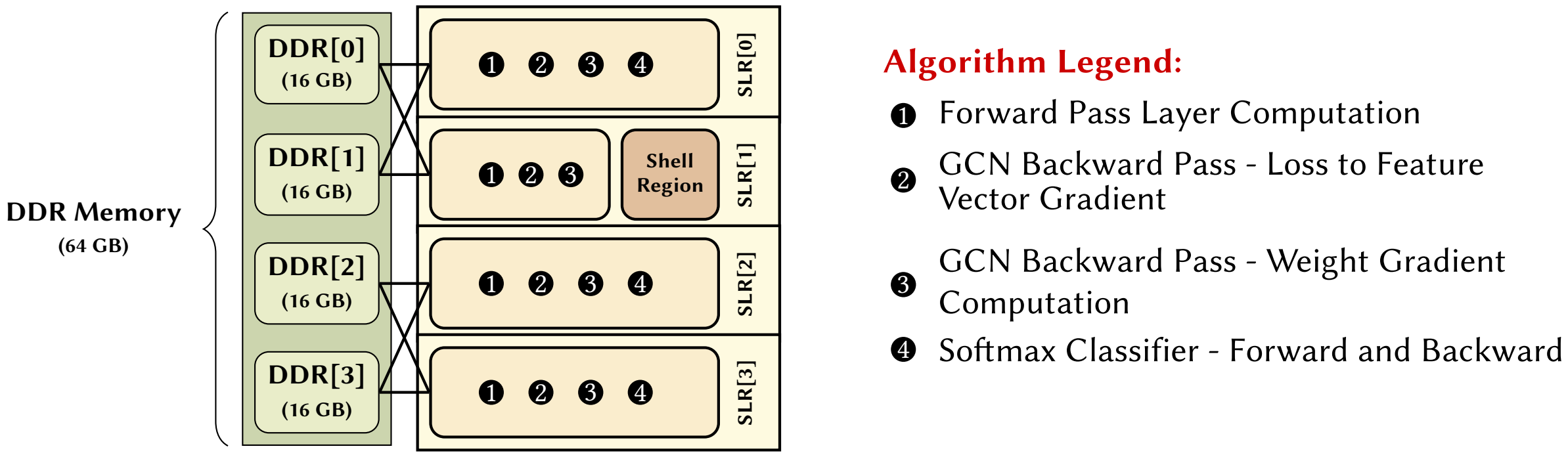

\begin{algorithm}[!h]
  \SetAlgoLined
  \DontPrintSemicolon
  \SetCommentSty{mycommfont}
  \caption{Distributed GCN Training over 4 SLRs for each Epoch}\label{algorithm:high-level-training}
  \KwIn{Layer count $L$, weights $\{W^{(l)}\}_{l=0}^{L-1}$}
  \KwOut{Weight Gradients $\{dW^{(l)}\}_{l=0}^{L-1}$}

  \tcc{--- Forward pass ---}
  \For{$l \gets 0$ \KwTo $(L-1)$}{\label{distributed-gcn:for-loop-fw-pass-begin}
    \ForEach{$slr \in \{0\dots3\}$}{
      $\textsf{forwardPass}(slr, l)$ \label{distributed-gcn:forward-pass} \tcc*{Algorithm~\ref{algorithm:forward-pass}}
    }
    $\textsf{sync}(\{s_i^{(l)}\}_{i=0}^{N})$\tcc*{Sync aggregation buffers between $(\textsf{SLR}_0,\textsf{SLR}_1)$ and $(\textsf{SLR}_2,\textsf{SLR}_3)$} \label{distributed-gcn:sync-aggr}
    $\textsf{sync}(\{h_i^{(l+1)}\}_{i=0}^{N})$\label{distributed-gcn:sync-feat}\tcc*{Sync node-embedding buffers between $(\textsf{SLR}_0,\textsf{SLR}_1)$ and $(\textsf{SLR}_2,\textsf{SLR}_3)$}
    \label{distributed-gcn:for-loop-fw-pass-end}}

  \tcc{--- Classification \& loss derivative ---}
  \ForEach{$slr \in \{0, 2, 3\}$}{\label{distributed-gcn:softmax-loop-beg}
    $\textsf{nodeClassifyAndDerivative}(slr)$\label{distributed-gcn:node-classify} \tcc*{Algorithm~\ref{algorithm:softmax}}
    \label{distributed-gcn:softmax-loop-end}}
  $\textsf{sync}(\pd{\mathcal{L}}{h_i^{(L)}}_{i=0}^{N})$ \tcc*{Sync node-gradient buffers between $(\textsf{SLR}_0,\textsf{SLR}_1)$ and $(\textsf{SLR}_2,\textsf{SLR}_3)$}  \label{distributed-gcn:softmax-sync}

  \tcc{--- Backward pass ---}
  \For{$l \gets (L-1)$ \KwTo $0$}{\label{distributed-gcn:bw-begin}
    \ForEach{$slr \in \{0\dots3\}$}{
      $\textsf{computeWeightGradient}(l, W^{(l)}, dW^{(l)})$\label{distributed-gcn:weight-gradient} \tcc*{Algorithm~\ref{algorithm:gcn-weight-grad}}
      \If{$l \neq 0$}{
        $\textsf{computeNodeGradient}(slr, l)$\label{distributed-gcn:node-gradient} \tcc*{Algorithm~\ref{algorithm:gcn-backward-loss-feat-vec-grad}}
      }
    }
    $\textsf{sync}(\pd{\mathcal{L}}{h_i^{(l)}}_{i=0}^{N})$\tcc*{Sync node-gradient buffers between $(\textsf{SLR}_0,\textsf{SLR}_1)$ and $(\textsf{SLR}_2,\textsf{SLR}_3)$}
    \label{distributed-gcn:bw-end}}
  \tcc{Copy  $\{dW^{(l)}\}_{l=0}^{L-1}$ to host and apply the gradient optimizer. Update weights $\{W^{(l)}\}_{l=0}^{L-1}$}
\end{algorithm}

Algorithm~\ref{algorithm:high-level-training} describes the process of distributing full-batch GCN training
for a graph across the four SLRs of the Alveo U250 FPGA for each epoch.
The functions \texttt{forwardPass} (at line~\ref{distributed-gcn:forward-pass}), \texttt{nodeClassifyAndDerivative} (at line~\ref{distributed-gcn:node-classify}),
\texttt{computeWeightGradient} (at line~\ref{distributed-gcn:weight-gradient}), and \texttt{computeNodeGradient} (at line~\ref{distributed-gcn:node-gradient})
reside in the FPGA's compute fabric, and access the buffers stored in FPGA's DDR banks. To recapitulate, the presence of the static region
consumes roughly half of \texttt{SLR[1]}'s die space, leaving it with substantially fewer compute resources and on-chip buffers as compared to the other super-logic regions.
Consequently, as illustrated in Figure~\ref{fig:gcn-algorithm-mapping}, all four functions can be accomodated on \texttt{SLR[0]}, \texttt{SLR[2]}, and \texttt{SLR[3]}, whereas,
only three functions (namely, \texttt{computeForwardPass}, \texttt{computeWeightGradient}, and \texttt{computeWeightGradient}),
are mapped onto \texttt{SLR[1]}. The allocation of buffers (for graph data, feature vector buffers), invocation of functions on
the FPGA compute fabric, and buffer synchronization is orchestrated by the host CPU. These implementations of these functions are discussed in Section~\ref{gcn-training-algorithms}.

The aggregation and node feature vector buffers are partitioned between
(\texttt{SLR[0]}, \texttt{SLR[1]}) and (\texttt{SLR[2]}, \texttt{SLR[3]})
pairs. Partial results residing in these buffers are synchronized across the two pairs by means of a bank-to-bank data transfer,
which is initiated by the host CPU through the FPGA runtime. Once initiated, this bank-to-bank data transfer does not
require the intervention of the host CPU or utilize the CPU$\leftrightarrow$FPGA PCIe bus. Moreover,
this strategy conserves the routing resources and the limited number of inter-SLR channels.

Lines~\ref{distributed-gcn:for-loop-fw-pass-begin}-\ref{distributed-gcn:for-loop-fw-pass-end}
execute the forward pass algorithm on each SLR, for every layer $l$.
The forward-pass layer computation (at line~\ref{distributed-gcn:forward-pass})
requires traversing the neighbours of all the nodes. Real-world graphs (such as social networks), typically suffer from pronounced
skews in their node-degree distributions. Consequently, a naive partitioning that assigns one-fourth of the nodes to each SLR results
in a workload imbalance among the SLRs. To mitigate this workload imbalance, the nodes are instead partitioned contiguously
such that each partition has approximately the same number of edges. The range of nodes to be processed
by each SLR is determined by the host CPU.
The aggregation buffers ($\{s_i^{(l)}\}, 0 \leq i < N$) and the node feature vector buffers ($\{h_i^{(l+1)}\}, 0 \leq i < N$)
are synchronized between (\texttt{SLR[0]}, \texttt{SLR[1]}) and (\texttt{SLR[2]}, \texttt{SLR[3]}) pairs before
the next layer is processed. Synchronizing the aggregated features (at line~\ref{distributed-gcn:sync-aggr}) is necessary
since they are used to compute the gradient of the loss with respect to a layer's
weight matrix (at line~\ref{distributed-gcn:weight-gradient}).
Likewise, the node feature vector buffers must be synchronized (at line~\ref{distributed-gcn:sync-feat})
between (\texttt{SLR[0]}, \texttt{SLR[1]}) and (\texttt{SLR[2]}, \texttt{SLR[3]})
pairs before initiating the next forward pass
layer computation.

Once the final layer embeddings ($\{h_i^{(L)}\}, 0 \leq i < N$) are obtained,
the classification and loss-derivative phase (lines~\ref{distributed-gcn:softmax-loop-beg}-\ref{distributed-gcn:softmax-loop-end})
invokes \texttt{nodeClassifyAndDerivative}
on the participating SLRs and synchronizes the resulting node-gradient buffers (line~\ref{distributed-gcn:softmax-sync}).
A softmax function is applied on each node's embedding to obtain a probability distribution across output classes.
The cross-entropy loss and the loss derivative with respect to each final layer node embedding (at line~\ref{distributed-gcn:node-classify})
is computed by using the ground truth labels. These form the first derivatives for the backward pass.
The resulting node-gradient buffers are subsequently synchronized across the
(\texttt{SLR[0]}, \texttt{SLR[1]}) and (\texttt{SLR[2]}, \texttt{SLR[3]}) pairs (line~\ref{distributed-gcn:softmax-sync}).
Since this stage does not involve traversing a vertex's neighbours, the nodes are equally divided among the participating SLRs
(namely, \texttt{SLR[0]}, \texttt{SLR[2]}, \texttt{SLR[3]}).

The backward pass computation (lines~\ref{distributed-gcn:bw-begin}-\ref{distributed-gcn:bw-end}) operates on the layers in the reverse order.
The weight-gradient computation (by \texttt{computeWeightGradient} at line~\ref{distributed-gcn:weight-gradient}) is a node-wise computation;
each of the four SLRs processes a quarter of all the nodes. In contrast, the function \texttt{computeNodeGradient}, like \texttt{computeForwardPass}, requires
traversal of edges of every node, and hence the nodes are partitioned across SLRs in an edge-balanced manner similar to \texttt{computeForwardPass}.
For each layer $l$, every SLR computes its partial contribution to the weight gradient ($dW^{(l)}$) via \texttt{computeWeightGradient}.
Each layer $l$ ($l \neq 0$) propagates the gradient of the loss with respect to the layer's node embedding
to the preceding layer using \texttt{computeNodeGradient}. Both these functions use loss gradient of upstream layer's node embedding
for their computation. The partial weight gradients computed by each SLR for each layer are fetched to the
host CPU and aggregated. The weight gradients $(\{dW^{(l)}\}, 0 \leq l < L)$ are passed
through an Adam optimizer, and the layer weights are updated accordingly. The new layer weights
are copied to each SLR before initiating the computation of the next epoch.
\section{Experimental Evaluation - GCN Training Accelerator}
\label{gcn:results}

We evaluate our accelerator on an AMD Alveo U250 datacenter FPGA hosted on a 32-thread Xeon server.
The communication between the CPU and FPGA is via a PCIe 3.0$\times16$ bus, with a peak bandwidth of 15.8GB/s.
The UltraScale+ XCU250 FPGA on Alveo has 11,508 DSP slices, 2,000 36Kb block RAMs and 1,280 288Kb Ultra RAMs.

\begin{table}[htbp]
  \centering
  \begin{tabular}{lrrrr}
    \hline
    \textbf{Resource} & \textbf{\texttt{SLR[0]}} & \textbf{\texttt{{SLR[1]}}} & \textbf{\texttt{SLR[2]}} & \textbf{\texttt{SLR[3]}} \\ \hline
    Lookup Tables     & 419K                     & 205K                       & 410K                     & 424K                     \\
    Flip Flops        & 839K                     & 410K                       & 819K                     & 848K                     \\
    Block RAM tile    & 668                      & 384                        & 664                      & 672                      \\
    UltraRAM          & 312                      & 128                        & 308                      & 320                      \\
    DSP               & 3032                     & 1536                       & 3016                     & 3072                     \\ \hline
  \end{tabular}
  \caption{Resource Distribution across SLRs on the Alveo U250 FPGA.}
  \label{table:resources2}
\end{table}

\noindent Table~\ref{table:resources2} describes the distribution of these resources among the FPGA's four super-logic regions.
We use Vivado v2023.1 for synthesis and routing of the accelerator.
Our accelerator is compiled to operate at a 250 MHz clock. Post-routing, our accelerator utilizes
$66.303\%$ LUTs, $50.73\%$ DSPs, $78.96\%$ BRAMs, and $47.81\%$ URAMs. \texttt{SLR[0]},
\texttt{SLR[2]}, and \texttt{SLR[3]} implement the forward pass, node classification stage, feature vector
gradient, and node gradient stages. \texttt{SLR[1]} implements all these stages, except the node classification stage
(due to lower available resources). 

Each stage listed previously comprises several instances of dataflow pipelines. Each such dataflow pipeline
is a sequence of processing elements. Each processing element (PE) in the sequence specializes for a specific operation  
(such as graph traversal, neighbourhood aggregation, or node transformation with a weight matrix). Each processing element, 
along with other identical processing elements, accesses the same set of 
off-chip buffers. These identical PEs are hence banded together to form a dataflow
pipeline stage (described in Section~\ref{section:dataflow-pipeline}). 

For the GCN algorithm, the forward pass layer and feature vector gradient layer
share the same edge aggregation/node transformation dataflow pipelines. Our accelerator consists of
14 edge aggregation/node transformation dataflow pipelines (on \texttt{SLR[0]}, \texttt{SLR[2]}, \texttt{SLR[3]},
four each; two on \texttt{SLR[1]} due to lower available resources). The other stages contain only one instance
each in their respective applicable SLRs.

\begin{table}[h]
  \centering
  \begin{tabular}{lrrrcrcr}
      \toprule
      Dataset         & \#Nodes & \#Edges    & \#Features & Train/Val/Test            & \#Classes & Label & Avg. Deg.$^\ddagger$ \\
      \midrule
      arxiv           & 169,343 & 1,166,243  & 128        & 0.54/0.18/0.29            & 40        & S     & 9.116                \\
      ppi$^{\dagger}$ & 56,944  & 818,716    & 50         & 20/2/2 graphs$^{\dagger}$ & 121       & M     & 28.310               \\
      reddit2         & 232,965 & 11,606,919 & 602        & 0.66/0.10/0.24            & 41        & S     & 70.857               \\
      flickr          & 89,250  & 899,756    & 500        & 0.50/0.25/0.25            & 7         & S     & 5.888                \\
      yelp            & 716,847 & 6,977,410  & 300        & 0.75/0.10/0.15            & 100       & M     & 14.786               \\
      \bottomrule
    \end{tabular}

  \vspace{0.5ex}
  {\footnotesize
    $^{\dagger}$ PyG \texttt{PPI} dataset: 24 graphs in total, split by whole graphs (20 train, 2 validation, 2 test). Node and edge counts are totals over all 24 graphs.
    $^{\ddagger}$ Average degree of nodes in the training set.}

  \caption{Graph datasets. S = single-label (multi-class), M = multi-label.}
  \label{tab:datasets}
\end{table}

We measure the training performance of a GCN model with \textit{two message-passing layers}, on five datasets summarized in Table~\ref{tab:datasets}.
The \texttt{arxiv} dataset was obtained from Open Graph Benchmark~\cite{hu2020ogb}, while the remaining datasets were obtained from ~\cite{graphsaint-iclr20,pyg:2019}.
Due to the limited on-chip memory capacity on our FPGA, we reduce the input feature dimension to 128 using principal component analysis.
The inner feature dimension is also maintained at 128 for benchmarking. As required by our GCN training accelerator,
the input graphs are converted to undirected compressed sparse row (CSR) format. We compare with GCN implementations
on PyTorch Geometric~\cite{pygt:2021} on the Intel Xeon Silver 4309Y CPU (on the same FPGA server)
and the GPU (NVIDIA A30 24GB) platform baselines, with the optional \texttt{torch\_sparse} and \texttt{torch\_scatter} library extensions.
These library extensions provide efficient GNN operator implementations over the default fallback ones.
For GCN, the \texttt{torch\_sparse} library supplies sparse matrix for graph storage, and an optimized sparse-dense matrix multiplication (SpMM)
for GCN aggregation. The \texttt{torch\_scatter} provides fused, autograd-aware CUDA/C++ kernels for scatter-reduction operations.
The scatter-gather kernel fusion reduces many kernel launches and the materialization of intermediate tensors seen in the default implementation.
Table~\ref{tab:specifications} provides a summary of the CPU, GPU, and FPGA architectures chosen for our comparison. Our accelerator, with 128-dimensional
PCA-projected inputs with all hidden layers capped at 128 dimensions, achieves
micro-F1 scores of $0.700$ on \texttt{arxiv}, $0.861$ on \texttt{reddit2},
$0.440$ on \texttt{flickr}, $0.688$ on \texttt{ppi}, and $0.432$ on \texttt{yelp}, with similar\footnote[1]{Micro-F1 scores are equivalent 
to accuracy for single-label datasets. Results from reported baselines use dropout, batch normalization, the full wider input dimension, wider
hidden dimension ($256-512$). The cap of dimension width 128 is due to limited on-chip memory capacity to hold multiple instances of weight matrices.
}
results reported in ~\cite{hu2020ogb,graphsaint-iclr20}.

\newcolumntype{Y}{>{\raggedright\arraybackslash}X}
\renewcommand{\arraystretch}{1.25}

\begin{table}[ht]
  \centering
  \small
  \begin{threeparttable}
    \begin{tabularx}{\textwidth}{@{}>{\bfseries\raggedright\arraybackslash}p{2.6cm} Y Y Y@{}}
      \toprule
       & \textbf{Alveo U250}                                                                                                 & \textbf{NVIDIA A30} & \textbf{Xeon Silver 4309Y} \\
       & (FPGA card)                                                                                                         & (GPU)               & (CPU$\times 2$ sockets)    \\
      \midrule
      Technology
       & TSMC 16nm (UltraScale+ XCU250)
       & TSMC 7nm (Ampere GA100, 3,584 CUDA cores, 56 SMs)
       & Intel 10nm (Ice Lake-SP), 8 cores / 16 threads                                                                                                                         \\
      \addlinespace
      Clock frequency
       & 300 MHz(peak) User-defined, design dependent
       & 930 MHz base / 1440 MHz boost
       & 2.8 GHz base / 3.6 GHz turbo                                                                                                                                           \\
      \addlinespace
      Peak Performance (\texttt{fp32})
       & 1.47 TFLOPs\footnotemark[1]
       & 10.32 TFLOPs
       & 3.22 TFLOPs                                                                                                                                          \\
      \addlinespace
      On-chip memory
       & 54MB SRAM (BRAM + URAM), 38TB/s internal bandwidth
       & 24MB L2 + 192KB L1/shared per SM (56 SMs)
       & 12MB L3 (shared) + 1.25MB L2/core (10MB) + 80KB L1/core                                                                                                                \\
      \addlinespace
      Peak off-chip memory bandwidth
       & 77GB/s (4$\times$16GB DDR4, 64GB total)
       & 933GB/s (24GB HBM2, 3072-bit bus)
       & 42.7GB/s per socket as installed (2$\times$16GB DDR4-2666 on 2 channels); 85.3GB/s for both sockets (4$\times$16GB)                                                    \\
      \bottomrule
    \end{tabularx}
  \end{threeparttable}
  \caption{Specification comparison of the Xilinx/AMD Alveo U250, NVIDIA A30 and Intel Xeon Silver 4309Y.}
  \label{tab:specifications}
\end{table}

\vspace{\baselineskip}
\noindent\textbf{Per-epoch Running Time:} Compared to the 32-thread CPU baseline (using the well-optimized
\texttt{torch\_sparse} and \texttt{torch\_scatter} library extensions), our GCN training accelerator achieves $1.12-1.6\times$
($1.44\times$, on average) speedup in per-epoch running time. Although both the CPU baseline
and the GNN accelerator use similar off-chip DRAM technology, the speedup and energy savings benefit from the
optimized datapath, the on-chip memory optimizations such as reference-count caching and request pipelining,
and concurrent overlap of multiple processing elements for compute/memory access. %, despite running at a fraction of the CPU's clock 
frequency. However, our GPU baseline outperforms our accelerator $7.3-9.99\times$ ($8.19\times$, on average) in per-epoch execution time.
As shown in Table~\ref{tab:specifications} (see fourth row), the GPU uses high-bandwidth memory with the bandwidth exceeding the FPGA's peak bandwidth by $12.12\times$.
Further, the GPU has a peak \texttt{fp32} performance rated at 10.32 TFLOPs. At the same time, our FPGA with full DSP utilization can only
achieve a theoretical peak performance of 1.47 TFLOPs\footnote[1]{Computed using all the available 2,458 multiply-accumulate (MAC) units using 5 DSPs per MAC, at 300MHz.
Achieving such dense designs closing at 300Mhz is practically unfeasible due to substantial LUTs/flip-flop requirements,
inter-SLR delays, severe local routing congestions, and long wire delays, making this value strictly a theoretical upper bound.
  The FPGA device is rated at ~33TOPS for \texttt{int8} by the vendor}.
Previous sampling-based GCN training accelerators~\cite{graphact,hp-gnn,Wu2026} have outperformed their respective GPU baselines 
with careful algorithm-architecture co-optimizations: the hyperparameters are chosen conveniently to reduce their working set to fit the smaller on-chip buffers, which provide substantially
higher bandwidth.

\begin{figure}[!h]
  \centering
  \begin{tikzpicture}
    \begin{axis}[
        ybar,
        width=0.6\linewidth,
        height=4.5cm,
        bar width=9pt,
        title={},
        title style={},
        ylabel={Improvement},
        symbolic x coords={arxiv, ppi, reddit2, flickr, yelp},
        xtick=data,
        enlarge x limits=0.15,
        ymin=0, ymax=7,
        ytick={0,2,4,6},
        yticklabel={$\pgfmathprintnumber{\tick}\times$},
        x tick label style={rotate=0,font=\footnotesize},
        y tick label style={rotate=0,font=\footnotesize},
        ymajorgrids=true,
        grid style={dashed, gray!30},
        axis x line*=bottom,
        axis y line*=left,
        y axis line style={draw=none},
        xtick style={draw=none},
        ytick style={draw=none},
        clip mode=individual,
        legend cell align=left,
        legend style={at={(1,1.08)}, anchor=north west, font=\footnotesize, draw=black},
        nodes near coords,
        every node near coord/.append style={color=black,rotate=90, anchor=west,font=\footnotesize},
        point meta=explicit symbolic
      ]

      \addplot+[draw=blue, fill=blue!28] coordinates {
          (arxiv,7) [$10.29\times$]
          (ppi,7) [$16.74\times$]
          (reddit2,7) [$12.5\times$]
          (flickr,7) [$13.29\times$]
          (yelp,7) [$9.11\times$]
        };

      \addplot+[draw=red, fill=red!28] coordinates {
          (arxiv,1.18) [$1.18\times$]
          (ppi,1.67) [$1.67\times$]
          (reddit2,2.92) [$2.92\times$]
          (flickr,1.28) [$1.28\times$]
          (yelp,1.4) [$1.4\times$]
        };

      \legend{FPGA vs.\ CPU, FPGA vs.\ GPU}
      \draw [ultra thick, white, decoration={snake, amplitude=1pt}, decorate]
      (rel axis cs:0,0.85) -- (rel axis cs:1,0.85);
      \draw[dashed, gray] (rel axis cs:0,{1/7}) -- (rel axis cs:1,{1/7});
    \end{axis}
  \end{tikzpicture}
  \caption{Energy Improvement of the FPGA over the CPU and the GPU.}
  \label{fig:energy}
\end{figure}
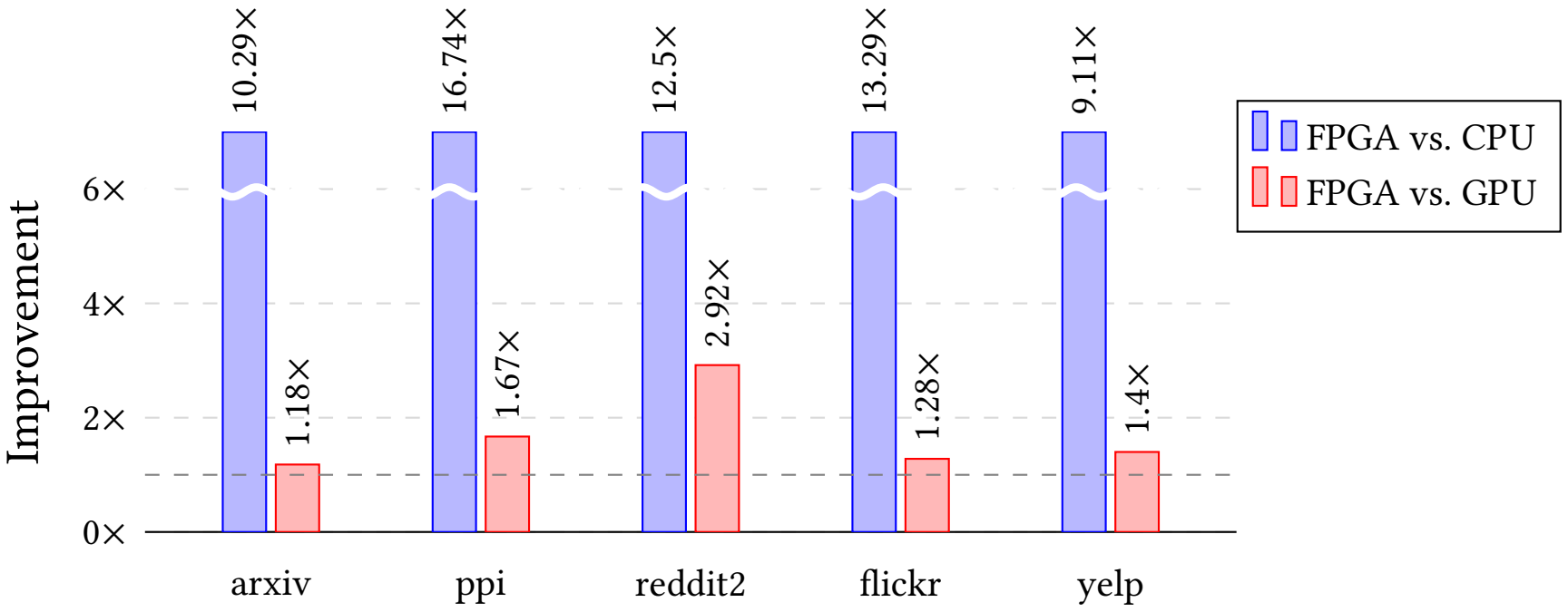

\noindent\textbf{Energy Consumption:} Figure~\ref{fig:energy} shows the per-epoch improvement in energy consumption for our GCN training accelerator against CPU and GPU baselines.
Compared to the CPU baseline, our GCN training accelerator achieves $9.11-16.74\times$ ($12.38\times$, on average) lower energy consumption per epoch.
Our GCN training accelerator uses $1.28-2.8\times$ ($1.87\times$ on average) lower energy per epoch relative to the GPU baseline.
The energy consumption on the CPU baseline was measured using the pyRAPL~\cite{pyrapl2020} library, while
the pyNVML~\cite{pynvml} library was used on the GPU baseline. On the FPGA, power values were polled from board sensors using
the \texttt{xbutil} utility packaged with the Xilinx runtime.
For each device, the sampled power was integrated over the measured
epoch runtime to obtain the energy per epoch. For a fair comparison, the device's power values were sampled
when the device was idle and when the workload was executed. The \emph{baseline} energy consumption is obtained by
multiplying the idle power with time spent for the epoch. This value is independent of the workload.
Subtracting the \emph{baseline} energy consumption from the \emph{active} reading isolates the energy that can be attributed
to the computation, which is given by $E_\text{compute} = \int_0^T P_\text{active}(t)\,dt \;-\; P_\text{baseline}\cdot T$
Unlike FPGAs, CPUs/GPUs spend a considerable amount of energy per instruction for the overheads incurred by instruction fetch/decode,
caching, speculative execution, instruction reordering, and maintaining the associated bookkeeping.
The deep dataflow pipelines implemented on the FPGA can keep data in-flight between the pipeline
stages rather than moving it between the cache hierarchies and off-chip memory as seen on
CPUs/GPUs. Thus, FPGAs eliminate the energy incurred on data movement, that is prominent on CPU/GPU architectures.

\begin{table}[t]
  \centering
  \begin{tabular}{l l l}
      \toprule
      \textbf{Device} & \textbf{Baseline (idle, ready to run)}                & \textbf{Tool}       \\
      \midrule
      CPU             & Powered, data in RAM, threads idle                    & RAPL                \\
      GPU             & CUDA context created, data in VRAM, no kernel running & NVML                \\
      FPGA            & Bitstream loaded, clocks running, no kernel running   & \texttt{xbutil}/XRT \\
      \bottomrule
    \end{tabular}
  \caption{Power-measurement baselines for the CPU/GPU/FPGA comparison, measured after few warmup epochs}
  \label{tab:baselines}
\end{table}

\begin{figure}[!h]
  \centering
  \begin{tikzpicture}
    \begin{axis}[
        ybar,
        width=0.6\linewidth,
        height=4.5cm,
        bar width=9pt,
        title={},
        title style={},
        ylabel={Improvement},
        symbolic x coords={arxiv, ppi, reddit2, flickr, yelp},
        xtick=data,
        enlarge x limits=0.15,
        ymin=0, ymax=2,
        ytick={0,1,2},
        yticklabel={$\pgfmathprintnumber{\tick}\times$},
        x tick label style={rotate=0,font=\footnotesize},
        y tick label style={rotate=0,font=\footnotesize},
        ymajorgrids=true,
        grid style={dashed, gray!30},
        axis x line*=bottom,
        axis y line*=left,
        y axis line style={draw=none},
        xtick style={draw=none},
        ytick style={draw=none},
        clip mode=individual,
        legend columns=1,
        legend cell align=left,
        legend style={at={(1,1.08)}, anchor=north west, font=\footnotesize, draw=black},
        nodes near coords,
        every node near coord/.append style={color=black,rotate=90, anchor=west,font=\footnotesize},
        point meta=explicit symbolic
      ]

      \addplot+[draw=blue, fill=blue!28] coordinates {
          (arxiv,0.79) [$0.79\times$]
          (ppi,1.75) [$1.75\times$]
          (reddit2,1.11) [$1.11\times$]
          (flickr,1.5) [$1.5\times$]
          (yelp,1.23) [$1.23\times$]
        };

      \addplot+[draw=red, fill=red!28] coordinates {
          (arxiv,0.68) [$0.68\times$]
          (ppi,0.8) [$0.8\times$]
          (reddit2,1.02) [$1.02\times$]
          (flickr,0.67) [$0.67\times$]
          (yelp,1.7) [$1.7\times$]
        };

      \legend{FPGA vs.\ CPU, FPGA vs.\ GPU}
      \draw[dashed, gray] (rel axis cs:0,{1/2}) -- (rel axis cs:1,{1/2});
    \end{axis}
  \end{tikzpicture}

  \caption{Memory Consumption Improvement of the FPGA over the CPU and the GPU.}
  \label{fig:memory}
\end{figure}
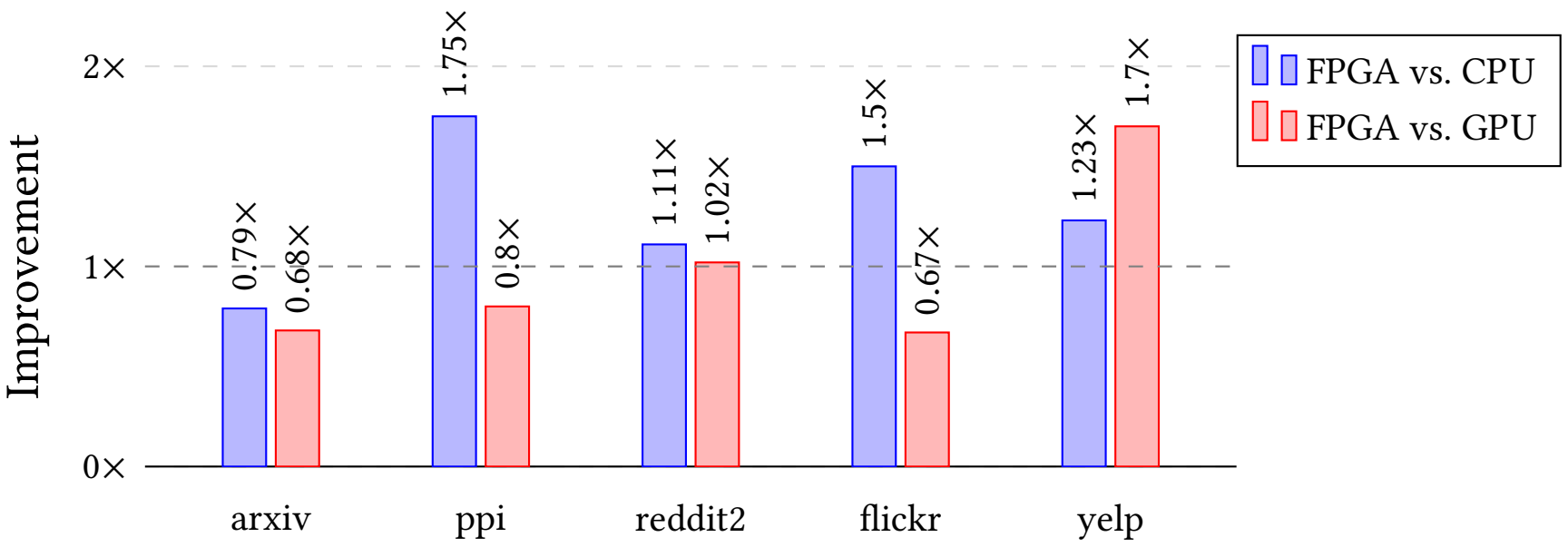
\noindent\textbf{Memory Consumption:} Figure~\ref{fig:memory} shows the per-epoch improvement in memory utilization for our accelerator against the CPU-based
and GPU-based baselines. As stated earlier, the SLRs in our accelerator work in pairs: the memory buffers for the CSR graph representation, aggregation vectors, and node
feature vectors allocated off-chip are replicated between the \texttt{(SLR[0], SLR[1])} and \texttt{(SLR[2], SLR[3])} pairs in their respective
DDR memory banks (that is, between the \texttt{(DDR[0], DDR[1])} and \texttt{(DDR[2], DDR[3])} pairs). These buffers are synchronized for consistency
after every layer computation. Despite this buffer duplication on our accelerator and the baselines using efficient sparse primitives from the
\texttt{torch\_sparse} library, we observe that our GCN accelerator achieves a memory footprint reduction
of $0.79-1.79\times$ and $0.68-1.7\times$, relative to the CPU baseline and GPU baseline, respectively.
PyTorch's GCN training implementation on the CPU and GPU executes the layer computations as a sequence of sparse/dense operators that materialize the intermediate results.
Further, the neighbourhood traversal and aggregation in PyTorch adopt a gather-scatter message-passing scheme which materializes a per-edge message tensor.
The total memory requirement to hold these tensors scales with the number of edges (rather than the number of nodes) and the feature vector size.
In contrast, our accelerator avoids some of this explict materialization owing to its dataflow pipeline which passes the intermediate feature vectors from one producer stage
to another consumer stage over FIFO streams. This also avoids data being written back to off-chip memory by a producer operation and subsequently read
by a consumer operation from the off-chip memory.

\vspace{\baselineskip}
\noindent\textbf{Sensitivity to scaling to multiple SLRs:} We investigate how well the accelerator scales when replicated across multiple
Super-Logic Regions of the Alveo U250 FPGA, using one (\texttt{SLR[0]}), two (\texttt{SLR[2-3]}), three (\texttt{SLR[0,2-3]}),
and four SLRs (\texttt{SLR[0-3]}). In each configuration, we measured the per-epoch
time for the five benchmark datasets. The forward pass and the feature gradient
stages traverse neighbouring edges, fetch their associated feature vectors, and aggregate them. Hence, the running time of both these
\textit{message-passing} stages is influenced heavily by the graph density. In contrast, the node classification and weight gradient stages apply
transformations on a per-node basis, and their running time scales linearly with the number of nodes. In practice, the host launches these
\textit{message-passing} stages by assigning each SLR a contiguous range of target nodes, so that the ranges span roughly equal numbers of edges.
With exception to \texttt{ppi}, we observe $1.03-1.24\times$ ($1.12\times$, on average) improvement in per-epoch running on the four-SLR
configuration, compared to assigning each SLR an equal number of target nodes. For \texttt{ppi}, we observed identical scaleup regardless
whether nodes or edges were equally distributed across the SLR configurations.

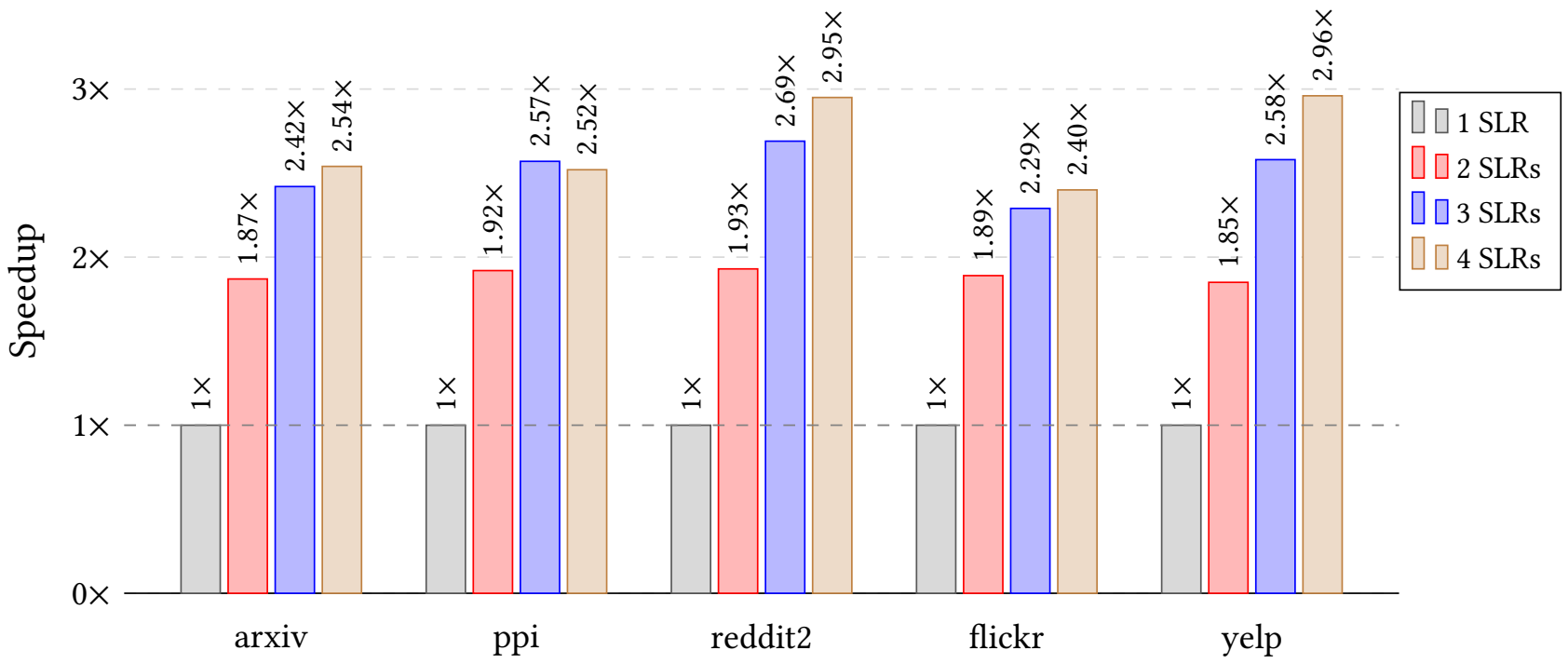
\begin{figure}[h]
  \centering
  \resizebox{0.7\textwidth}{!}{\begin{tikzpicture}
      \begin{axis}[
          ybar,
          width=13cm,
          height=7cm,
          bar width=10pt,
          title={},
          title style={},
          ylabel={Speedup},
          symbolic x coords={arxiv, ppi, reddit2, flickr, yelp},
          xtick=data,
          enlarge x limits=0.15,
          ymin=0, ymax=3.6,
          ytick={0,1,2,3},
          yticklabel={$\pgfmathprintnumber{\tick}\times$},
          x tick label style={rotate=0,font=\small},
          y tick label style={rotate=0,font=\small},
          ymajorgrids=true,
          grid style={dashed, gray!30},
          axis x line*=bottom,
          axis y line*=left,
          y axis line style={draw=none},
          xtick style={draw=none},
          ytick style={draw=none},
          legend columns=1,
          legend cell align=left,
          legend style={
              at={(1.0,0.5)}, anchor=south west,
              font=\footnotesize, draw=black,
            },
          nodes near coords,
          every node near coord/.append style={color=black,rotate=90, anchor=west,font=\footnotesize},
          point meta=explicit symbolic
        ]

        \addplot+[fill=gray!30, draw=gray!70!black] coordinates {
            (arxiv,1) [$1\times$]
            (ppi,1) [$1\times$]
            (reddit2,1) [$1\times$]
            (flickr,1) [$1\times$]
            (yelp,1) [$1\times$]
          };

        \addplot+[draw=red, fill=red!28] coordinates {
            (arxiv,1.87) [$1.87\times$]
            (ppi,1.92) [$1.92\times$]
            (reddit2,1.93) [$1.93\times$]
            (flickr,1.89) [$1.89\times$]
            (yelp,1.85) [$1.85\times$]
          };

        \addplot+[draw=blue, fill=blue!28] coordinates {
            (arxiv,2.42) [$2.42\times$]
            (ppi,2.57) [$2.57\times$]
            (reddit2,2.69) [$2.69\times$]
            (flickr,2.29) [$2.29\times$]
            (yelp,2.58) [$2.58\times$]
          };

        \addplot+[draw=brown, fill=brown!28] coordinates {
            (arxiv,2.54) [$2.54\times$]
            (ppi,2.52) [$2.52\times$]
            (reddit2,2.95) [$2.95\times$]
            (flickr,2.4) [$2.40\times$]
            (yelp,2.96) [$2.96\times$]
          };

        \legend{1 SLR, 2 SLRs, 3 SLRs, 4 SLRs}

        \draw[dashed, gray] (rel axis cs:0,{1/3.6}) -- (rel axis cs:1,{1/3.6});
      \end{axis}
    \end{tikzpicture}}
  \caption{Speedup of per-epoch training across SLRs, relative to a single SLR.}
  \label{fig:slr-speedup}
\end{figure}

\begin{figure}[h]
  \centering
  \begin{tikzpicture}[font=\footnotesize]
    \matrix[draw=black, inner sep=3pt, column sep=4pt,
      every node/.style={anchor=west, inner sep=1pt}] {
      \fill[draw=gray!70!black, fill=gray!30] (0,0) rectangle (0.25,0.25); & \node{1 SLR};  &
      \fill[draw=red, fill=red!28] (0,0) rectangle (0.25,0.25);            & \node{2 SLRs}; &
      \fill[draw=blue, fill=blue!28] (0,0) rectangle (0.25,0.25);          & \node{3 SLRs}; &
      \fill[draw=brown, fill=brown!28] (0,0) rectangle (0.25,0.25);        & \node{4 SLRs};   \\
    };
  \end{tikzpicture}

  \vspace{1ex}
  \begin{subfigure}[t]{0.48\linewidth}
    \centering
    \begin{tikzpicture}
      \begin{axis}[
          ybar,
          width=1.08\linewidth,
          height=5.2cm,
          bar width=4.5pt,
          title={},
          title style={},
          ylabel={Speedup},
          symbolic x coords={arxiv, ppi, reddit2, flickr, yelp},
          xtick=data,
          enlarge x limits=0.12,
          ymin=0, ymax=4.6,
          ytick={0,1,2,3,4},
          yticklabel={$\pgfmathprintnumber{\tick}\times$},
          x tick label style={rotate=0,font=\scriptsize},
          y tick label style={rotate=0,font=\scriptsize},
          ymajorgrids=true,
          grid style={dashed, gray!30},
          axis x line*=bottom,
          axis y line*=left,
          y axis line style={draw=none},
          xtick style={draw=none},
          ytick style={draw=none},
          clip mode=individual,
          nodes near coords,
          every node near coord/.append style={color=black,rotate=90, anchor=west,font=\tiny},
          point meta=explicit symbolic
        ]
        \addplot+[fill=gray!30, draw=gray!70!black] coordinates {(arxiv,1) [$1\times$] (ppi,1) [$1\times$] (reddit2,1) [$1\times$] (flickr,1) [$1\times$] (yelp,1) [$1\times$] };
        \addplot+[draw=red, fill=red!28] coordinates {(arxiv,1.71) [$1.71\times$] (ppi,1.87) [$1.87\times$] (reddit2,1.92) [$1.92\times$] (flickr,1.8) [$1.8\times$] (yelp,1.76) [$1.76\times$] };
        \addplot+[draw=blue, fill=blue!28] coordinates {(arxiv,2.22) [$2.22\times$] (ppi,2.63) [$2.63\times$] (reddit2,2.72) [$2.72\times$] (flickr,2.18) [$2.18\times$] (yelp,2.51) [$2.51\times$] };
        \addplot+[draw=brown, fill=brown!28] coordinates {(arxiv,2.22) [$2.22\times$] (ppi,2.37) [$2.37\times$] (reddit2,2.97) [$2.97\times$] (flickr,2.06) [$2.06\times$] (yelp,2.98) [$2.98\times$] };
      \end{axis}
    \end{tikzpicture}
    \caption{Forward Pass}
    \label{fig:slrscale-fwd}
  \end{subfigure}
  \hfill
  \begin{subfigure}[t]{0.48\linewidth}
    \centering
    \begin{tikzpicture}
      \begin{axis}[
          ybar,
          width=1.08\linewidth,
          height=5.2cm,
          bar width=4.5pt,
          title={},
          title style={},
          ylabel={Speedup},
          symbolic x coords={arxiv, ppi, reddit2, flickr, yelp},
          xtick=data,
          enlarge x limits=0.12,
          ymin=0, ymax=4.6,
          ytick={0,1,2,3,4},
          yticklabel={$\pgfmathprintnumber{\tick}\times$},
          x tick label style={rotate=0,font=\scriptsize},
          y tick label style={rotate=0,font=\scriptsize},
          ymajorgrids=true,
          grid style={dashed, gray!30},
          axis x line*=bottom,
          axis y line*=left,
          y axis line style={draw=none},
          xtick style={draw=none},
          ytick style={draw=none},
          clip mode=individual,
          nodes near coords,
          every node near coord/.append style={color=black,rotate=90, anchor=west,font=\tiny},
          point meta=explicit symbolic
        ]
        \addplot+[fill=gray!30, draw=gray!70!black] coordinates {(arxiv,1) [$1\times$] (ppi,1) [$1\times$] (reddit2,1) [$1\times$] (flickr,1) [$1\times$] (yelp,1) [$1\times$] };
        \addplot+[draw=red, fill=red!28] coordinates {(arxiv,2) [$2\times$] (ppi,1.99) [$1.99\times$] (reddit2,2) [$2\times$] (flickr,2) [$2\times$] (yelp,2) [$2\times$] };
        \addplot+[draw=blue, fill=blue!28] coordinates {(arxiv,3.02) [$3.02\times$] (ppi,3.02) [$3.02\times$] (reddit2,3) [$3\times$] (flickr,3.05) [$3.05\times$] (yelp,3) [$3\times$] };
      \end{axis}
    \end{tikzpicture}
    \caption{Node Classify Pass}
    \label{fig:slrscale-ncp}
  \end{subfigure}
  \\[1.5ex]
  \begin{subfigure}[t]{0.48\linewidth}
    \centering
    \begin{tikzpicture}
      \begin{axis}[
          ybar,
          width=1.08\linewidth,
          height=5.2cm,
          bar width=4.5pt,
          title={},
          title style={},
          ylabel={Speedup},
          symbolic x coords={arxiv, ppi, reddit2, flickr, yelp},
          xtick=data,
          enlarge x limits=0.12,
          ymin=0, ymax=4.6,
          ytick={0,1,2,3,4},
          yticklabel={$\pgfmathprintnumber{\tick}\times$},
          x tick label style={rotate=0,font=\scriptsize},
          y tick label style={rotate=0,font=\scriptsize},
          ymajorgrids=true,
          grid style={dashed, gray!30},
          axis x line*=bottom,
          axis y line*=left,
          y axis line style={draw=none},
          xtick style={draw=none},
          ytick style={draw=none},
          clip mode=individual,
          nodes near coords,
          every node near coord/.append style={color=black,rotate=90, anchor=west,font=\tiny},
          point meta=explicit symbolic
        ]
        \addplot+[fill=gray!30, draw=gray!70!black] coordinates {(arxiv,1) [$1\times$] (ppi,1) [$1\times$] (reddit2,1) [$1\times$] (flickr,1) [$1\times$] (yelp,1) [$1\times$] };
        \addplot+[draw=red, fill=red!28] coordinates {(arxiv,1.97) [$1.97\times$] (ppi,1.96) [$1.96\times$] (reddit2,1.99) [$1.99\times$] (flickr,1.94) [$1.94\times$] (yelp,1.99) [$1.99\times$] };
        \addplot+[draw=blue, fill=blue!28] coordinates {(arxiv,2.93) [$2.93\times$] (ppi,2.91) [$2.91\times$] (reddit2,2.96) [$2.96\times$] (flickr,2.82) [$2.82\times$] (yelp,2.94) [$2.94\times$] };
        \addplot+[draw=brown, fill=brown!28] coordinates {(arxiv,3.94) [$3.94\times$] (ppi,3.84) [$3.84\times$] (reddit2,3.94) [$3.94\times$] (flickr,3.88) [$3.88\times$] (yelp,3.98) [$3.98\times$] };
      \end{axis}
    \end{tikzpicture}
    \caption{Weight Gradient}
    \label{fig:slrscale-wgrad}
  \end{subfigure}
  \hfill
  \begin{subfigure}[t]{0.48\linewidth}
    \centering
    \begin{tikzpicture}
      \begin{axis}[
          ybar,
          width=1.08\linewidth,
          height=5.2cm,
          bar width=4.5pt,
          title={},
          title style={},
          ylabel={Speedup},
          symbolic x coords={arxiv, ppi, reddit2, flickr, yelp},
          xtick=data,
          enlarge x limits=0.12,
          ymin=0, ymax=4.6,
          ytick={0,1,2,3,4},
          yticklabel={$\pgfmathprintnumber{\tick}\times$},
          x tick label style={rotate=0,font=\scriptsize},
          y tick label style={rotate=0,font=\scriptsize},
          ymajorgrids=true,
          grid style={dashed, gray!30},
          axis x line*=bottom,
          axis y line*=left,
          y axis line style={draw=none},
          xtick style={draw=none},
          ytick style={draw=none},
          clip mode=individual,
          nodes near coords,
          every node near coord/.append style={color=black,rotate=90, anchor=west,font=\tiny},
          point meta=explicit symbolic
        ]
        \addplot+[fill=gray!30, draw=gray!70!black] coordinates {(arxiv,1) [$1\times$] (ppi,1) [$1\times$] (reddit2,1) [$1\times$] (flickr,1) [$1\times$] (yelp,1) [$1\times$] };
        \addplot+[draw=red, fill=red!28] coordinates {(arxiv,1.72) [$1.72\times$] (ppi,1.86) [$1.86\times$] (reddit2,1.92) [$1.92\times$] (flickr,1.76) [$1.76\times$] (yelp,1.75) [$1.75\times$] };
        \addplot+[draw=blue, fill=blue!28] coordinates {(arxiv,2.21) [$2.21\times$] (ppi,2.53) [$2.53\times$] (reddit2,2.72) [$2.72\times$] (flickr,2.18) [$2.18\times$] (yelp,2.51) [$2.51\times$] };
        \addplot+[draw=brown, fill=brown!28] coordinates {(arxiv,2.21) [$2.21\times$] (ppi,2.33) [$2.33\times$] (reddit2,2.97) [$2.97\times$] (flickr,2.18) [$2.18\times$] (yelp,2.98) [$2.98\times$] };
      \end{axis}
    \end{tikzpicture}
    \caption{Feature Gradient}
    \label{fig:slrscale-fgrad}
  \end{subfigure}
  \caption{Speedup of each stage across SLR counts (1--4), relative to a single SLR, for per-epoch training.}
  \label{fig:slr-stage-scaling}
\end{figure}
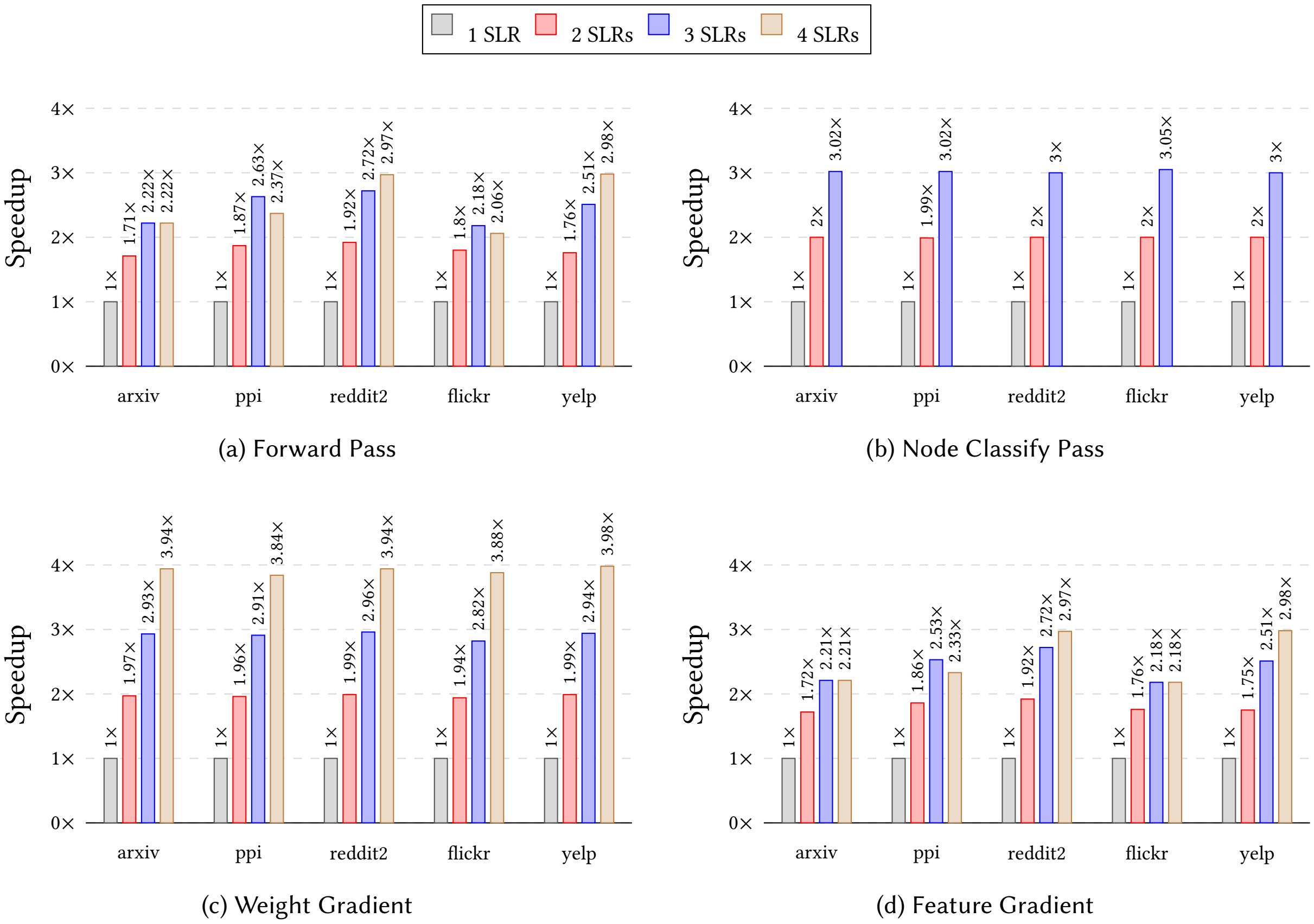

Figure~\ref{fig:slr-speedup} shows the speedups of per-epoch training for two-SLR, three-SLR, and four-SLR configurations relative to the one-SLR configuration.
In the two-SLR configuration (\texttt{SLR[2-3]}), the SLRs work as equal peers with roughly homogeneous resource availability
(see Table~\ref{table:resources2}), which produces a near-linear speedup of $1.87-1.93\times$ across all the benchmark datasets.
This indicates that the workload in this configuration is fairly distributed among the two SLRs. However, moving beyond the two-SLR
configuration continues to yield speedups, but departs from linearity. Figure~\ref{fig:slr-stage-scaling} shows how the running times
of each of the stages within an epoch scale with the different SLR configurations.

For the forward pass (Figure~\ref{fig:slrscale-fwd}) and feature gradient computation (Figure~\ref{fig:slrscale-fgrad}) steps, the design scales monotonically
with increasing SLR count. As mentioned earlier, \texttt{SLR[0]}, \texttt{SLR[2]}, and \texttt{SLR[3]} have four GCN layer dataflow pipelines each,
while \texttt{SLR[1]} has only two dataflow pipelines (due to lower availability of on-chip resources). Hence, only denser graphs such as
\texttt{reddit2} and \texttt{yelp} continue the speedup forward from the three-SLR to the four-SLR configuration. The node-classification stage is absent in \texttt{SLR[1]}.
Hence, Figure~\ref{fig:slrscale-ncp} shows a linear speedup up to the three-SLR configuration, as the nodes are equally distributed among
the participating SLRs. Likewise, Figure~\ref{fig:slrscale-wgrad} shows a linear speedup of the weight gradient stage up to the four-SLR configuration.
Thus, on moving from one-SLR configuration to three-SLR configuration, the sub-linear speedup can be attributed to less-than-ideal scaling of the
\textit{message-passing} stages, namely, the forward pass and the feature gradient steps. The additional buffer synchronization
between \texttt{SLR[0-1]} and \texttt{SLR[2-3]} dwarfs the gains.

The four-SLR configuration manages to pull a marginal improvement over the three-SLR configuration
owing to (1) two additional dataflow pipelines (in \texttt{SLR[1]}, increasing the total count from 12 in the three-SLR configuration to 14)
for \textit{message-passing} stages, and (2) from the additional weight gradient stage in \texttt{SLR[1]}. Likewise,
additional buffer synchronization between \texttt{SLR[0-1]} and \texttt{SLR[2-3]} plays a spoilsport for these incremental gains.
On the four-SLR configuration, dense graphs, such as \texttt{reddit2} and \texttt{yelp}, spend only
$2.69\%$ and $4.86\%$ per-epoch running time in buffer synchronization, while sparse graphs such as \texttt{arxiv} and \texttt{flickr} spend $8.6\%$
and $10.16\%$ of their respective per-epoch times. texttt{ppi}'s speedup for four-SLR configuration (Figure~\ref{fig:slr-speedup}) is slightly
lower due slightly poor scaleup of forward pass and feature gradient stages (see Figures~\ref{fig:slrscale-fwd},\ref{fig:slrscale-fgrad}).

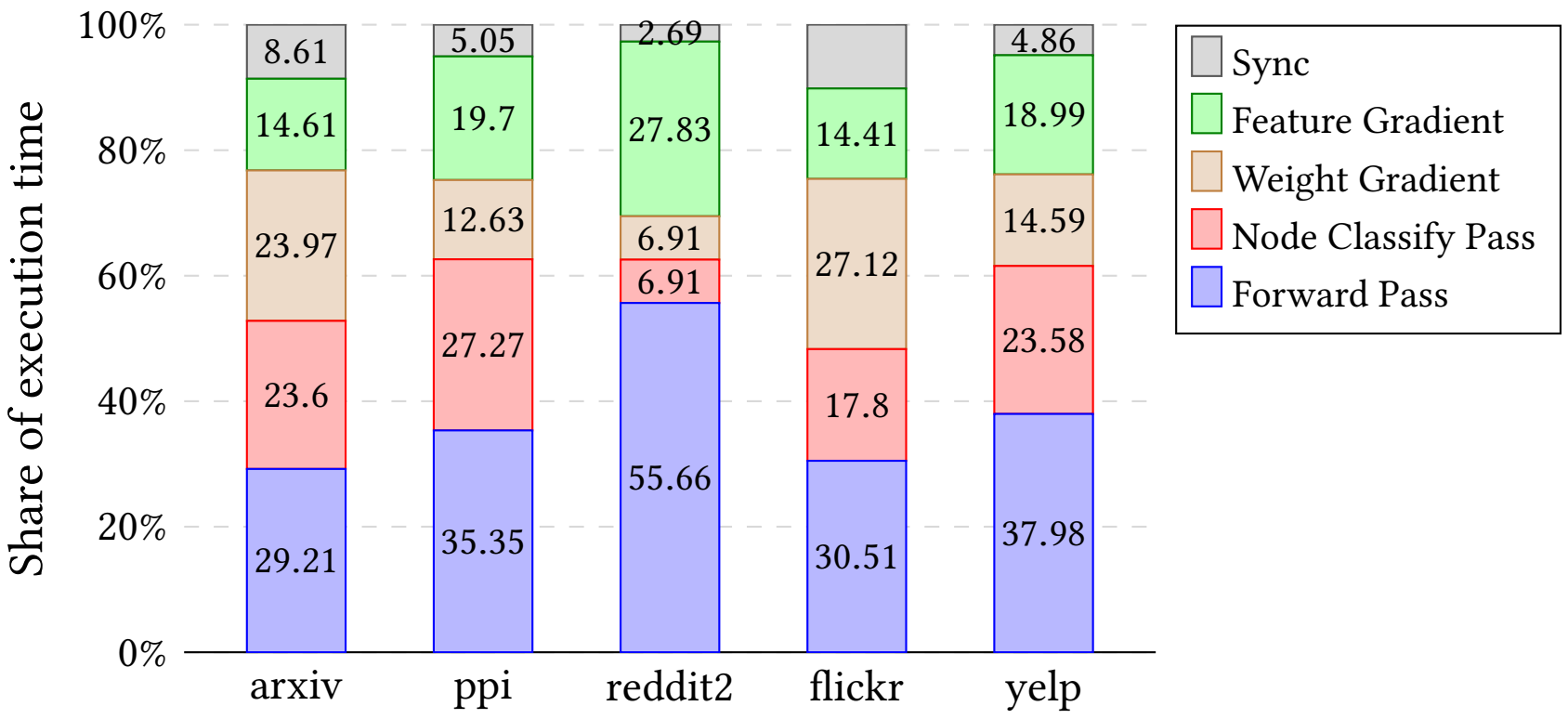
\begin{figure}[h]
  \centering
  \begin{tikzpicture}
    \begin{axis}[
        ybar stacked,
        width=8.5cm,
        height=6.05cm,
        bar width=20pt,
        title={},
        title style={},
        ylabel={Share of execution time},
        symbolic x coords={arxiv, ppi, reddit2, flickr, yelp},
        xtick=data,
        enlarge x limits=0.15,
        ymin=0, ymax=100,
        ytick={0,20,40,60,80,100},
        yticklabel={$\pgfmathprintnumber{\tick}\%$},
        x tick label style={rotate=0,font=\small},
        y tick label style={rotate=0,font=\small},
        ymajorgrids=true,
        grid style={dashed, gray!30},
        axis x line*=bottom,
        axis y line*=left,
        y axis line style={draw=none},
        xtick style={draw=none},
        ytick style={draw=none},
        nodes near coords,
        legend columns=1,
        legend cell align=left,
        reverse legend,
        legend style={
            at={(1.02,1)}, anchor=north west,
            font=\footnotesize, draw=black,
          },
        every node near coord/.append style={
            font=\footnotesize,
            text=black
          }
      ]

      \addplot+[draw=blue, fill=blue!28] coordinates {
          (arxiv,29.21) [29.21]
          (ppi,35.35) [35.35]
          (reddit2,55.66) [55.66]
          (flickr,30.51) [30.51]
          (yelp,37.98) [37.98]
        };

      \addplot+[draw=red, fill=red!28] coordinates {
          (arxiv,23.60) (ppi,27.27) (reddit2,6.91) (flickr,17.80) (yelp,23.58)
        };

      \addplot+[draw=brown, fill=brown!28] coordinates {
          (arxiv,23.97) (ppi,12.63) (reddit2,6.91) (flickr,27.12) (yelp,14.59)
        };

      \addplot+[draw=green!50!black, fill=green!28] coordinates {
          (arxiv,14.61) (ppi,19.70) (reddit2,27.83) (flickr,14.41) (yelp,18.99)
        };

      \addplot+[fill=gray!30, draw=gray!70!black] coordinates {
          (arxiv,8.61) (ppi,5.05) (reddit2,2.69) (flickr,10.17) (yelp,4.86)
        };

      \legend{Forward Pass, Node Classify Pass, Weight Gradient, Feature Gradient, Sync}
    \end{axis}
  \end{tikzpicture}
  \caption{Performance breakdown with 4 SLRs.}
  \label{fig:breakdown-4slr}
\end{figure}

Figure~\ref{fig:breakdown-4slr} attributes the contribution of each to the per-epoch time for our benchmark graphs on a
four-SLR configuration. For \texttt{reddit2}, the forward pass and the feature gradient stages dominate in their share of
per-epoch running time at $55.66\%$ and $27.83\%$, respectively. This is because \texttt{reddit2} has a large average degree,
which decimates the contribution of the weight gradient and node classification stages, whose running times are proportional
to the total number of nodes. In contrast, sparser graphs such as \texttt{arxiv} and \texttt{flickr} spend a larger fraction
on node-intensive weight-gradient ($23.97\%$ and $27.12\%$, respectively) and node-classification ($23.6\%$ and $17.8\%$, respectively) stages.
The forward-pass stage also occupies a nearly identical share ($\approx 29-30\%$). However, the potential gains from these
node-intensive steps (which have excellent scaleup as shown in Figure~\ref{fig:slrscale-ncp},~\ref{fig:slrscale-wgrad}, across SLR configurations)
is not sufficient to thwart the poorer scaling from the \textit{message-passing} stages (see Figure~\ref{fig:slrscale-fwd},~\ref{fig:slrscale-fgrad}),
and larger overheads originating from buffer-synchronization between the (\texttt{SLR[0]}, \texttt{SLR[1]}) and (\texttt{SLR[2]}, \texttt{SLR[3]}) pairs.

\subsection{Performance Ablation Studies}

This section assesses how different architectural choices impact the performance 
of a GCN message-passing layer computation on a single SLR. We evaluate by isolating 
a single design decision while retaining the rest of the architecture, across the
benchmark graph datasets varying in scale, density and degree distribution. The SLR 
has four edge-aggregation/node-transformation dataflow pipelines. 
We examine five different dimensions, namely, number of compute pipelines per SLR, the effect of edge/node
transformation overlap, feature vector caching, and cache request pipelining. Each
aggregation processing element of the message-passing layer is equipped with a
512-line set-associative feature vector cache (configured as eight-way set-associative
structure with 64 sets). Reuse is ensured when the stream of neighbouring nodes
processed fall within the same cache residency window. Our accelerator processes a batch
of $2^{16}$ target nodes at a time, and the target nodes of each batch are equally divided
among four edge-aggregation/node-transformation dataflow pipelines.

\begin{table}[h]
  \centering
  \small
  \setlength{\tabcolsep}{4pt}
  \begin{tabular}{l rrr rrr rrr}
      \toprule
              & \multicolumn{3}{c}{Cache Hit Rate} & \multicolumn{3}{c}{Cache Misses / Node} & \multicolumn{3}{c}{Mean/Median $|\mathrm{src}-\mathrm{dst}|$}                                                                           \\
      \cmidrule(lr){2-4}\cmidrule(lr){5-7}\cmidrule(lr){8-10}
      Graph   & Orig.                              & RCM                                     & METIS                                                         & Orig. & RCM   & METIS & Orig.           & RCM           & METIS         \\
      \midrule
      arxiv   & 10.30\%                            & 33.50\%                                 & 45\%                                                          & 8.17  & 6.06  & 5.01  & 30.26k/26.59k   & 9.83k/8.35k   & 2.71k/243     \\
      ppi     & 56.40\%                            & 59.70\%                                 & 58.70\%                                                       & 12.33 & 11.42 & 11.69 & 841.50/694      & 615/479       & 682/371       \\
      reddit2 & 3.60\%                             & 7.50\%                                  & 8.20\%                                                        & 68.34 & 65.55 & 65.05 & 51.24k/45.01k   & 29.63k/21.01k & 9.64k/1.23k   \\
      flickr  & 13.70\%                            & 23.20\%                                 & 27.10\%                                                       & 5.08  & 4.52  & 4.29  & 16.20k/14.32k   & 11.31k/10.86k & 5.19k/363     \\
      yelp    & 7.20\%                             & 12.10\%                                 & 10.50\%                                                       & 13.72 & 12.99 & 13.23 & 160.03k/139.94k & 68.53k/40.67k & 54.04k/10.47k \\
      \bottomrule
    \end{tabular}
  \caption{Effect of vertex ordering (Original, RCM, METIS) on locality}
  \label{tab:reordering-locality}
\end{table}

Table~\ref{tab:reordering-locality} shows the cache-hit rate, the average cache misses per node, and the mean distance between every pair of target nodes and their neighbourhoods
for three different graph reordering schemes: the \textit{original} reordering, \emph{RCM (Reverse Cuthill-McKee)}, and \emph{METIS}-based reordering. The cache-hit
rate is a measure of how many feature vector requests were fulfilled by the on-chip cache. Cache Misses per node is the average number of feature vectors fetched from off-chip DDR4 memory,
per target node processed. This approximates the quantity $deg_{avg} \times (1 - rate_{hit})$, and is a direct measure of the off-chip DDR memory traffic.
Renumbering of nodes, and the corresponding permutation of feature-vectors/output-classes is permitted since the GCN computation is \textit{permutation-invariant}.
The RCM algorithm renumbers the graphs using breadth-first traversal, and attempts to renumber the neighbours of a node in a contiguous range. This increases the
likelihood of the neighbours to fall within the same cache residency window. However, this renumbering strategy renumbers denser connected cores more eagerly
into contiguous ranges, causing some imbalance. METIS-based graph renumbering proceeds by first partitioning the graph nodes into smaller parts of a specific target
window size, so that edge cuts between the parts are minimised, followed by renumbering each part with a contiguous range. Thus, densely connected nodes can be
grouped within the same window, which directly improves the on-chip cache hit rate.

\begin{figure}[h]
  \centering
  \begin{tikzpicture}
    \begin{axis}[
        ybar,
        width=13cm,
        height=5cm,
        bar width=9pt,
        title={},
        title style={},
        ylabel={Speedup},
        symbolic x coords={arxiv, ppi, reddit2, flickr, yelp},
        xtick=data,
        enlarge x limits=0.15,
        ymin=0, ymax=2.6,
        ytick={0,0.5,1,1.5,2},
        yticklabel={$\pgfmathprintnumber{\tick}\times$},
        x tick label style={rotate=0,font=\small},
        y tick label style={rotate=0,font=\small},
        ymajorgrids=true,
        grid style={dashed, gray!30},
        axis x line*=bottom,
        axis y line*=left,
        y axis line style={draw=none},
        xtick style={draw=none},
        ytick style={draw=none},
        legend columns=1,
        legend cell align=left,
        legend style={
            at={(1.25,0.98)}, anchor=north east,
            font=\footnotesize, draw=black,
          },
        nodes near coords,
        every node near coord/.append style={color=black,rotate=90, anchor=west,font=\footnotesize},
        point meta=explicit symbolic
      ]

      \addplot+[draw=red, fill=red!28] coordinates {
          (arxiv,1.24) [$1.24\times$]
          (ppi,1.49) [$1.49\times$]
          (reddit2,1.05) [$1.05\times$]
          (flickr,1.03) [$1.03\times$]
          (yelp,1.03) [$1.03\times$]
        };

      \addplot+[draw=brown, fill=brown!28] coordinates {
          (arxiv,1.46) [$1.46\times$]
          (ppi,1.63) [$1.63\times$]
          (reddit2,1.98) [$1.98\times$]
          (flickr,1.39) [$1.39\times$]
          (yelp,1.47) [$1.47\times$]
        };

      \addplot+[draw=blue, fill=blue!28] coordinates {
          (arxiv,1.63) [$1.63\times$]
          (ppi,1.25) [$1.25\times$]
          (reddit2,1.08) [$1.08\times$]
          (flickr,1.58) [$1.58\times$]
          (yelp,1.26) [$1.26\times$]
        };

      \legend{Cache, Pipelined Arbitrator, Edge/node overlap}

      \draw[dashed, gray] (rel axis cs:0,{1/2.6}) -- (rel axis cs:1,{1/2.6});
    \end{axis}
  \end{tikzpicture}
  \caption{Speedup from caching, cache request pipelining, and from the overlap of edge and node transformation, per graph.}
  \label{fig:ablation-speedups-merged}
\end{figure}
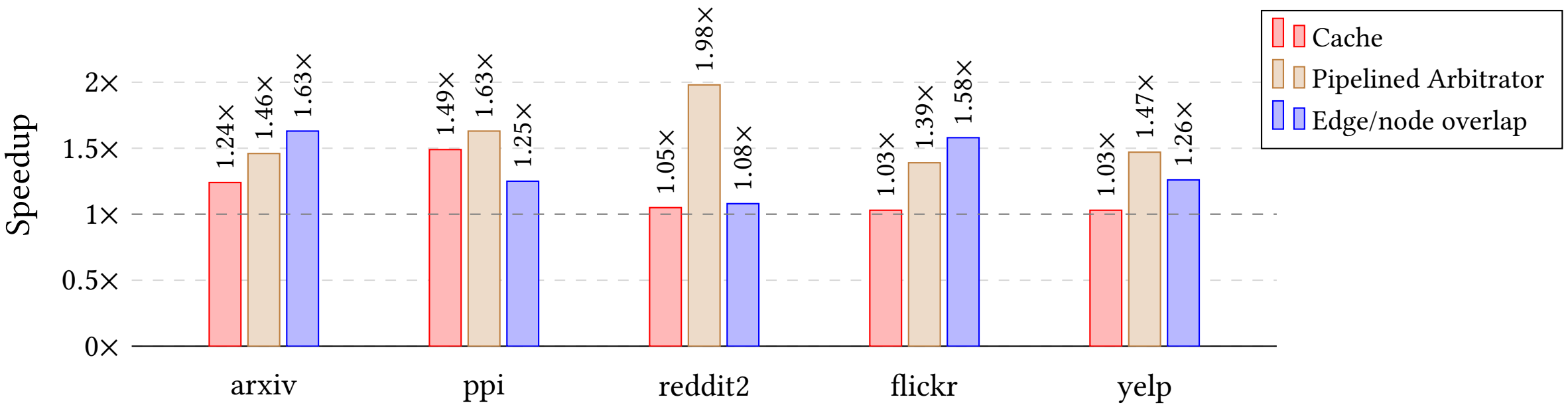
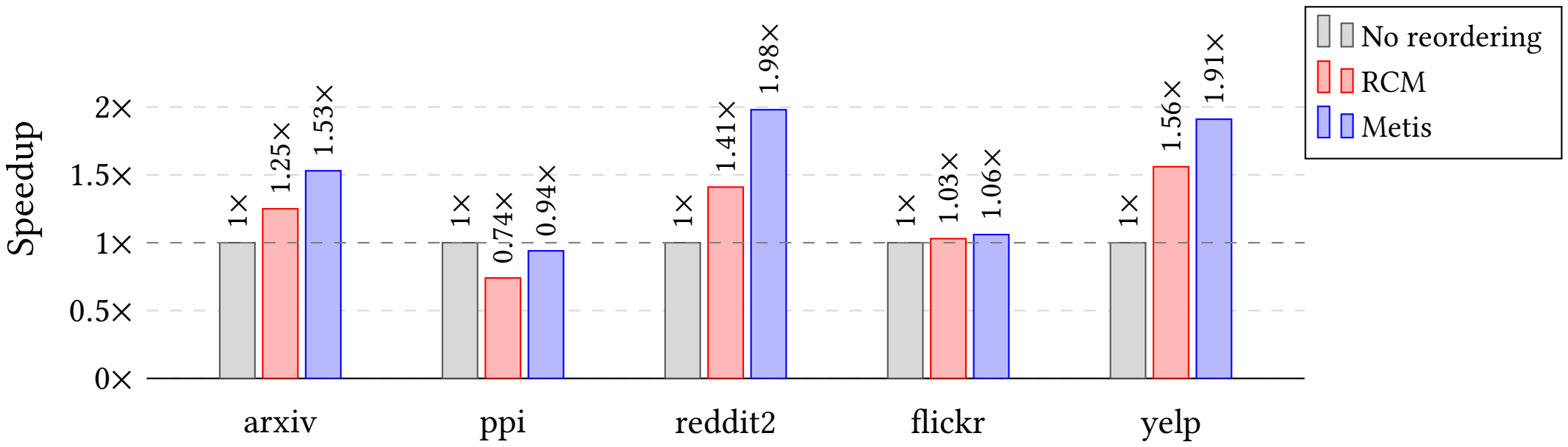
\begin{figure}[h]
  \centering
  \begin{tikzpicture}
    \begin{axis}[
        ybar,
        width=12cm,
        height=5cm,
        bar width=9pt,
        title={},
        title style={},
        ylabel={Speedup},
        symbolic x coords={arxiv, ppi, reddit2, flickr, yelp},
        xtick=data,
        enlarge x limits=0.15,
        ymin=0, ymax=2.8,
        ytick={0,0.5,1,1.5,2},
        yticklabel={$\pgfmathprintnumber{\tick}\times$},
        x tick label style={rotate=0,font=\small},
        y tick label style={rotate=0,font=\small},
        ymajorgrids=true,
        grid style={dashed, gray!30},
        axis x line*=bottom,
        axis y line*=left,
        y axis line style={draw=none},
        xtick style={draw=none},
        ytick style={draw=none},
        legend columns=1,
        legend cell align=left,
        legend style={
            at={(1.0,0.98)}, anchor=north west,
            font=\footnotesize, draw=black,
          },
        nodes near coords,
        every node near coord/.append style={color=black,rotate=90, anchor=west,font=\footnotesize},
        point meta=explicit symbolic
      ]

      \addplot+[fill=gray!30, draw=gray!70!black] coordinates {
          (arxiv,1) [$1\times$]
          (ppi,1) [$1\times$]
          (reddit2,1) [$1\times$]
          (flickr,1) [$1\times$]
          (yelp,1) [$1\times$]
        };

      \addplot+[draw=red, fill=red!28] coordinates {
          (arxiv,1.25) [$1.25\times$]
          (ppi,0.74) [$0.74\times$]
          (reddit2,1.41) [$1.41\times$]
          (flickr,1.03) [$1.03\times$]
          (yelp,1.56) [$1.56\times$]
        };

      \addplot+[draw=blue, fill=blue!28] coordinates {
          (arxiv,1.53) [$1.53\times$]
          (ppi,0.94) [$0.94\times$]
          (reddit2,1.98) [$1.98\times$]
          (flickr,1.06) [$1.06\times$]
          (yelp,1.91) [$1.91\times$]
        };

      \legend{No reordering, RCM, Metis}
      \draw[dashed, gray] (rel axis cs:0,{1/2.8}) -- (rel axis cs:1,{1/2.8});
    \end{axis}
  \end{tikzpicture}
  \caption{Speedup from graph reordering (RCM and Metis) relative to no reordering, per graph.}
  \label{fig:reordering-speedup}
\end{figure}

\noindent\textbf{Effect of graph reordering and caching: } The speedups obtained for RCM and METIS-based reordering against the original ordering
are shown in Figure~\ref{fig:reordering-speedup}. The impact of caching feature-vectors on-chip with METIS reordering is shown in Figure~\ref{fig:ablation-speedups-merged} (shown
in \textcolor{red}{\texttt{red}} bars). As shown in Table~\ref{tab:reordering-locality}, reordering influences the effectiveness of on-chip
caching across the benchmark graphs, which falls into two observed patterns.

Graphs such as \texttt{arxiv}, \texttt{ppi}, and  \texttt{flickr} show stronger \textit{reuse} patterns.
On \texttt{arxiv}, the cache hit rates improve steadily from $10.3\%$ on the original ordering,
to $33.50\%$ on RCM, and further up to $45\%$ on METIS. Four out of nine feature vector requests are served by the on-chip cache for METIS reordering,
eliminating misses per node by $1.63\times$ compared to the original ordering. Also, the edge-aggregation/node-transformation
dataflow pipelines show $1.25\times$ and $1.53\times$ improvement for RCM and METIS-based reordering, respectively. Thus, the impact of
reordering on \texttt{arxiv} is due to improvement in cache-hit rate. On \texttt{ppi}, the hit rate is barely affected by reordering
and remains consistently high, serving approximately 16 out of 29 neighbours per node from the cache.
On \texttt{flickr}, the hit-rate steadily improves from $13.70\%$ (original ordering) to $23.2\%$ ($1.69\times$) for RCM and
$27.10\%$ ($1.98\times$) for METIS. But neither reordering nor caching has much impact on \texttt{flickr}. As the sparsest among our benchmark graphs
(avg. degree 5.89), the dataflow pipelines are dominated by the node-aggregation stages, which stall the upstream edge-aggregation stages.
This diminishes gains from caching, resulting in only a $1.03\times$ improvement. The ratio of feature-vector rejections into the cache, to the admissions,
is $0.82$ on \texttt{arxiv}, and $0.80$ on \texttt{flickr}; the rejections are comparable to admissions, and admitted lines survive to be reused,
according to our cache-replacement policy.

On \texttt{reddit2} and \texttt{yelp}, the effect of caching is much less pronounced.
The mean cache misses per node barely improve with reordering. On \texttt{reddit2}, it falls from 68.34 in the original
ordering to 65.55 (RCM) and 65.05 (METIS). On \texttt{yelp}, it improves from 13.72 (original)
to 12.99 (RCM) and 13.23 (METIS). 
In both these graphs, these numbers remain close to their average node
degrees (70.86 for \texttt{reddit2} and 14.79 for \texttt{yelp}). By contrast, the average misses per node fall well below their average degree
on \texttt{arxiv} and \texttt{ppi}.
On METIS reordering, the cache hit rate
is merely $8.20\%$ on \texttt{reddit2} and $10.50\%$ on \texttt{yelp}, with caching contributing a minuscule $1.05\times$ and $1.03\times$ speedup, respectively.
The cache rejects 11.55 feature vectors for every one it admits on \texttt{reddit2}, and 17.87 on
\texttt{yelp}. The incoming nodes are contending highly for sets that are already holding
lines with higher remaining reference counts, and the resident lines are protected from being trashed.
As we shall see subsequently, the round-trip latency of these cache
misses can be absorbed by pipelining several requests back to back with the memory arbitrator. 
Despite the nearly unchanged miss counts, reordering still speeds up both graphs substantially. RCM and METIS reordering speed up \texttt{reddit2} and \texttt{yelp} 
by $1.41\times$/$1.56\times$ and $1.98\times$/$1.91\times$, respectively.
As shown in Table~\ref{tab:reordering-locality}, METIS reduces the mean/median distance between a target 
node and its neighbours by $5.31\times$/$36.59\times$ for \texttt{reddit2}, and $2.96\times$/$13.36\times$ 
for \texttt{yelp}, relative to the original ordering.
As a result, the neighbors of a target are grouped
much closer in DDR buffer instead of being scattered far apart from each other. This
improved locality, combined with pipelining several off-chip DDR requests, increases the DDR
row-buffer hit rate, which explains the remaining speedup.

\vspace{\baselineskip}
\noindent\textbf{Effect of graph reordering and load-balance: } The four pipelines are assigned an equal number of target nodes, but process an unequal number of neighbours
(the sum of their targets' degrees). This target-degree distribution determines the workload balance among the pipelines. Each pipeline's execution time is also determined by how effectively it
serves neighbours' feature vectors from its respective cache. Thus, the slowest pipeline bounds the 
execution time.
In the original ordering, we found that
\texttt{arxiv}, \texttt{yelp}, and \texttt{reddit2} receive a similar number of total edges across all four caches. For \texttt{ppi}, the
worst-affected pipeline has $9.19\%$ more edges than the mean. In \texttt{flickr}, the worst-affected dataflow pipeline receives $67.64\%$ more edges
than the mean. RCM improves the hit rate by reducing reuse distance but tends to worsen the imbalance.
Its breadth-first search renumbering maps densely connected graph cores into a contiguous range of node identifiers.
Thus, pipelines that receives a larger share of dense cores does disproportionately more work.
For example, on \texttt{yelp}, where one cache processes 3.05M feature vector requests (with a $13.3\%$ cache hit rate, avg. degree 22.75),
while the lightest cache only processes 1.44M requests (with a $10.4\%$ cache hit rate, avg. degree 10.67). On \texttt{reddit2},
the busiest cache processes nearly 3.126M edges (with a $6.8\%$ cache hit rate, avg.degree 81.24) against 2.37M requests on the lightest ($10.1\%$ cache hit rate,
avg.degree 61.69). The same effect is seen on \texttt{arxiv} and \texttt{flickr} datasets. METIS reordering corrects this
as all pipelines receive roughly equal number of edges, with the worst-affected caches
receiving $25.32-28.26\%$ of the total feature vector requests. \texttt{flickr}, which had the highest skew in the original ordering (with the worst-affected cache having
mean target degree of 9.87 and the least-affected 3.92), has its mean target degree in the $5.7-6.12$ range under METIS reordering. A similar observation
was also noticed for \texttt{reddit2} (mean target degree between $65.94-73.51$), and for \texttt{yelp} (mean target degree between $12.71-16.23$).
The cache hit rates are more uniform across the four pipelines; that is, $42.5-47.6\%$ for \texttt{arxiv}, $58.3-59.8\%$ for \texttt{ppi}, $7.0-10.4\%$ for \texttt{reddit2},
$9.8-11.4\%$ for \texttt{yelp}. This indicates that the locality is almost evenly spread across the four dataflow pipelines.

\begin{figure}[h]
  \centering\resizebox{0.65\textwidth}{!}{
    \begin{tikzpicture}[
        font=\small,
        aggr/.style={rectangle, draw=black, fill=yellow!70, minimum width=0.62cm, minimum height=0.42cm, inner sep=0},
        node-transform/.style={rectangle, draw=black, fill=blue!30, minimum width=0.62cm, minimum height=0.42cm, inner sep=0},
        edge-transform/.style={rectangle, draw=black, fill=blue!30, minimum width=0.62cm, minimum height=0.42cm, inner sep=0},
        lbl/.style={anchor=east, font=\bfseries\footnotesize},
        itl/.style={font=\itshape\footnotesize},
      ]

      \begin{scope}[yshift=0cm]
        \def\dx{0.66}
        \node[lbl] at (-0.3,0.55) (aggragation-label) {\textsf{Aggregation}};
        \node[aggr, minimum width = 1cm, right = 0.05 of aggragation-label] (aggr-1) {};
        \node[aggr, minimum width = 0.5cm, right = 0.1 of aggr-1] (aggr-2) {};
        \node[aggr, minimum width = 1.5cm, right = 0.1 of aggr-2] (aggr-3) {};
        \foreach \i in {0,...,10} {
            \draw[dotted] (\i*\dx-0.33,0.85) -- (\i*\dx-0.33,-0.45);
          }

        \node[lbl] at (-0.3,0)  {\textsf{NodeTransform}};
        \node[itl] at (1.3,0) {$\sim$ \textsf{Wasted idle cycles}};
        \foreach \i in {6,...,8} { \node[edge-transform] at (\i*\dx,0) {}; }
        \foreach \i in {6,...,8}  { \node[node-transform] at (\i*\dx,0) (node-transform-\i) {}; }
        \node[right = 0.2 of node-transform-8, yshift = 0.2cm, align = left] {\textbf{\textsf{\textcolor{bostonuniversityred}{Non Overlapped}}}};
      \end{scope}
      \begin{scope}[yshift=-2.5cm]
        \def\dx{0.66}
        \node[lbl] at (-0.33,1.0) (aggregation-label) {\textsf{Aggregation}};
        \node[aggr, minimum width = 1cm, right = 0.05 of aggregation-label] (aggr-1) {};
        \node[aggr, minimum width = 0.5cm, right = 0.1 of aggr-1] (aggr-2) {};
        \node[aggr, minimum width = 1.5cm, right = 0.1 of aggr-2] (aggr-3) {};
        \foreach \i in {0,...,10} {
            \draw[dotted] (\i*\dx-0.33,0.85) -- (\i*\dx-0.33,-0.45);
          }
        \foreach \i in {0,...,5} {
            \draw[dotted] (\i*\dx-0.33,1.3) -- (\i*\dx-0.33,-0.75);
          }

        \draw[-{Stealth[length=1.3mm]}] (1*\dx,0.75) -- (1*\dx,0.5);
        \draw[-{Stealth[length=1.3mm]}] (2*\dx,0.75) -- (2*\dx,0.5);
        \draw[-{Stealth[length=1.3mm]}] (4.5*\dx,0.75) -- (4.5*\dx,0.5);

        \node[rectangle, draw=black, fill=green!45, minimum width={7*\dx cm}, minimum height=0.42cm,
          anchor=west, font=\footnotesize, inner sep=1pt] at (-0.33,0.28) (aggr-feat-queue)
        {\textsf{Aggregated Features Queue}};

        \draw[-{Stealth[length=1.3mm]}] (1*\dx,0.05) -- (1*\dx,-0.2);
        \draw[-{Stealth[length=1.3mm]}] (2*\dx,0.05) -- (2*\dx,-0.2);
        \draw[-{Stealth[length=1.3mm]}] (4.5*\dx,0.05) -- (4.5*\dx,-0.2);

        \node[lbl] at (-0.33,-0.45) {\textsf{NodeTransform}};
        \node[edge-transform] at (1.5*\dx,-0.45) {};
        \node[edge-transform] at (2.5*\dx,-0.45) {};
        \node[edge-transform] at (5*\dx,-0.45) {};
        \node[align = left, right = 1.5 of aggr-feat-queue]  {\textbf{\textsf{\textcolor{bostonuniversityred}{Overlapped}}}};
      \end{scope}
    \end{tikzpicture}}
    \caption{Overlapping Edge Aggregation and Node Transformation}
    \label{label:overlap}
\end{figure}
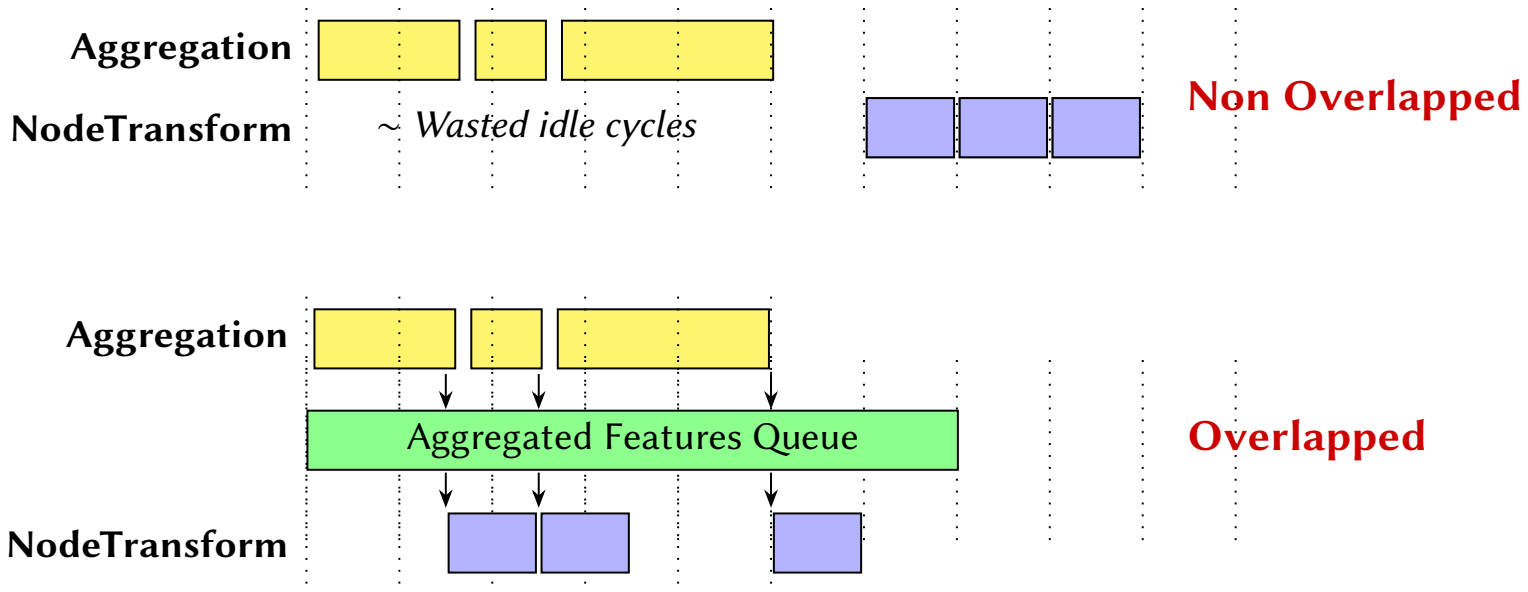

\noindent\textbf{Effect of edge-aggregation/node-transformation overlap:} For each target node, the time taken by edge-aggregation 
depends on the number of off-chip DDR feature vector accesses (which in turn depends on the node's degree and cache hit rate). 
However, the node-transformation stage spends an identical amount of time for the vector-matrix product 
between the aggregated feature vector and the layer weight matrix,
for every target node, and is independent of the node's degree. Naturally, the execution of running the two consecutive stages would be a simple sum of their respective
running times. As shown in Figure~\ref{label:overlap}, by overlapping the two stages concurrently as a dataflow pipeline, the latency of node-transformation of one target node,
can be subsumed within the latency of edge-aggregation of other target nodes, by joining
them with a FIFO-based queue. As soon as the aggregation for a node completes, 
the FIFO queue is enqueued. The node-transformation stage
dequeues the next aggregated vector immediately after it has produced the embedding of the previous
node. As shown in Figure~\ref{fig:ablation-speedups-merged}
(shown in \texttt{\textcolor{blue}{blue}} bars), the overlap is most effective on \texttt{arxiv} and \texttt{flickr} with $1.63\times$  and  $1.58\times$
speedup, respectively, where the graphs are sparser and more structured. As shown in Table~\ref{tab:reordering-locality}, both these graphs issue
fewer off-chip requests than their average degree. Hence, the edge-aggregation and node-transformation stages can overlap effectively.
\texttt{ppi} and \texttt{yelp} show only modest improvements. \texttt{ppi}'s average degree is about $1.91\times$ larger than \texttt{yelp},
but its graph structure enjoys a higher cache hit rate. This places \texttt{ppi} and \texttt{yelp} at similar speedups at $1.25\times$ and $1.26\times$,
respectively. However, \texttt{reddit2} fetches 65.05 feature vectors per target node for edge-aggregation, the highest among our datasets.
Therefore, the speedup is lower at $1.08\times$, as edge-aggregation latency dominates node-transformation latency.
Since the graph also has stronger power-law attributes, the message-passing pipeline is imbalanced: high-degree target nodes
keep the edge-aggregation stage busy, while the node-transformation remains idle. For low-degree nodes, the node-transformation stage latency
may exceed that of the edge-aggregation stage. Since the node-transformation stage cannot consume a newer aggregated feature
until it completes transforming that of a current target node, stalls propagate backwards to the edge-aggregation stage.

\vspace{\baselineskip}
\noindent\textbf{Effect of Pipelined Arbitrator:} As described in Section~\ref{sec:memory-arbitrator}, this optimization
works on feature vector requests to the DDR memory banks, as a result of on-chip cache misses. The pipelined arbitrator
keeps issues multiple memory requests in-flight. This improves the DDR bank's utilization by overlapping the
round trip latency of one miss with the service of the remaining outstanding requests. As shown in Figure~\ref{fig:ablation-speedups-merged}
(in \texttt{\textcolor{brown}{brown}} bars), our benchmark graphs show an improvement of $1.39-1.98\times$ (the highest
on \texttt{reddit2}, where the caching is the weakest), over using a naive arbitrator which issues only one request at a time.

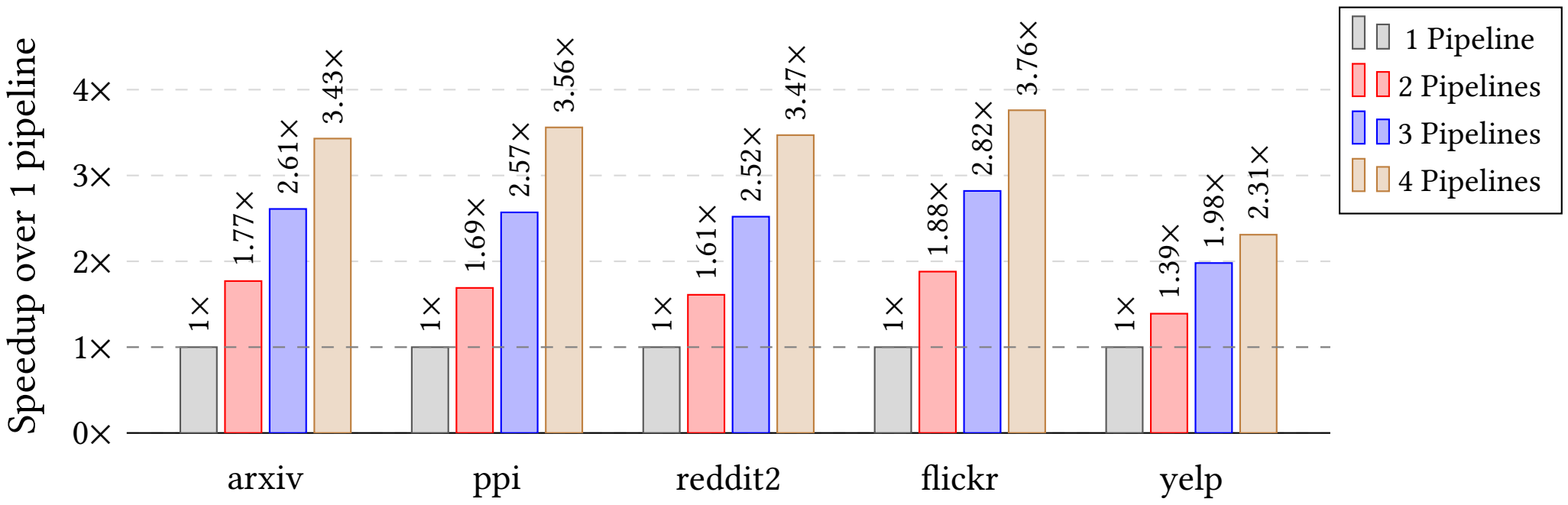
\begin{figure}[h]
  \centering
  \begin{tikzpicture}
    \begin{axis}[
        ybar,
        width=12cm,
        height=5cm,
        bar width=9pt,
        title={},
        title style={},
        ylabel={Speedup over 1 pipeline},
        symbolic x coords={arxiv, ppi, reddit2, flickr, yelp},
        xtick=data,
        enlarge x limits=0.15,
        ymin=0, ymax=4.6,
        ytick={0,1,2,3,4},y axis line style={opacity=0},
        y axis line style={opacity=0},
        yticklabel={$\pgfmathprintnumber{\tick}\times$},
        x tick label style={rotate=0,font=\small},
        y tick label style={rotate=0,font=\small},
        ymajorgrids=true,
        grid style={dashed, gray!30},
        axis x line*=bottom,
        axis y line*=left,
        y axis line style={draw=none},
        xtick style={draw=none},
        ytick style={draw=none},
        legend columns=1,
        legend style={
            at={(1.1,1.08)}, anchor=north,
            font=\footnotesize, draw=black,
            /tikz/every even column/.append style={column sep=0.4cm},
          },
        nodes near coords,
        every node near coord/.append style={color=black,rotate=90, anchor=west,font=\footnotesize},
        point meta=explicit symbolic
      ]

      \addplot+[fill=gray!30, draw=gray!70!black] coordinates {
          (arxiv,1) [$1\times$]
          (ppi,1) [$1\times$]
          (reddit2,1)  [$1\times$]
          (flickr,1) [$1\times$]
          (yelp,1) [$1\times$]
        };

      \addplot+ [draw=red, fill=red!28] coordinates {
          (arxiv,1.77) [$1.77\times$]
          (ppi,1.69) [$1.69\times$]
          (reddit2,1.61) [$1.61\times$]
          (flickr,1.88) [$1.88\times$]
          (yelp,1.39) [$1.39\times$]
        };

      \addplot+[draw=blue, fill=blue!28] coordinates {
          (arxiv,2.61) [$2.61\times$]
          (ppi,2.57) [$2.57\times$]
          (reddit2,2.52) [$2.52\times$]
          (flickr,2.82) [$2.82\times$]
          (yelp,1.98) [$1.98\times$]
        };

      \addplot+[draw=brown, fill=brown!28] coordinates {
          (arxiv,3.43) [$3.43\times$]
          (ppi,3.56) [$3.56\times$]
          (reddit2,3.47) [$3.47\times$]
          (flickr,3.76) [$3.76\times$]
          (yelp,2.31) [$2.31\times$]
        };

      \legend{1 Pipeline, 2 Pipelines, 3 Pipelines, 4 Pipelines}

      \draw[dashed, gray] (rel axis cs:0,0.2174) -- (rel axis cs:1,0.2174);
    \end{axis}
  \end{tikzpicture}
  \caption{Speedup vs.\ number of pipelines per SLR}
  \label{fig:speedup-pipeline-count}
\end{figure}

\noindent\textbf{Scalability of number of dataflow pipelines:} Figure~\ref{fig:speedup-pipeline-count} shows 
the speedup as number of these dataflow pipelines within an SLR are increased from one to four. The speedup grows 
steadily on all the benchmark graph with the increasing number of pipelines. With four pipelines it reaches $3.43\times$ on 
\texttt{arxiv}, $3.56\times$ on \texttt{ppi}, $3.47\times$ on \texttt{reddit2} and $3.76\times$ on \texttt{flickr}, compared to a 
single pipeline, thereby, translating $86$-$94\%$ of ideal linear scaling. The only exception is \texttt{yelp} where sub-linear 
speedup is only achieved. The graph reaches $1.39\times$ with two pipelines and $2.31\times$ with four, which is about $58\%$ 
of linear scaling. The pipelines process disjoint contiguous range of target nodes and their neighbouring edges concurrently.
This parallelism yields the observed throughput. For the case of four pipelines, the pipelines are grouped into pairs,
each pair accessing a memory bank, thus reducing the contention on a single interface, and spreading the request traffic
to utilize the available memory bandwidth. The edge transformation stage is overlapped with the node transformation stage,
and a balance between these overlapped stages for approaching the linear speedup. \texttt{yelp} is
the largest graph among our benchmark graphs with the largest number of nodes in its training set. Its nominal speedup
increase from two to four pipelines is because feature accesses go to off-chip memory
and its working set is far larger than the cache size, and the gains are not substantial from the replication.
\section{Related Works}

Prior FPGA-based training accelerators have been co-designed for sampling-based training.
GraphACT~\cite{graphact} is the first known work that accelerated GNN
training on the FPGA architecture. GraphACT partitions the workload
between the host CPU and the FPGA so that the CPU performs graph sampling,
softmax computation, and gradient computation, while the FPGA performs
neighbour aggregation and weight transformation. The accelerator
specifically caters to implementing GraphSAINT~\cite{graphsaint-iclr20},
which samples a subgraph that can conveniently fit within the FPGA's
on-chip memory, and performs the GCN algorithm on the sampled subgraph.
The subgraph is chosen (between 2750 to 4000 nodes) such that entire mini-batch
can fit conveniently within the on-chip BRAM buffer
The data resident on the on-chip buffers include the graph adjacency,
the weight matrices, feature vectors and gradients.
The accelerator evaluates the forward pass and the gradients
on the on-chip buffers to avoid off-chip memory traffic.
The same subgraph is used for the forward/backward pass of an epoch,
and the depth does not extend beyond the working set. The host CPU
is responsible for sampling the subgraph, identifying and eliminates common redundant
neighbourhood aggregations. Shared neighbourhoods which yield redundant
partial sums, are collapsed into single nodes using maximal-weight
matching and the partial sums are pre-computed.
This work also discusses a load-balanced CPU-FPGA workflow where the compute-intensive
aggregation/combination on the FPGA overlaps the sampling tasks
performed by the host CPU.

HP-GNN~\cite{hp-gnn} is another CPU-FPGA framework accepts a high-level accelerator specification
and generates GNN training accelerators from a variety of sampling strategies and GNN operations.
The host performs graph layout transformations for reducing redundant off-chip memory traffic.
The sampled mini-batch graph is sorted by the source vertices so that random feature vector accesses are converted to
sequential bursts. Consecutively streamed edges sharing the same source vertex can reuse its feature vector. HP-GNN
uses separate kernels for neighbourhood aggregation and node transformations. It uses Scatter PE and Gather PE units
(in neighbourhood aggregation kernel) for the aggregation (message scatter/gather) work connected over a butterfly shuffle network.
A systolic array is  for the dense matrix multiplication work involved in node transformation.
These kernels are replicated across the SLRs of the target FPGA. It is important to note that the aggregation buffer holding the
the partial aggregated sums for all the nodes in the sample, sits entirely on-chip. Since, the feature vectors of the source
vertices are streamed to the destination vertices (for on-chip re-use), the aggregation results may not be
available. Hence, the neighbourhood aggregation and node transformation kernels cannot be overlapped.
When a dataset is aggregation heavy, the Scatter/Gather PEs stay busy while the Systolic Array sits unused
(and vice versa). On graphs with power-law node distributions (that is, with node degree skews)
this imbalance gets exacerbated. Bingyi.et.al~\cite{ns-gnn} also
proposes neighbour sharing and task pipelining to improve the computation
efficiency of neighbourhood-sampling based GCN training.

HIT-GNN~\cite{hit-gnn} extends HP-GNN over multiple FPGA cards with
partition-aware sampling and workload balancing: it maps various
synchronous GNN training algorithms such as $P^3$~\cite{p3},
DistDGL~\cite{distdgl} and PaGraph~\cite{pagraph}, and GNN models such as
GCN and GraphSAGE on a CPU+Multi-FPGA heterogeneous platform for acceleration.

Wu.et.al~\cite{wu2026messagepassing} propose sampling-based GCN training on HBM-enabled FPGAs and
attempt to address the associated memory bottlenecks. This work observes that
random access patterns for neighborhood aggregation do not make full use of the HBM’s
memory bandwidth. They migrate this traffic from the HBM onto an on-chip parallel multicast routing network. Their accelerator consists of sixteen computational cores, with each owning two HBM pseudo-channels, and connected by routing
channels to enable message-passing. The HBM channels serve sequential long bursts for saved activations and
node embeddings. Neighbour exchange is carried out
on an on-chip 4-D hypercube using a deadlock-free parallel multicast routing algorithm.  However, the architecture makes a few concrete assumptions for their implementation based
on the input sample size. GraphSAGE's neighbour sampling with 25 neighbours and
10 neighbours chosen for sampling the first hop and second hop neighbourhood,
respectively. Each sample is limited to 1024 nodes. Each of the sixteen cores receives 64 nodes
for processing. The routing encoding identifier is a 10-bit address for the feature vector,
with four bits used to identify the processor core in the 4-D hypercube, and six bits
for intra-core addressing, which is the address of the feature vector in a processor’s local buffer
for fetching or storing. All cores must wait for the others to finish aggregating before
node transformation can begin. This causes the cores to be idle in graphs with degree skews
such as power-law graphs.

\newcolumntype{L}[1]{>{\raggedright\arraybackslash}p{#1}}
\begin{table}[h]
  \centering
  \resizebox{0.95\textwidth}{!}{%
    \setlength{\tabcolsep}{4pt}
    \renewcommand{\arraystretch}{1.3}

    \begin{tabular}{L{3cm} L{2.9cm} L{3.4cm} L{3.6cm} L{4.2cm}}
      \hline
      \midrule
                                 & \textbf{GraphACT}                   & \textbf{HP-GNN}                     & \textbf{Wu et al.}                                                           & \textbf{Our work}                                                                \\
      \hline
      \midrule
      Training algorithm         & subgraph sampled                    & neighbour/subgraph sampled          & neighbour-sampled                                                            & Full-batch                                                                       \\
      \midrule
      External memory            & DDR                                 & DDR, 4 banks                        & HBM, 32 pseudo-channels                                                      & DDR, 4 banks                                                                     \\
      \midrule
      Working set                & BRAM-resident                       & Mini-batch in DDR                   & Sampled block across 16 core buffers                                         & DDR-resident, streamed per layer                                                 \\
      \midrule
      Backpropagation Parameters & Bounded by subgraph size, in BRAM   & Bounded by mini-batch size, in DDR  & Retained activations in HBM                                                  & Scales with $\lvert V\rvert$ and $L$, streamed from DDR                          \\
      \midrule
      Aggregation traffic        & Eliminated (all in BRAM)            & Off-chip, layout-optimised          & Handled by on-chip hypercube NoC                                             & Reduced by degree-aware caching                                                  \\
      \midrule
      Irregularity handled by    & Host-side redundancy reduction      & Host-side renaming and edge sorting & On-chip multicast routing and index compression                              & On-chip reference counted caches and streaming buffers                           \\
      \midrule
      Load balance               & Implicit (feature-dim. parallelism) & Equal vertex counts per kernel      & Not addressed; affected by skew                                              & Edge-balanced contiguous partitions                                              \\
      \midrule
      Degree skew                & Avoided by sampling                 & Avoided by sampling                 & Avoided                                                                      & Fully exposed; exploited for reuse                                               \\
      \midrule
      Weight gradient            & Dense, BRAM-resident                & Dense product on mini-batch         & Transpose loss function error $E^{\mathcal{L}}$ only                         & Per-node outer-product accumulation                                              \\
      \midrule
      Transpose hardware         & N/A                                 & N/A                                 & Dense matrix transposer unit                                                 & Not Required                                                                     \\
      \midrule
      Algorithm Placement        & Single die                          & Replicated per die                  & 16 cores on die                                                              & Heterogeneous mapping across 4 dies; each die has processing dataflow pipelines. \\
      \midrule
      Loss Computation           & Host                                & Host                                & Host                                                                         & FPGA fabric                                                                      \\
      \hline
      \midrule
    \end{tabular}%
  }
  \caption{Comparison of FPGA-based GNN training accelerators.}
  \label{tab:fpga-gnn-comparison}
\end{table}

\textit{Very few works have addressed GCN training on the FPGA architecture,
  with none of them addressing full-batch GCN training.} Table~\ref{tab:fpga-gnn-comparison} concisely differentiates how our full-batch GCN training accelerator
from sampling-based training accelerators~\cite{graphact,hp-gnn,wu2026messagepassing} discussed previously. In summary, 
prior works have used sampling to significantly reduce memory requirements, enhance locality, and curb degree skew, so
that the working set is utilized predominantly from on-chip buffers. The sheer size of the working set for full-batch training renders 
their co-optimizations ineffective. Our work introduces a collection of optimizations, such as degree-aware caching and streaming buffers,
to minimize the latencies largely associated with off-chip memory traffic for neighbourhood aggregation.

The space of GNN inference accelerators has been widely explored in the literature.
GNN inference uses less memory than training because
there is no need to store intermediate results required for the backpropagation
during training. Inference only requires a single forward pass over a
static graph,  whereas training additionally requires backpropagation and
weight-gradient computation.
Boost-GNN~\cite{boost-gcn} is an
FPGA-based framework for optimizing GCN inference. This framework proposes a
hardware-aware Partition-Centric Feature Aggregation (PCFA) scheme and a task
scheduling strategy to reduce pipeline stalls in the two computation phases:
feature aggregation and feature update. FlowGNN~\cite{flowgnn} is a streaming-based
FPGA inference accelerator with HBM support that takes inspiration from ThunderGP~\cite{thundergp},
a graph processing accelerator for a variety of GNN models. However, it benchmarks
throughput and power efficiency using datasets made up of many small graphs.
FP-GNN~\cite{fp-gnn} proposes an Adaptive GNN Accelerator (AGA) framework that
combines aggregation and feature transformation into one processing module.
Its Adaptive Graph Partition (AGP) strategy relieves the memory bottleneck from redundant
source-node transfers while removing inter-layer repartitioning overhead. Their AGA
aggregation/combination-order (Ag/Co) analysis is the inference-side precursor to the
AgCo/CoAg ordering described in \cite{Wu2026}. Graph-OPU~\cite{graph-opu}
proposes an FPGA-based overlay inference accelerator. It implements an ISA and a
compiler solution that compiles a trained model to the overlay accelerator.
The overlay accelerator has fixed modules for Sparse-Dense Matrix-Multiplication
(SpMM) and General Matrix Multiplication (GeMM), and avoids the pain of
compiling the bitstream and reconfiguring the FPGA for different models.

\section{Conclusion}

In this paper, we proposed \textsc{\accelname}, a full-batch GCN training accelerator for multi-SLR FPGAs. 
To overcome the challenges imposed by the graph's irregular structure and its size exceeding 
on-chip buffer capacity for full-batch training, we developed efficient dataflow and memory 
subsystem techniques to encourage on-chip data reuse of feature vectors during memory-bound 
neighbourhood aggregations, overlap edge aggregation with node transformation, and keep several 
requests in-flight in the memory subsystem. In future work, we plan to target
HBM-equipped FPGAs to overcome the memory bandwidth bottleneck for full-batch GCN training 
on dense graphs. Compared to U250's four DDR banks, HBM-equipped FPGAs offer several independent 
pseudo-channels that can feed several processing elements with much higher memory bandwidth. This is 
likely to benefit high-degree graphs where off-chip memory traffic for neighbourhood 
aggregation takes a major share of training time. Furthermore, the various components 
of our accelerator's dataflow pipeline stage, namely, the
processing elements, buffer proxies, and memory arbitrators, compose together in a modular
fashion. These can be reused conveniently as compiler targets for a GNN domain-specific 
language compiler for generating FPGA-based training accelerators.
\bibliographystyle{ACM-Reference-Format}

\bibliography{ref}

\newpage
\appendix

\section{GCN Training Algorithms}
\label{gcn-training-algorithms}

\begin{algorithm}[h]
  \SetAlgoLined
  \DontPrintSemicolon
  \SetCommentSty{mycommfont}
  \caption{GCN Forward Pass ($L$ layers)}
  \label{algorithm:forward-pass}
  \KwIn{Initial features $h_i^{(0)}$, degrees $d_i$, weights $\{W^{(l)}\}_{l=0}^{L-1}$}
  \KwOut{Final node representations $h_i^{(L)}$}
  \For{$l \gets 0$ \KwTo $(L-1)$}{\label{alg-forward-pass:loop-foreach-layer}
    \ForEach{node $i \in V$}{\label{alg-forward-pass:loop-foreach-node}
      $s_i^{(l)} \gets 0$  \label{alg-forward-pass:init-aggregation} \;
      \ForEach{neighbor $j \in \mathcal{N}^{+}(i)$}{ \label{alg-forward-pass:loop-foreach-neighbour}
        $e_{ij}^{(l)} \gets \frac{1}{\sqrt{d_i}\sqrt{d_j}}$ \label{alg-forward-pass:compute-symm-norm} \;
        $s_i^{(l)} \gets s_i^{(l)} + e_{ij}^{(l)}\, h_j^{(l)}$ \label{alg-forward-pass:aggregate} \;
      }
      $t_i^{(l)} \gets s_i^{(l)} \times {W^{(l)}}^{T}$ \label{alg-forward-pass:node-transform} \;
      $h_i^{(l+1)} \gets \mathrm{ReLU}\big(t_i^{(l)}\big)$ \label{alg-forward-pass:non-linear-act} \;
    }
  }
\end{algorithm}

The layer-wise forward-pass computation of the GCN model is described in Algorithm~\ref{algorithm:forward-pass}, with
the initial node features $h_i^{(0)}$, the node degrees $d_i$, and the
per-layer weight matrices $\{W^{(l)}\}_{l=0}^{L-1}$ as inputs. It iterates over a sequence of $L$ layers
(line~\ref{alg-forward-pass:loop-foreach-layer}) to produce the final node embeddings $h_i^{(L)}$
for each node $i$. Each layer comprises two stages, namely, neighbourhood aggregation and node transformation.
In the aggregation stage, for every node $i$, the algorithm traverses iterates over its one-hop neighbourhood including
itself, $j \in \mathcal{N}^{+}(i)$ (line~\ref{alg-forward-pass:loop-foreach-neighbour}). For each
edge $(i,j)$, a symmetric normalization coefficient $e_{ij}^{(l)}$ is computed
(line~\ref{alg-forward-pass:compute-symm-norm}) for scaling the neighbour's feature vector
$h_j^{(l)}$ according to the degrees of both endpoints. This prevents high-degree hub nodes from dominating
in the aggregation partial sum. The normalized neighbour features are then accumulated into the aggregation buffer
$s_i^{(l)}$ (line~\ref{alg-forward-pass:aggregate}). In the transformation stage, the aggregated
vector is linearly transformed by the layer's weight matrix $W^{(l)}$
(line~\ref{alg-forward-pass:node-transform}) and passed through an elementwise differentiable
activation function, such as a sigmoid or a ReLU, to produce the layer's node representation
$h_i^{(l+1)}$, which serves as input to the next layer.

\begin{algorithm}[h]
  \SetAlgoLined
  \DontPrintSemicolon
  \SetCommentSty{mycommfont}
  \caption{Softmax Classification Head (all nodes)}
  \label{algorithm:softmax}
  \KwIn{Final features $h_i^{(L-1)}$, labels $y_i$, weights $W^{(L)}$}
  \KwOut{Gradients $\frac{\partial \mathcal{L}}{\partial W}$, $\frac{\partial \mathcal{L}}{\partial h_i^{(L)}}$}
  $G_W \gets 0$ \label{alg-softmax:init-gradient} \;
  \ForEach{node $i \in V$}{ \label{alg-softmax:foreach-node}
    $r_i \gets h_i^{(L-1)} \times {W^{(L)}}^{T}$ \label{alg-softmax:label-scaling} \;
    $p_i \gets \mathrm{softmax}(r_i)$ \label{alg-softmax:compute-softmax} \;
    ${e}_i = \left[1[j = y_i]\right]_{j=0}^{|p_i|-1} \in \{0,1\}^{(|p_i|-1)}$ \label{alg-softmax:one-hot-vector} \;
    $\delta_i \gets (p_i - {e}_i)$ \label{alg-softmax:softmax-grad} \;
    $G_W \gets G_W + {h_i^{(L-1)}} \cdot_{\text{outer}} \delta_i$ \label{alg-softmax:weight-grad-aggr} \;
    $\frac{\partial \mathcal{L}}{\partial h_i^{(L)}} \gets \delta_i \times {W^{(L)}}$ \label{alg-softmax:compute-feat-grad} \;
    }
  $\frac{\partial \mathcal{L}}{\partial W} \gets G_W$ \label{alg-softmax:update-weight-grad} \;
\end{algorithm}

Algorithm~\ref{algorithm:softmax} describes the node classification head, which produces the per-node class
predictions via the softmax function. In the forward pass, the final hidden
representation $h_i^{(L-1)}$ of each node $i$ is linearly projected by a weight matrix $W^{(L)}$ (line~\ref{alg-softmax:label-scaling})
to produce a logit vector $r_i$ whose dimension matches the number of the output classes. Applying a softmax head to
the logit vector $r_i$ yields $p_i$ (line~\ref{alg-softmax:compute-softmax}), the predicted likelihood distribution
over the output classes for the node $i$. At line~\ref{alg-softmax:one-hot-vector}, a one-hot vector $e_i$ encodes
the correct classification label index $y_i$, such that $e_i[y_i]$ equals \textit{one} at the index of the correct class and \textit{zero} at
remaining indices.

The gradient of loss with respect to the logit vector $r_i$ (line~\ref{alg-softmax:softmax-grad}) (when the softmax head is combined
with cross-entropy loss) reduces to the quantity $\delta_i = p_i - e_i$, which is the difference between the estimated
probability distribution and the ground-truth one-hot vector.
This gradient drives the computation for computing $\frac{\partial \mathcal{L}}{\partial h_i^{(L)}}$
and weight gradient $\frac{\partial \mathcal{L}}{\partial W^{(L)}}$. The contribution of node $i$ to the weight gradient
is computed from the outer product of node embedding $h_i^{(L)}$ and softmax gradient $\delta_i$ (line~\ref{alg-softmax:weight-grad-aggr});
summing these per-node outer products over all the nodes yields the total gradient, which is accumulated in $G_W$. Similarly,
the feature vector gradient is obtained by multiplying $\delta_i$  with the transposed weight matrix $W^{(L)}$ (line~\ref{alg-softmax:compute-feat-grad}).
This feature vector gradient is propagated to earlier layers to continue backpropagation. Since contiguous blocks of
the processing elements access feature-vector and gradient buffers, we use streaming buffer abstractions.

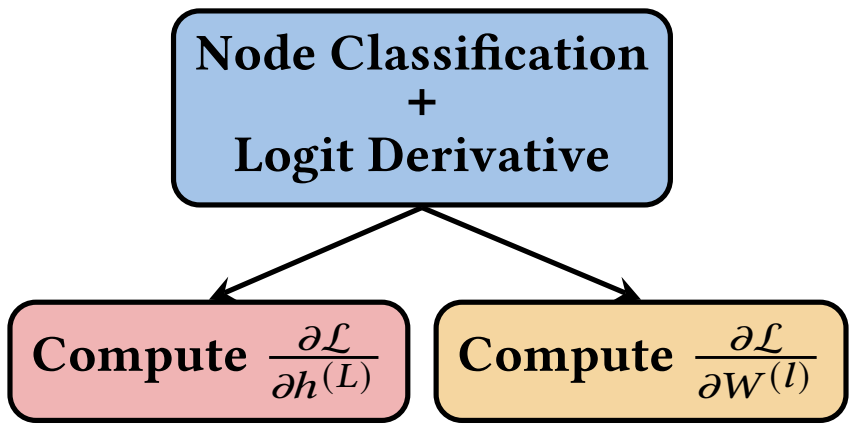
\begin{figure}[h]
  \centering
  \definecolor{softblue}{RGB}{164,196,232}
  \definecolor{softgreen}{RGB}{178,216,178}
  \definecolor{softred}{RGB}{240,180,180}
  \definecolor{softamber}{RGB}{245,214,160}
  \definecolor{connblue}{RGB}{28,92,168}

  \resizebox{0.35\textwidth}{!}{\begin{tikzpicture}[
        box/.style={draw=black, rounded corners, thick, font=\bfseries},
        na/.style={box, fill=softblue},
        nb/.style={box, fill=softgreen},
        nc/.style={box, fill=softred},
        nd/.style={box, fill=softamber},
        ln/.style={thick, black, ->, >=stealth}
      ]
      \node[na] (node-classification) {\shortstack{\footnotesize{Node Classification} \\ {+} \\ \footnotesize{Logit Derivative}}};
      \node[nc, below left  = 0.5cm and -1.3cm of node-classification] (feat-derivative) {\footnotesize{Compute $\frac{\partial \mathcal{L}}{\partial h^{(L)}}$}};
      \node[nd, below right = 0.5cm and -1.3cm of node-classification] (weight-derivative) {\footnotesize{Compute $\frac{\partial \mathcal{L}}{\partial W^{(l)}}$}};

      \draw[ln] (node-classification.south) to (feat-derivative.north);
      \draw[ln] (node-classification.south) to (weight-derivative.north);
    \end{tikzpicture}}
  \caption{Overlapping of Node-Classification Forward/Backward Pass Steps}
  \label{fig:overlap-softmax}
\end{figure}
The forward pass and backward pass are performed in a coupled manner. The forward pass and the logit loss computations
(lines~\ref{alg-softmax:compute-softmax}-\ref{alg-softmax:softmax-grad}) are carried out in a single process. The gradient
computation steps, namely feature gradient $\frac{\partial \mathcal{L}}{\partial h_i^{(L)}}$ (at line~\ref{alg-softmax:compute-feat-grad})
and weight gradient $\frac{\partial \mathcal{L}}{\partial W^{(L)}}$ (at line~\ref{alg-softmax:weight-grad-aggr}) are delegated
to independent concurrent processes. Figure~\ref{fig:overlap-softmax} shows how these processes are pipelined over dataflow streams: the softmax classifier process computing for the (i+1)$^{th}$ node
overlaps with the feature gradient and weight gradient processes for the $i^{th}$ node. Several instances of this overlapped computation
pipeline, which operate on distinct contiguous ranges of nodes, can be instantiated for enhanced parallelism.

\begin{algorithm}[h]
  \SetAlgoLined
  \DontPrintSemicolon
  \SetCommentSty{mycommfont}
  \caption{GCN Weight Gradient ($L$ layers)}
  \label{algorithm:gcn-weight-grad}
  \KwIn{Layer Aggregations $s_i^{(l)}$, upstream gradients $\frac{\partial \mathcal{L}}{\partial h_i^{(l+1)}}$, layer outputs $h_i^{(l+1)}$}
  \KwOut{Weight gradients $\frac{\partial \mathcal{L}}{\partial W^{(l)}}$}
  \For{$l \gets (L-1)$ \KwTo $0$}{ \label{alg-weight-grad:foreach-layer}
    $G^{(l)} \gets 0$ \label{alg-feat-grad:init-grad} \;
    \ForEach{node $i \in V$}{ \label{alg-weight-grad:foreach-node}
      $\frac{\partial h_i^{(l+1)}}{\partial t_i} \leftarrow \mathrm{diag}\!\left(1[h_i^{(l+1)} > 0]\right), \quad \text{where } {h_i^{(l+1)}} = \mathrm{ReLU}({t_i})$ \label{alg-weight-grad:diag}\;
      $\delta_i^{(l)} \gets \frac{\partial \mathcal{L}}{\partial h_i^{(l+1)}}\, \frac{\partial h_i^{(l+1)}}{\partial t_i}$ \label{alg-weight-grad:compute-common} \;
      $G^{(l)} \gets G^{(l)} + s_i^{(l)} \cdot_{\text{outer}} \delta_i^{(l)}$ \label{alg-weight-grad:accum-weight-grad} \;
    }
    $\frac{\partial \mathcal{L}}{\partial W^{(l)}} \gets G^{(l)}$ \label{alg-weight-grad:update-layer-weight-grad} \;
  }
\end{algorithm}

Algorithm~\ref{algorithm:gcn-weight-grad} computes the weight gradients during the backward pass,
so that the learnable layer weight parameters can be tuned using a suitable optimizer such as gradient
descent or the Adam optimizer. This algorithm implements Equation(\ref{eq:grad-loss-weight}),and operates in the direction of back-propagation
(line~\ref{alg-weight-grad:foreach-layer}), iterating from the last GCN layer ($L-1$) to the first
input layer $l = 0$. As input, it requires the layer aggregations $s_i^{(l)}$ (the node representations obtained from
neighbourhood aggregations, before the node transformation and layer activation function are applied),
the upstream gradients of the loss with respect to the layer's node representations $\frac{\partial \mathcal{L}}{\partial h_i^{(l+1)}}$,
and the layer outputs $h_i^{(l+1)}$.

The algorithm iterates over every node $i$ in the vertex
set $V$ (line~\ref{alg-weight-grad:foreach-node}). The contribution of node to the layer's weight
gradient  $\frac{\partial \mathcal{L}}{\partial W^{(l)}}$ is given by the outer-product of
the node's aggregation vector $s_i^{(l)}$ and the gradient of the loss with respect to the pre-ReLU node
representation (given by $\delta_i = \frac{\partial \mathcal{L}}{\partial t_i} = \frac{\partial \mathcal{L}}{\partial h_i^{(l+1)}}\, \frac{\partial h_i^{(l+1)}}{\partial t_i}$).
The feature vector gradient is supplied by the upstream backpropagation layer (in Algorithm~\ref{algorithm:gcn-backward-loss-feat-vec-grad}).
Since the activation is an element-wise ReLU$(h_i^{(l+1)} = \mathrm{ReLU}(t_i)$),
the activation derivative is a diagonal matrix $\mathrm{diag}\left({1}[h_i^{(l+1)} > 0]\right)$,
whose entries are $1$ wherever the corresponding element of $h_i^{(l+1)}$ is positive and $0$ otherwise (line~\ref{alg-weight-grad:diag}).
Because the activation derivative is diagonal, its product with the upstream gradient
reduces to a simple element-wise Hadamard product between the upstream
gradient and the diagonal vector $\left({1}[h_i^{(l+1)} > 0]\right)$, avoiding explicit matrix multiplication
(at line~\ref{alg-weight-grad:compute-common}). This scales the upstream feature gradient by
the activation derivative, propagating the loss through the non-linearity to the pre-activated node representation.
Finally, at line~\ref{alg-weight-grad:accum-weight-grad},
the per-node outer products are aggregated into the total gradient contribution for the shared layer weight matrix.
Repeating this across all layers produces the complete set of gradients
needed to update the network's weights.

In our accelerator, the feature gradient steps (in lines~\ref{alg-weight-grad:diag}-\ref{alg-weight-grad:compute-common}),
and the accumulation of per-node weight gradients (in lines~\ref{alg-weight-grad:accum-weight-grad}-\ref{alg-weight-grad:update-layer-weight-grad})
are decoupled into separate dataflow processes connected by FIFO streams. As in Algorithm~\ref{algorithm:softmax}, this
permits the overlap between the computation of $s_i^{(l)} \cdot_{\text{outer}} \delta_i^{(l)}$ (for $i^{th}$ node)
and $\delta_{(i+1)}$ (for $\left(i+1\right)^{th}$ node). Furthermore, since $\delta_i = \frac{\partial \mathcal{L}}{\partial h_i^{(l+1)}} \frac{\partial h_i^{(l+1)}}{\partial t_i}$
is also required by Algorithm~\ref{algorithm:gcn-backward-loss-feat-vec-grad} to compute the feature vector
gradients for downstream layers, and is cached in the DDR memory for reuse.

\begin{algorithm}[h]
  \SetAlgoLined
  \DontPrintSemicolon
  \SetCommentSty{mycommfont}
  \caption{GCN Backward Pass - Loss to Feature Vector Gradient}
  \label{algorithm:gcn-backward-loss-feat-vec-grad}
  \KwIn{Scaled upstream node gradients $\delta_i^{(l)} = \frac{\partial \mathcal{L}}{\partial h_j^{(l+1)}} \frac{\partial h_j^{(l+1)}}{\partial t_j^{(l)}}$, degrees $d_i$, weights $\{W^{(l)}\}_{l=0}^{L-1}$}
  \KwOut{Node gradients $\frac{\partial \mathcal{L}}{\partial h_i^{(l)}}$}
  \For{$l \gets (L-1)$ \KwTo $1$}{ \label{alg-feat-grad:foreach-layer}
    \ForEach{node $i \in V$}{ \label{alg-feat-grad:foreach-node}
      $g_i^{(l)} \gets 0$ \label{alg-feat-grad:init-aggr} \;
      \ForEach{node $j \in \mathcal{N}^{+}(i)$}{ \label{alg-feat-grad:foreach-neighbour}
        $e_{ji}^{(l)} \gets \frac{1}{\sqrt{d_j}\sqrt{d_i}}$ \label{alg-feat-grad:symm-norm} \;
        $g_i^{(l)} \gets g_i^{(l)} + \frac{\partial \mathcal{L}}{\partial h_j^{(l+1)}} \frac{\partial h_j^{(l+1)}}{\partial t_j^{(l)}} \big(e_{ji}\big)$ \label{alg-feat-grad:compute-aggr} \;
      }
      $\frac{\partial \mathcal{L}}{\partial h_i^{(l)}} \gets g_i^{(l)} \times W^{(l)}$ \label{alg-feat-grad:grad-transform} \;
    }
  }
\end{algorithm}

The backpropagation pass runs Algorithm~\ref{algorithm:gcn-backward-loss-feat-vec-grad} to propagate
the gradient of the loss with respect to the feature vector from layer $(l+1)$ back to those of layer $l$,
and describes the computation.
It takes the scaled upstream feature vector gradients
$\delta_i^{(l)} = \frac{\partial \mathcal{L}}{\partial h_j^{(l+1)}} \frac{\partial h_j^{(l+1)}}{\partial t_j^{(l)}}$
(previously computed in Algorithm~\ref{algorithm:gcn-weight-grad}), the node degrees $d_i$, and the same per-layer weight
matrices $\{W^{(l)}\}_{l=0}^{L-1}$ used in the forward pass. This algorithm implements Equations (\ref{eq:derivative-feat-feat}-\ref{eq:grad-loss-feat-2}),
and layers are traversed in reverse order (line~\ref{alg-feat-grad:foreach-layer}).
from $(L-1)$ to $1$. Since these gradients are produced to be consumed by the immediate downstream layer,
the loss gradient with respect to the input features $h_i^{(0)}$ is never required, and hence the loop terminates at
layer 1.

The backward pass computation in Algorithm~\ref{algorithm:gcn-backward-loss-feat-vec-grad} bears strong
resemblance to the forward pass layer computation described in Algorithm~\ref{algorithm:forward-pass},
and decomposes into two stages. In the aggregation stage, the one-hop neighbourhood $\mathcal{N}^{+}(i)$ of node $i$
is traversed (line~\ref{alg-feat-grad:foreach-neighbour}). For each edge, the incoming scaled feature-vector gradient
is multiplied by the symmetric normalisation coefficient $e_{ji}^{(l)}$ (computed at line~\ref{alg-feat-grad:symm-norm})
before being accumulated (line~\ref{alg-feat-grad:compute-aggr}). Because the normalisation is computed from node degree values,
$e_{ji}^{(l)}$ is identical to $e_{ij}^{(l)}$ computed in the forward pass. In the
transformation stage, the accumulated gradient is multiplied by the transposed layer weights
(line~\ref{alg-feat-grad:grad-transform}) to yield $\frac{\partial \mathcal{L}}{\partial h_i^{(l)}}$,
which becomes the upstream gradient of the preceding layer.

The natural consequence of this resemblance with the forward pass layer computation is that the
same forward pass dataflow can be reused without modification. The CSR-based graph traversal
is retained, and two stages, namely, neighbourhood aggregation and node transformation
can be overlapped over FIFO streams. Consequently, the same hardware used for the forward-pass layer computation can
be reused for the feature-vector gradient pass, albeit changing the necessary operands.

\section{HLS Code for Building Blocks}
\label{appendix-building-block}

\definecolor{mBackground}{RGB}{245,245,245}
\definecolor{mKeyword}{RGB}{0,0,255}
\definecolor{mComment}{RGB}{0,128,0}
\definecolor{mString}{RGB}{163,21,21}
\definecolor{mNumber}{RGB}{128,0,128}
\lstdefinestyle{CppStyle2}{
  language=C++,
  backgroundcolor=\color{mBackground},
  basicstyle=\ttfamily\footnotesize,
  keywordstyle=\color{mKeyword}\bfseries,
  commentstyle=\color{mComment}\itshape,
  stringstyle=\color{mString},
  numberstyle=\tiny\color{mNumber},
  breakatwhitespace=false,
  breaklines=true,
  keepspaces=true,
  showspaces=false,
  showstringspaces=false,
  showtabs=false,
  captionpos=b,
  tabsize=2,
  stepnumber=1,
  lineskip=-1pt,
  frame=single,
  rulecolor=\color{gray!30},
  morekeywords={std, string, vector, cout, endl},
  numbers=left,
  firstnumber=1,
  numberfirstline=true
}

Listing~\ref{lst:dataflow-stage} illustrates a dataflow stage that fetches and yields feature vectors for
a sequence of edges, encapsulated by the \texttt{fetchFeatures} function. Within the dataflow region
(lines~\ref{fetch:dataflow-beg}-\ref{fetch:dataflow-end}), the unrolled loop instantiates \texttt{PECount}
processing elements (line~\ref{fetch:pe-beg}-\ref{fetch:pe-end}), each receiving a input FIFO stream of
edges to consume (\texttt{edgeStreams[peIdx]}) from the previous dataflow stage, and an output FIFO stream
to produce the corresponding feature vectors (\texttt{featureVecStreams[peIdx]}) to the successor dataflow stage.
The \texttt{FeatureVectorCacheT} type encapsulates the buffer proxy and the arbitrator. At
line~\ref{fetch:dataflow-end}, its entry point receives a off-chip buffer pointer \texttt{featVecBufferPtr}
to be passed to the associated memory arbitrator. It also receives \texttt{featureAddress}/\texttt{featureData}
FIFO streams to connect each of the \texttt{PECount} processing elements to its unique buffer proxy process.

\begin{minipage}{\linewidth}
  \begin{lstlisting}[style=CppStyle2, escapeinside={(*}{*)}, caption={Instantiation of Dataflow Stage}, label={lst:dataflow-stage}]
void fetchFeatures(EdgeStream (&edgeStreams)[PECount],
                   wide_burst_ddr<ElementT> &featVecBufferPtr,
                   BlockStream (&featureVecStreams)[PECount]) {
#pragma HLS inline off

  FeatVecCacheReqStream featureAddress[PECount];
  BlockStream featureData[PECount];

  using FeatureVectorCacheT =
      FeatureVectorCache<ElementT, BLOCK_SIZE, BLOCKS_PER_LINE, 64, 8>;

#pragma HLS dataflow (*\label{fetch:dataflow-beg}*)

  for (unsigned peIdx = 0; peIdx < PECount; ++peIdx) {
#pragma HLS unroll
    fetchFeaturesPE(peIdx, edgeStreams[peIdx], featureAddress[peIdx], (*\label{fetch:pe-beg}*)
                    featureData[peIdx], featureVecStreams[peIdx]); (*\label{fetch:pe-end}*)
  }

  FeatureVectorCacheT::main(featVecBufferPtr, featureAddress, featureData); (*\label{fetch:dataflow-end}*)
}
  \end{lstlisting}
\end{minipage}

Listing~\ref{lst:feature-vector-cache} briefly unfolds the encapsulation described earlier. Its entry point
(defined at lines~\ref{cache:main-beg}-\ref{cache:main-end}) conists of a dataflow region
(lines~\ref{cache:main-dataflow-beg}-\ref{cache:main-dataflow-end}) that instantiates \texttt{PECount}
buffer proxies with unrolled loop (lines~\ref{cache:main-dataflow-unroll-beg}-
\ref{cache:main-dataflow-unroll-end}), and a memory arbitrator (line~\ref{cache:main-dataflow-end}).
Each \texttt{bufferProxyPE} instance communicates with its associated processsing element through
their corresponding \texttt{addressStreams[peIdx]}/\texttt{valueStreams[peIdx]} FIFO streams.
Similarly, the \texttt{bufferProxyPE} instances communicate with the memory arbitrator over
\texttt{requestStreams}/\texttt{responseStreams} FIFO streams.

\begin{lstlisting}[style=CppStyle2, escapeinside={(*}{*)}, caption={Outline of Feature Vector Cache Implementation}, label={lst:feature-vector-cache}]
template <typename ElementT, unsigned BlockSize, unsigned BlocksPerLine,
          unsigned NumberOfSets, unsigned Ways>
struct FeatureVectorCache {
  /* ------------------- [BEGIN] Buffer Proxy Implementation ------------------- */
  static void issuePE(FeatVecCacheReqStream &featVecReqStream,
                      RequestStream &requestStream, CommandStream &cmdStream) {
    /* implementation of buffer-proxy issue process */
  }

  template <typename ElementStreamT>
  static void drainPE(CommandStream &cmdStream, ResponseStream &responseStream,
                     ElementStreamT &valueStream) {
    /* implementation of buffer-proxy drain process */
  }

  template <typename ElementStreamT>  (*\label{cache:buffer-proxy-pe-beg}*)
  static void bufferProxyPE(FeatVecCacheReqStream &featVecReqStream,
                            ElementStreamT &valueStream,
                            RequestStream &requestStream,
                            ResponseStream &responseStream) {
    CommandStream cmdStream;
#pragma HLS dataflow (*\label{cache:buffer-proxy-pe-dataflow-beg}*)
    issuePE(featVecReqStream, requestStream, cmdStream);
    drainPE(cmdStream, responseStream, valueStream); (*\label{cache:buffer-proxy-pe-dataflow-end}*)
  } (*\label{cache:buffer-proxy-pe-end}*)
  /* ------------------- [END] Buffer Proxy Implementation ------------------- */

  /* ------------------- [BEGIN] Memory Arbitrator Implementation ------------ */
  template <unsigned PECount>
  static void arbitrator(hls::burst_maxi<hls::vector<ElementT, BlockSize>> &ptr,
                         RequestStream (&requestStreams)[PECount],
                         ResponseStream (&responseStreams)[PECount]) {
    /* implementation of memory arbitrator */
  }
  /* ------------------- [END] Memory Arbitrator Implementation -------------- */

  template <typename AddressStreamT, typename BlockStreamT, unsigned PECount> (*\label{cache:main-beg}*)
  static void main(hls::burst_maxi<hls::vector<ElementT, BlockSize>> &mem,
                   AddressStreamT (&addressStreams)[PECount],
                   BlockStreamT (&valueStreams)[PECount]) {
    RequestStream requestStreams[PECount];
    ResponseStream responseStreams[PECount];

#pragma HLS dataflow (*\label{cache:main-dataflow-beg}*)
    for (unsigned peIdx = 0; peIdx < PECount; ++peIdx) { (*\label{cache:main-dataflow-unroll-beg}*)
#pragma HLS unroll
      bufferProxyPE(addressStreams[peIdx], valueStreams[peIdx],
                    requestStreams[peIdx], responseStreams[peIdx]);
    } (*\label{cache:main-dataflow-unroll-end}*)
    arbitrator(mem, requestStreams, responseStreams); (*\label{cache:main-dataflow-end}*)
  } (*\label{cache:main-end}*)
};
\end{lstlisting}

\end{document}